\documentclass[submission, PhysCodeb]{SciPost}

\hypersetup{
    colorlinks,
    linkcolor={red!50!black},
    citecolor={blue!50!black},
    urlcolor={blue!80!black}
}

\usepackage[bitstream-charter]{mathdesign}
\usepackage{orcidlink}
\usepackage{booktabs}
\usepackage{xcolor}
\usepackage{colortbl}
\usepackage{float}
\usepackage{caption}
\usepackage{keyval}
\usepackage{julia-listings}

\ifdefined\PTTikZLoaded
  \expandafter 
\fi
\def\PTTikZLoaded{1}

\RequirePackage{tikz}
\RequirePackage{xcolor}
\RequirePackage{keyval}
\usetikzlibrary{
  arrows.meta,
  backgrounds,
  calc,
  decorations.markings,
  fit,
  matrix,
  positioning,
  shapes.geometric
}

\definecolor{PTState}{HTML}{A0C4FF}
\definecolor{PTOperatorFill}{HTML}{FDFFB6}
\definecolor{PTNeighbor}{HTML}{FFADAD}
\definecolor{PTDual}{HTML}{BDB2FF}
\definecolor{PTChannel}{HTML}{CAFFBF}
\definecolor{PTUnitaryFill}{HTML}{FFC6FF}
\definecolor{PTInstrument}{HTML}{9BF6FF}
\definecolor{PTOutput}{HTML}{FFD6A5}
\definecolor{PTPorcelain}{HTML}{FFFFFC}
\colorlet{PTTensor}{PTOperatorFill}
\colorlet{PTProcess}{PTChannel}
\colorlet{QAMPOcore}{PTChannel}
\colorlet{PTScalar}{PTNeighbor}
\colorlet{PTInstIn}{PTState}
\colorlet{PTInstOut}{PTOutput}
\colorlet{PTInstMap}{PTInstrument}
\definecolor{PTLabel}{HTML}{333333}
\definecolor{PTBond}{HTML}{6A6A6A}
\definecolor{PTLiouville}{HTML}{7B3294}

\newlength{\PTCoreWidth}      
\newlength{\PTCoreHeight}     
\newlength{\PTTimeSpacing}    
\newlength{\PTLegLength}      
\newlength{\PTIOSep}          
\newlength{\PTKetHeight}      
\newlength{\PTKetWidth}       
\newlength{\PTBendDepth}      
\newlength{\PTVecBendR}       
\newlength{\PTFuseGap}        
\newlength{\PTVecOverhang}    
\newlength{\PTVecRun}         
\newlength{\PTVecDipH}        
\newlength{\PTCombinerSize}   
\newlength{\PTHilbertLW}      
\newlength{\PTLiouvilleLW}    
\newlength{\PTLiouvilleGap}   
\newlength{\PTLinkLW}         
\newlength{\PTBondLW}         
\newlength{\PTClassicalLW}    
\newlength{\PTCoreStroke}     
\newlength{\PTCoreRadius}     
\newlength{\PTBridgeHalo}     
\newlength{\PTRelRound}
\newlength{\PTRndCmpA}
\newlength{\PTRndCmpB}

\newcommand{\PTSetSquareRound}[2]{%
  \setlength{\PTRndCmpA}{#1}%
  \setlength{\PTRndCmpB}{#2}%
  \ifdim\PTRndCmpA>\PTRndCmpB
    \pgfmathsetlength{\PTRelRound}{(1.2/11)*\PTRndCmpB}%
  \else
    \pgfmathsetlength{\PTRelRound}{(1.2/11)*\PTRndCmpA}%
  \fi
}
\newcommand{\PTSetTriangleRound}[2]{%
  \setlength{\PTRndCmpA}{#1}%
  \setlength{\PTRndCmpB}{#2}%
  \ifdim\PTRndCmpA>\PTRndCmpB
    \pgfmathsetlength{\PTRelRound}{(0.8/11)*\PTRndCmpB}%
  \else
    \pgfmathsetlength{\PTRelRound}{(0.8/11)*\PTRndCmpA}%
  \fi
}
\newlength{\PTTraceNodeRound}
\PTSetSquareRound{7.2mm}{7.2mm}
\newlength{\PTMPOspacing}

\pgfdeclarelayer{PTforeground}
\pgfsetlayers{background,main,PTforeground}
\tikzset{
  on PTforeground layer/.style={
    execute at begin scope={\pgfonlayer{PTforeground}},
    execute at end scope={\endpgfonlayer},
  },
}

\tikzset{
  PTPicture/.style={
    baseline,
    line join=round,
    >={Stealth[length=2.0mm, width=1.45mm]},
  },
  PTWire/.style={
    draw=black,
    line width=\PTHilbertLW,
    line cap=butt,
    line join=round,
    double=none,
  },
  PTHilbertKetLeg/.style={
    PTWire,
    on background layer,
  },
  PTHilbertBraLeg/.style={
    draw=black,
    line width=\PTHilbertLW,
    line cap=butt,
    line join=round,
    double=none,
    on background layer,
  },
  PTHilbertBraLeg primed/.style={
    PTHilbertBraLeg,
    postaction={
      decorate,
      decoration={
        markings,
        mark=at position 0.55 with {
          \node[font=\scriptsize, text=PTLabel, inner sep=0.4pt,
                xshift=3.2pt, yshift=0.4pt] {\(\prime\)};
        }
      }
    },
  },
  PTLiouvilleLeg/.style={
    draw=black,
    line width=\PTLiouvilleLW,
    double=white,
    double distance=\PTLiouvilleGap,
    line cap=butt,
    line join=round,
    on background layer,
  },
  PTLiouvilleLeg primed/.style={
    PTLiouvilleLeg,
    postaction={
      decorate,
      decoration={
        markings,
        mark=at position 0.5 with {
          \fill[white] (-0.28mm,-1.12mm) rectangle (0.62mm,1.20mm);
          \draw[
            PTLabel,
            line width=0.45pt,
            line cap=round,
          ] (-0.18mm,-0.98mm) -- (0.38mm,1.06mm);
        }
      }
    },
  },
  PTBondLeg/.style={
    draw=black,
    line width=\PTBondLW,
    line cap=butt,
    line join=round,
    double=none,
    on background layer,
  },
  PTLinkLeg/.style={
    draw=black,
    line width=\PTLinkLW,
    line cap=butt,
    line join=round,
    double=none,
    on background layer,
  },
  PTClassicalLeg/.style={
    draw=black,
    line width=\PTClassicalLW,
    dash pattern=on 2.4pt off 1.6pt,
    line cap=butt,
    line join=round,
    double=none,
    on background layer,
  },
  PTTraceCup/.style={
    draw=black,
    line width=\PTHilbertLW,
    line cap=round,
    line join=round,
    double=none,
    on background layer,
  },
  PTBridge/.style={
    preaction={
      draw=white,
      line width=\PTBridgeHalo,
      double=none,
      line cap=butt,
    },
  },
  PTCore/.style={
    draw=black,
    fill=PTTensor,
    rounded corners=\PTCoreRadius,
    minimum width=\PTCoreWidth,
    minimum height=\PTCoreHeight,
    inner sep=2.2pt,
    outer sep=0pt,
    line width=\PTCoreStroke,
    font=\small,
    text=PTLabel,
    align=center,
  },
  PTTraceNode/.style={
    draw=black,
    fill=PTPorcelain,
    rounded corners=\PTTraceNodeRound,
    minimum width=7.2mm,
    minimum height=7.2mm,
    inner sep=1.4pt,
    outer sep=0pt,
    line width=\PTCoreStroke,
    font=\small,
    text=PTLabel,
    align=center,
  },
  PTDummyBond/.style={
    circle,
    fill=black,
    draw=none,
    inner sep=1.15pt,
    outer sep=0pt,
  },
}

\makeatletter
\define@key{ptindex}{anchor}{\def\PTIndexAnchor{#1}}
\define@key{ptindex}{math}{\def\PTIndexMath{#1}}
\define@key{ptindex}{tag}{\def\PTIndexTag{#1}}
\define@key{ptindex}{prime}{\def\PTIndexPrime{#1}}
\define@key{ptindex}{xshift}{\def\PTIndexX{#1}}
\define@key{ptindex}{yshift}{\def\PTIndexY{#1}}
\makeatother

\newcommand{\PTIndexPrimeTokens}{%
  \ifx\PTIndexPrime\empty
  \else
    \ifnum\PTIndexPrime>0 '\fi
    \ifnum\PTIndexPrime>1 '\fi
    \ifnum\PTIndexPrime>2 '\fi
  \fi
}

\newcommand{\PTIndexLabel}[2][]{%
  \def\PTIndexAnchor{south}%
  \def\PTIndexMath{}%
  \def\PTIndexTag{}%
  \def\PTIndexPrime{}%
  \def\PTIndexX{0pt}%
  \def\PTIndexY{0pt}%
  \setkeys{ptindex}{#1}%
  \node[
    inner sep=0.9pt,
    outer sep=1.2pt,
    anchor=\PTIndexAnchor,
    align=center,
    xshift=\PTIndexX,
    yshift=\PTIndexY,
    text=PTLabel,
  ] at (#2) {%
    \def\PTIndexMathEmpty{}%
    \ifx\PTIndexMath\PTIndexMathEmpty
    \else
      {\small\(\PTIndexMath\PTIndexPrimeTokens\)}%
      \ifx\PTIndexTag\PTIndexMathEmpty
      \else \\[-0.15ex]%
      \fi
    \fi
    \ifx\PTIndexTag\PTIndexMathEmpty
    \else
      {\scriptsize\ttfamily \PTIndexTag\PTIndexPrimeTokens}%
    \fi
  };%
}

\newcommand{\PTKet}[3]{%
  \node[
    name=#1,
    inner sep=0pt,
    outer sep=0pt,
    minimum width=\PTKetWidth,
    minimum height=\PTKetHeight,
    font=\small,
  ] at #2 {};
  \begin{scope}[on PTforeground layer]
    \PTSetTriangleRound{\PTKetWidth}{\PTKetHeight}
    \filldraw[
      draw=black,
      fill=PTState,
      line width=\PTCoreStroke,
      line join=round,
      rounded corners=\PTRelRound,
    ] (#1.west |- #1.south) -- (#1.east) -- (#1.west |- #1.north) -- cycle;
    \node[font=\small, text=PTLabel, inner sep=0.4pt]
      at ($ (#1.west)!0.36!(#1.east) $) {#3};
  \end{scope}
}

\newcommand{\PTBra}[3]{%
  \node[
    name=#1,
    inner sep=0pt,
    outer sep=0pt,
    minimum width=\PTKetWidth,
    minimum height=\PTKetHeight,
    font=\small,
  ] at #2 {};
  \begin{scope}[on PTforeground layer]
    \PTSetTriangleRound{\PTKetWidth}{\PTKetHeight}
    \filldraw[
      draw=black,
      fill=PTDual,
      line width=\PTCoreStroke,
      line join=round,
      rounded corners=\PTRelRound,
    ] (#1.east |- #1.south) -- (#1.west) -- (#1.east |- #1.north) -- cycle;
    \node[font=\small, text=PTLabel, inner sep=0.4pt]
      at ($ (#1.east)!0.36!(#1.west) $) {#3};
  \end{scope}
}

\newcommand{\PTLiouvilleKet}[4][PTState]{%
  \node[
    name=#2,
    inner sep=0pt,
    outer sep=0pt,
    minimum width=\PTKetWidth,
    minimum height=\PTKetHeight,
    font=\small,
  ] at #3 {};
  \begin{scope}[on PTforeground layer]
    \PTSetTriangleRound{\PTKetWidth}{\PTKetHeight}
    \filldraw[
      draw=black,
      fill=#1,
      line width=\PTCoreStroke,
      line join=round,
      rounded corners=\PTRelRound,
    ] (#2.west |- #2.south) -- (#2.east) -- (#2.west |- #2.north) -- cycle;
    \node[font=\small, text=PTLabel, inner sep=0.4pt]
      at ($ (#2.west)!0.36!(#2.east) $) {#4};
  \end{scope}
}

\newcommand{\PTLiouvilleBra}[4][PTDual]{%
  \node[
    name=#2,
    inner sep=0pt,
    outer sep=0pt,
    minimum width=\PTKetWidth,
    minimum height=\PTKetHeight,
    font=\small,
  ] at #3 {};
  \begin{scope}[on PTforeground layer]
    \PTSetTriangleRound{\PTKetWidth}{\PTKetHeight}
    \filldraw[
      draw=black,
      fill=#1,
      line width=\PTCoreStroke,
      line join=round,
      rounded corners=\PTRelRound,
    ] (#2.east |- #2.south) -- (#2.west) -- (#2.east |- #2.north) -- cycle;
    \node[font=\small, text=PTLabel, inner sep=0.4pt]
      at ($ (#2.east)!0.36!(#2.west) $) {#4};
  \end{scope}
}

\makeatletter
\define@key{pttensor}{fill}{\def\PTTensorFill{#1}}
\define@key{pttensor}{draw}{\def\PTTensorDrawCol{#1}}
\define@key{pttensor}{minimum width}{\def\PTTensorMinW{#1}}
\define@key{pttensor}{minimum height}{\def\PTTensorMinH{#1}}
\define@key{pttensor}{rounded}{\def\PTTensorRnd{#1}}
\define@key{pttensor}{font}{\def\PTTensorFont{#1}}
\makeatother

\newcommand{\PTTensor}[4][]{%
  \def\PTTensorFill{PTTensor}%
  \def\PTTensorDrawCol{black}%
  \def\PTTensorMinW{\PTCoreWidth}%
  \def\PTTensorMinH{\PTCoreHeight}%
  \def\PTTensorRnd{PTAUTO}%
  \def\PTTensorFont{\small}%
  \setkeys{pttensor}{#1}%
  \def\PTAuto{PTAUTO}%
  \ifx\PTTensorRnd\PTAuto
    \PTSetSquareRound{\PTTensorMinW}{\PTTensorMinH}%
  \else
    \setlength{\PTRelRound}{\PTTensorRnd}%
  \fi
  \begin{scope}[on PTforeground layer]
    \node[
      name=#2,
      PTCore,
      fill=\PTTensorFill,
      draw=\PTTensorDrawCol,
      minimum width=\PTTensorMinW,
      minimum height=\PTTensorMinH,
      rounded corners=\PTRelRound,
      font=\PTTensorFont,
    ] at #3 {#4};
  \end{scope}
}

\newcommand{\PTOperator}[4][]{%
  \PTTensor[fill=PTTensor, minimum width=\PTCoreWidth, minimum height=\PTCoreWidth, #1]{#2}{#3}{#4}%
}

\newcommand{\PTSuperoperator}[4][]{%
  \PTTensor[
    fill=PTOperatorFill,
    minimum width=\PTCoreWidth,
    minimum height=\PTCoreWidth,
    #1
  ]{#2}{#3}{#4}%
}

\newcommand{\PTProcessCore}[4][]{%
  \PTTensor[
    fill=PTProcess,
    minimum width=\PTCoreWidth,
    minimum height=\PTCoreWidth,
    #1
  ]{#2}{#3}{#4}%
}

\newcommand{\PTInstrument}[4][]{%
  \PTTensor[fill=PTInstrument,minimum width=\PTCoreWidth,minimum height=\PTCoreWidth,#1]{#2}{#3}{#4}%
}

\makeatletter
\define@key{ptcomb}{direction}{\def\PTCombDir{#1}}
\makeatother

\def\PTCombDirDown{down}
\def\PTCombDirLeft{left}
\def\PTCombDirRight{right}

\newcommand{\PTCombiner}[4][]{%
  \def\PTCombDir{up}%
  \setkeys{ptcomb}{#1}%
  \ifx\PTCombDir\PTCombDirDown
    \def\PTCombRot{180}%
  \else\ifx\PTCombDir\PTCombDirLeft
    \def\PTCombRot{90}%
  \else\ifx\PTCombDir\PTCombDirRight
    \def\PTCombRot{270}%
  \else
    \def\PTCombRot{0}%
  \fi\fi\fi
  \PTSetTriangleRound{\PTCombinerSize}{\PTCombinerSize}%
  \begin{scope}[on PTforeground layer]
    \node[
      name=#2,
      isosceles triangle,
      isosceles triangle apex angle=60,
      shape border rotate=\PTCombRot,
      inner sep=0pt,
      outer sep=0pt,
      minimum width=\PTCombinerSize,
      draw=black,
      fill=white,
      line width=\PTCoreStroke,
      rounded corners=\PTRelRound,
      font=\scriptsize,
      text=PTLabel,
    ] at #3 {};
    \node[font=\scriptsize, text=PTLabel, inner sep=0.8pt, anchor=east]
      at ([xshift=-1.6pt]#2.west) {#4};
  \end{scope}
  \coordinate (#2-fused) at (#2.apex);
  \coordinate (#2-ket)   at (#2.left corner);
  \coordinate (#2-bra)   at (#2.right corner);
}

\newcommand{\PTCup}[3][]{%
  \draw[#1] (#2)
    .. controls ($ (#2) + (0,-\PTBendDepth) $)
            and ($ (#3) + (0,-\PTBendDepth) $) ..
    (#3);
}

\newcommand{\PTTraceLoop}[2][PTWire]{%
  \draw[#1]
    (#2.west)
    arc[start angle=90, delta angle=180, radius=4.0mm]
    -- ([yshift=-8.0mm]#2.east)
    arc[start angle=270, delta angle=180, radius=4.0mm];
  \coordinate (#2-loopmid) at ([yshift=-8.0mm]#2.center);
}

\makeatletter
\newcommand{\PTVectoriseToKet}[1]{%
  \draw[PTHilbertBraLeg]
    (#1.east)
    arc[start angle=270, delta angle=90, radius=\PTVecBendR]
    arc[start angle=0, delta angle=90, radius=\PTVecBendR]
    -- ($ (#1.west) + (-\PTVecOverhang, 2*\PTVecBendR) $)
    .. controls
      ($ (#1.west) + (-\PTVecOverhang-0.42*\PTVecDipH, 2*\PTVecBendR) $)
      and
      ($ (#1.west) + (-\PTVecOverhang-0.58*\PTVecDipH, \PTFuseGap) $) ..
    ($ (#1.west) + (-\PTVecOverhang-\PTVecDipH, \PTFuseGap) $)
    -- ++(-\PTVecRun,0) coordinate (#1-bra);
  \draw[PTHilbertKetLeg]
    (#1.west) -- (#1-bra |- #1.west) coordinate (#1-ket);
}

\newcommand{\PTVectorisePortsToBra}[3]{%
  \draw[PTHilbertKetLeg]
    (#2)
    arc[start angle=270, delta angle=-90, radius=\PTVecBendR]
    arc[start angle=180, delta angle=-90, radius=\PTVecBendR]
    -- ($ (#3) + (\PTVecOverhang, 2*\PTVecBendR) $)
    .. controls
      ($ (#3) + (\PTVecOverhang+0.42*\PTVecDipH, 2*\PTVecBendR) $)
      and
      ($ (#3) + (\PTVecOverhang+0.58*\PTVecDipH, \PTFuseGap) $) ..
    ($ (#3) + (\PTVecOverhang+\PTVecDipH, \PTFuseGap) $)
    -- ++(\PTVecRun,0) coordinate (#1-ket);
  \draw[PTHilbertBraLeg]
    (#3) -- (#1-ket |- #3) coordinate (#1-bra);
}
\newcommand{\PTVectoriseToBra}[1]{%
  \PTVectorisePortsToBra{#1}{#1.west}{#1.east}%
}
\newcommand{\PTVectoriseIdentityToBra}[2]{%
  \draw[PTHilbertKetLeg]
    (#2)
    arc[start angle=270, delta angle=-90, radius=\PTVecBendR]
    arc[start angle=180, delta angle=-90, radius=\PTVecBendR]
    .. controls
      ($ (#2) + (0.42*\PTVecDipH, 2*\PTVecBendR) $)
      and
      ($ (#2) + (0.58*\PTVecDipH, \PTFuseGap) $) ..
    ($ (#2) + (\PTVecDipH, \PTFuseGap) $)
    -- ++(\PTVecRun,0) coordinate (#1-ket);
  \draw[PTHilbertBraLeg]
    (#2) -- (#1-ket |- #2) coordinate (#1-bra);
}
\makeatother

\newcommand{\PTTraceOutTick}[1]{%
  \begin{scope}[on PTforeground layer, shift={(#1)}, rotate=-34]
    \draw[
      black,
      line cap=round,
      line width=\PTHilbertLW,
    ]
      (0, 2.42mm) -- (0, -2.42mm);
  \end{scope}
}
\newcommand{\PTTraceOut}[2]{%
  \coordinate (#1) at #2;
  \coordinate (#1-west) at ($ #2 + (-2.8mm,0) $);
  \coordinate (#1-east) at ($ #2 + (2.4mm,0) $);
  \draw[PTLiouvilleLeg]
    (#1-west) -- (#1-east);
  \PTTraceOutTick{#1-west}
}

\newcommand{\PTTransposeBends}[1]{%
  \draw[PTHilbertBraLeg]
    (#1.west)
    arc[start angle=270, delta angle=-90, radius=3.3mm]
    arc[start angle=180, delta angle=-90, radius=3.3mm]
    coordinate (#1-itop);
  \draw[PTHilbertBraLeg primed]
    (#1-itop) -- ++(11.5mm,0) coordinate (#1-i);
  \draw[PTHilbertKetLeg]
    (#1.east)
    arc[start angle=90, delta angle=-90, radius=3.3mm]
    arc[start angle=0, delta angle=-90, radius=3.3mm]
    -- ++(-11.5mm,0) coordinate (#1-j);
}

\newcommand{\PTTimeArrow}[4][below=2.4pt]{%
  \draw[
    -{Stealth[length=2.2mm, width=1.55mm]},
    line width=1.05pt,
    draw=PTLabel,
    line cap=round,
  ] (#2) -- (#3)
    node[midway, #1, font=\small, text=PTLabel, inner sep=0.6pt] {#4};
}

\newcommand{\PTPanelLabel}[2]{%
  \node[
    font=\small\bfseries,
    text=PTLabel,
    inner sep=0.4pt,
    anchor=south west,
  ] at #1 {#2};
}

\newcommand{\PTCallout}[3][]{%
  \node[
    font=\scriptsize,
    text=PTLabel,
    inner sep=0.8pt,
    align=left,
    #1,
  ] at (#2) {#3};
}

\newcommand{\PTMapsTo}[2][]{%
  \node[font=\small, text=PTLabel, inner sep=1pt, #1] at #2 {\(\longmapsto\)};
}

\newif\ifPTInstClassical
\PTInstClassicalfalse

\def\PTInstKindKet{ket}
\def\PTInstKindBra{bra}
\def\PTInstKindTrace{trace}

\makeatletter
\define@key{ptinst}{fill}{\def\PTInstFill{#1}}
\define@key{ptinst}{draw}{\def\PTInstDraw{#1}}
\define@key{ptinst}{minimum width}{\def\PTInstMinW{#1}}
\define@key{ptinst}{minimum height}{\def\PTInstMinH{#1}}
\define@key{ptinst}{kind}{\def\PTInstKind{#1}}
\define@key{ptinst}{classical}{\def\PTInstClassDir{#1}}
\define@key{ptinst}{classical label}{\def\PTInstClassLab{#1}}
\define@key{ptinst}{classical length}{\def\PTInstClassLen{#1}}
\define@key{ptinst}{rounded}{\def\PTInstRnd{#1}}
\makeatother

\newcommand{\PTInstrumentNode}[4][]{%
  \def\PTInstFill{PTInstrument}%
  \def\PTInstDraw{black}%
  \def\PTInstMinW{\PTCoreWidth}%
  \def\PTInstMinH{\PTCoreWidth}%
  \def\PTInstKind{box}%
  \def\PTInstClassDir{none}%
  \def\PTInstClassLab{}%
  \def\PTInstClassLen{6.2mm}%
  \def\PTInstRnd{PTAUTO}%
  \setkeys{ptinst}{#1}%
  \def\PTInstNone{none}%
  \ifx\PTInstKind\PTInstKindKet
    \PTSetTriangleRound{\PTKetWidth}{\PTKetHeight}%
    \node[
      name=#2,
      inner sep=0pt,
      outer sep=0pt,
      minimum width=\PTKetWidth,
      minimum height=\PTKetHeight,
    ] at #3 {};
    \begin{scope}[on PTforeground layer]
      \filldraw[
        draw=black,
        fill=\PTInstFill,
        line width=\PTCoreStroke,
        line join=round,
        rounded corners=\PTRelRound,
      ] (#2.west |- #2.south) -- (#2.east) -- (#2.west |- #2.north) -- cycle;
      \node[font=\small, text=PTLabel, inner sep=0.4pt]
        at ($ (#2.west)!0.36!(#2.east) $) {#4};
    \end{scope}
  \else
    \ifx\PTInstKind\PTInstKindBra
      \PTSetTriangleRound{\PTKetWidth}{\PTKetHeight}%
      \node[
        name=#2,
        inner sep=0pt,
        outer sep=0pt,
        minimum width=\PTKetWidth,
        minimum height=\PTKetHeight,
      ] at #3 {};
      \begin{scope}[on PTforeground layer]
        \filldraw[
          draw=black,
          fill=\PTInstFill,
          line width=\PTCoreStroke,
          line join=round,
          rounded corners=\PTRelRound,
        ] (#2.east |- #2.south) -- (#2.west) -- (#2.east |- #2.north) -- cycle;
        \node[font=\small, text=PTLabel, inner sep=0.4pt]
          at ($ (#2.east)!0.36!(#2.west) $) {#4};
      \end{scope}
    \else
      \ifx\PTInstKind\PTInstKindTrace
        \begin{scope}[on PTforeground layer]
          \node[name=#2, PTTraceNode] at #3 {#4};
        \end{scope}
      \else
        \def\PTAuto{PTAUTO}%
        \ifx\PTInstRnd\PTAuto
          \PTSetSquareRound{\PTInstMinW}{\PTInstMinH}%
        \else
          \setlength{\PTRelRound}{\PTInstRnd}%
        \fi
        \begin{scope}[on PTforeground layer]
          \node[
            name=#2,
            PTCore,
            fill=\PTInstFill,
            draw=\PTInstDraw,
            minimum width=\PTInstMinW,
            minimum height=\PTInstMinH,
            rounded corners=\PTRelRound,
          ] at #3 {#4};
        \end{scope}
      \fi
    \fi
  \fi
  \ifx\PTInstClassDir\PTInstNone
  \else
    \def\PTInstDirDown{down}%
    \def\PTInstDirUp{up}%
    \def\PTInstDirLeft{left}%
    \def\PTInstDirRight{right}%
    \ifx\PTInstClassDir\PTInstDirDown
      \draw[PTClassicalLeg] (#2.south) -- ++(0,-\PTInstClassLen)
        coordinate (#2-classical);
    \else\ifx\PTInstClassDir\PTInstDirUp
      \draw[PTClassicalLeg] (#2.north) -- ++(0,\PTInstClassLen)
        coordinate (#2-classical);
    \else\ifx\PTInstClassDir\PTInstDirLeft
      \draw[PTClassicalLeg] (#2.west) -- ++(-\PTInstClassLen,0)
        coordinate (#2-classical);
    \else
      \draw[PTClassicalLeg] (#2.east) -- ++(\PTInstClassLen,0)
        coordinate (#2-classical);
    \fi\fi\fi
    \def\PTInstClassEmpty{}%
    \ifx\PTInstClassLab\PTInstClassEmpty
    \else
      \node[font=\small, text=PTLabel, inner sep=0.8pt, anchor=north]
        at ([yshift=-1.0pt]#2-classical) {\(\PTInstClassLab\)};
    \fi
  \fi
}

\newcommand{\PTIdentity}[4][]{%
  \PTInstrumentNode[fill=PTPorcelain, #1]{#2}{#3}{#4}%
}

\newcommand{\PTControl}[4][]{%
  \PTInstrumentNode[#1]{#2}{#3}{#4}%
}

\newcommand{\PTUnitary}[4][]{%
  \PTInstrumentNode[fill=PTUnitaryFill, #1]{#2}{#3}{#4}%
}

\newcommand{\PTPrepare}[4][]{%
  \PTInstrumentNode[kind=ket, fill=PTInstIn, #1]{#2}{#3}{#4}%
}

\newcommand{\PTMeasure}[4][]{%
  \PTInstrumentNode[
    fill=PTInstOut,
    classical=down,
    classical label={x},
    #1
  ]{#2}{#3}{#4}%
}

\newcommand{\PTProjective}[4][]{%
  \PTInstrumentNode[
    fill=PTInstOut,
    classical=down,
    classical label={x},
    #1
  ]{#2}{#3}{#4}%
}

\newcommand{\PTCausalBreak}[3][]{%
  \begin{scope}[shift={#3}]
    \PTInstrumentNode[
      fill=PTInstOut,
      classical=none,
      minimum width=8.4mm,
      minimum height=8.4mm,
      #1
    ]{#2-E}{(0,0)}{\(E^{(x)}\)}
    \PTPrepare{#2-P}{(-1.65,0)}{\(\mathcal{P}\)}
    \draw[PTClassicalLeg] (#2-E.south) -- ++(0,-5.8mm) coordinate (#2-x);
    \node[font=\small, text=PTLabel, inner sep=0.6pt, anchor=north]
      at ([yshift=-0.8pt]#2-x) {\(x\)};
  \end{scope}
}

\newcommand{\PTTraceHilbert}[2]{%
  \PTCup[PTTraceCup]{#1}{#2}%
  \node[font=\small, text=PTLabel, inner sep=0.5pt, anchor=north]
    at ($ (#1)!0.5!(#2) + (0,-\PTBendDepth-0.5pt) $) {\(\mathrm{Tr}\)};
}

\newcommand{\PTTraceLiouville}[3]{%
  \begin{scope}[on PTforeground layer]
    \node[name=#1, PTTraceNode] at #2 {#3};
  \end{scope}
}

\newif\ifPTMPOjoint
\newif\ifPTMPOtags
\newif\ifPTMPOchi
\newif\ifPTMPOtimes
\newif\ifPTMPOarrow
\newif\ifPTMPOfinal
\PTMPOjointfalse
\PTMPOtagstrue
\PTMPOchitrue
\PTMPOtimestrue
\PTMPOarrowtrue
\PTMPOfinalfalse

\makeatletter
\define@key{ptmpo}{n}{\def\PTMPOn{#1}}
\define@key{ptmpo}{at}{\def\PTMPOat{#1}}
\define@key{ptmpo}{name}{\def\PTMPOname{#1}}
\define@key{ptmpo}{spacing}{\setlength{\PTMPOspacing}{#1}}
\define@key{ptmpo}{joint}{\csname PTMPOjoint#1\endcsname}
\define@key{ptmpo}{tags}{\csname PTMPOtags#1\endcsname}
\define@key{ptmpo}{chi}{\csname PTMPOchi#1\endcsname}
\define@key{ptmpo}{times}{\csname PTMPOtimes#1\endcsname}
\define@key{ptmpo}{time arrow}{\csname PTMPOarrow#1\endcsname}
\define@key{ptmpo}{final}{\csname PTMPOfinal#1\endcsname}
\define@key{ptmpo}{label}{\def\PTMPOlabel{#1}}
\makeatother

\newcommand{\PTDrawProcessMPO}[1][]{%
  \PTMPOjointfalse
  \PTMPOtagstrue
  \PTMPOchitrue
  \PTMPOtimestrue
  \PTMPOarrowtrue
  \PTMPOfinalfalse
  \setlength{\PTMPOspacing}{\PTTimeSpacing}%
  \def\PTMPOn{3}%
  \def\PTMPOat{0,0}%
  \def\PTMPOname{pt}%
  \def\PTMPOlabel{}%
  \setkeys{ptmpo}{#1}%
  \coordinate (\PTMPOname-origin) at (\PTMPOat);
  \edef\PTMPOlast{\PTMPOname-W-\the\numexpr\PTMPOn-1\relax}%
  \foreach \k [
    evaluate=\k as \core using int(\k+1)
  ] in {0,...,\the\numexpr\PTMPOn-1\relax} {%
    \path (\PTMPOname-origin)
      ++(-\k*\PTMPOspacing,0)
      coordinate (\PTMPOname-c-\k);
    \PTProcessCore{\PTMPOname-W-\k}{(\PTMPOname-c-\k)}{\(W^{[\core]}\)}%
    \coordinate (\PTMPOname-outsrc-\k) at
      ([xshift=\PTIOSep]\PTMPOname-W-\k.south);
    \coordinate (\PTMPOname-insrc-\k) at
      ([xshift=-\PTIOSep]\PTMPOname-W-\k.south);
    \draw[PTLiouvilleLeg]
      (\PTMPOname-outsrc-\k) -- ++(0,-\PTLegLength)
      coordinate (\PTMPOname-out-\k);
    \draw[PTLiouvilleLeg]
      (\PTMPOname-insrc-\k) -- ++(0,-\PTLegLength)
      coordinate (\PTMPOname-in-\k);
  }%
  \ifPTMPOjoint
    \node[
      fit=(\PTMPOname-W-0) (\PTMPOlast),
      inner xsep=3.6pt,
      inner ysep=4.6pt,
      rounded corners=5.5pt,
      fill=PTProcess!55,
      draw=black,
      line width=0.7pt,
    ] (\PTMPOname-body) {};
    \draw[
      draw=PTProcess!70!black,
      line width=3.4pt,
      line cap=round,
    ] (\PTMPOlast.center) -- (\PTMPOname-W-0.center);
  \else
    \ifnum\PTMPOn>1
      \foreach \k [
        evaluate=\k as \knext using int(\k+1)
      ] in {0,...,\the\numexpr\PTMPOn-2\relax} {%
        \draw[PTLinkLeg]
          (\PTMPOname-W-\k.west) -- (\PTMPOname-W-\knext.east)
          coordinate[midway] (\PTMPOname-link-\k);
        \ifPTMPOchi
          \node[font=\small, text=PTLabel, inner sep=0.5pt, above=1.4pt]
            at (\PTMPOname-link-\k) {\(\chi_{\knext}\)};
        \fi
        \ifPTMPOtags
          \PTIndexLabel[
            anchor=south,
            tag={PTLink,t-0\knext},
            yshift=11.0pt,
          ]{\PTMPOname-link-\k}%
        \fi
      }%
    \fi
    \draw[PTLinkLeg] (\PTMPOname-W-0.east) -- ++(4.2mm,0)
      coordinate (\PTMPOname-bnd-R);
    \begin{scope}[on PTforeground layer]
      \node[PTDummyBond] (\PTMPOname-dummy-R) at (\PTMPOname-bnd-R) {};
    \end{scope}
    \draw[PTLinkLeg]
      (\PTMPOlast.west) -- ++(-4.2mm,0)
      coordinate (\PTMPOname-bnd-L);
    \begin{scope}[on PTforeground layer]
      \node[PTDummyBond] (\PTMPOname-dummy-L) at (\PTMPOname-bnd-L) {};
    \end{scope}
  \fi
  \ifPTMPOfinal
    \coordinate (\PTMPOname-final-src) at ([yshift=1.6mm]\PTMPOlast.west);
    \draw[PTLiouvilleLeg] (\PTMPOname-final-src) -- ++(-7.5mm,0)
      coordinate (\PTMPOname-final);
  \fi
  \coordinate (\PTMPOname-t0) at ([yshift=-15.2mm, xshift=5.0mm]\PTMPOname-W-0.south);
  \coordinate (\PTMPOname-tn) at ([yshift=-15.2mm, xshift=-5.0mm]\PTMPOlast.south);
  \ifPTMPOtimes
    \node[font=\small, text=PTLabel, inner sep=0.4pt, anchor=west]
      at (\PTMPOname-t0) {\(t_{0}\)};
    \node[font=\small, text=PTLabel, inner sep=0.4pt, anchor=east]
      at (\PTMPOname-tn) {\(t_{n}\)};
  \fi
  \ifPTMPOarrow
    \PTTimeArrow[below=1.2pt]{\PTMPOname-t0}{\PTMPOname-tn}{\(t\)}%
  \fi
  \ifPTMPOtags
    \PTIndexLabel[
      anchor=west,
      math={\ell_{\mathrm{out}}},
      tag={Output,t-01},
      xshift=3.0pt,
    ]{\PTMPOname-out-0}%
    \PTIndexLabel[
      anchor=east,
      math={\ell_{\mathrm{in}}},
      tag={Input,t-01},
      xshift=-3.0pt,
      yshift=-4.2pt,
    ]{\PTMPOname-in-0}%
  \fi
  \def\PTMPOlabelEmpty{}%
  \ifx\PTMPOlabel\PTMPOlabelEmpty
  \else
    \node[font=\small, text=PTLabel, inner sep=1pt, above=3.6pt]
      at ($ (\PTMPOname-W-0.north)!0.5!(\PTMPOlast.north) $)
      {\PTMPOlabel};
  \fi
}

\newcommand{\PTDrawJointProcess}[1][]{%
  \PTDrawProcessMPO[joint=true,chi=false,tags=false,#1]%
}

\usepackage{xurl}
\DeclareRobustCommand{\code}{\nolinkurl}

\DeclareSymbolFont{usualmathcal}{OMS}{cmsy}{m}{n}
\DeclareSymbolFontAlphabet{\mathcal}{usualmathcal}

\fancypagestyle{SPstyle}{
\fancyhf{}
\lhead{\colorbox{scipostdeepblue}{\bf \color{white} ~SciPost Physics Codebases }}
\rhead{{\bf \color{scipostdeepblue} ~Submission }}

\fancyfoot[C]{\textbf{\thepage}}
}

\newcommand{\sutd}{Singapore University of Technology and Design, Singapore}
\newcommand{\tum}{Technical University of Munich, Munich, Germany}
\newcommand{\monash}{Monash University, Melbourne, Australia}
\newcommand{\astar}{Agency for Science, Technology and Research (A*STAR), Singapore}
\newcommand{\cqt}{Centre for Quantum Technologies, Singapore}
\newcommand{\majulab}{MajuLab, CNRS-UNS-NUS-NTU International Joint Research Unit, Singapore}

\colorlet{tociconcolor}{red!50!black}
\newlength{\tociconside}
\DeclareRobustCommand{\tociconbox}[1]{%
  \begingroup
  \setlength{\tociconside}{1em}%
  \begin{tikzpicture}[
      color=tociconcolor,
      line cap=round,
      line join=round,
      x=\tociconside,
      y=\tociconside,
      baseline=0pt,
    ]
    \path[use as bounding box] (0,0) rectangle (1,1);
    #1
  \end{tikzpicture}%
  \endgroup
}
\DeclareRobustCommand{\tocnotebook}{%
  \tociconbox{%
    \draw[line width=0.08\tociconside, rounded corners=0.08\tociconside]
      (0.35,0.00) rectangle (0.96,0.84);
    \fill[white, rounded corners=0.08\tociconside]
      (0.26,0.08) rectangle (0.88,0.92);
    \draw[line width=0.08\tociconside, rounded corners=0.08\tociconside]
      (0.26,0.08) rectangle (0.88,0.92);
    \foreach \y in {0.32,0.50,0.68}
      \draw[line width=0.15\tociconside] (0.20,\y) -- (0.30,\y);
    \draw[line width=0.07\tociconside]
      (0.42,0.58) -- (0.72,0.58)
      (0.42,0.42) -- (0.72,0.42);
  }%
}
\DeclareRobustCommand{\tocjulia}{%
  \tociconbox{%
    \fill (0.500,0.717) circle[x radius=0.215, y radius=0.215];
    \fill (0.250,0.284) circle[x radius=0.215, y radius=0.215];
    \fill (0.750,0.284) circle[x radius=0.215, y radius=0.215];
  }%
}
\DeclareRobustCommand{\toctheory}{\tocnotebook}
\DeclareRobustCommand{\tocboth}{\tocnotebook\,\tocjulia}
\newcommand{\tocmark}[1]{\texorpdfstring{\mbox{#1}\hspace{0.45em}}{}}
\newcommand{\markedsection}[2]{\section[\tocmark{#1}#2]{#2}}
\newcommand{\markedsubsection}[2]{\subsection[\tocmark{#1}#2]{#2}}
\definecolor{orchid}{cmyk}{0.32,0.64,0,0}
\definecolor{wildstrawberry}{cmyk}{0,0.96,0.39,0}

\begin{document}

\pagestyle{SPstyle}

\begin{center}{\Large \textbf{\color{scipostdeepblue}{
ProcessTensors.jl: An ITensor-native framework for non-Markovian open quantum dynamics
}}}\end{center}

\begin{center}
  \textbf{
    Gauthameshwar S.\,\orcidlink{0009-0005-9715-5758}\textsuperscript{1,2,$\star$},
    John F. Kam\,\orcidlink{0009-0008-7597-1094}\textsuperscript{4,5},
    Aaron Sander\,\orcidlink{0009-0007-9166-6113}\textsuperscript{3},
    Dario Poletti\,\orcidlink{0000-0001-5626-0176}\textsuperscript{1,2,6},
    and
    Kavan Modi\,\orcidlink{0000-0002-2054-9901}\textsuperscript{1,2,$\dagger$}
  }
\end{center}

\begin{center}
  {\bf 1} \sutd
  \\
  {\bf 2} \cqt
  \\
  {\bf 3} \tum
  \\
  {\bf 4} \monash
  \\
  {\bf 5} \astar
  \\
  {\bf 6} \majulab
  \\[\baselineskip]
  $\star$ \href{mailto:gauthameshwar_s@mymail.sutd.edu.sg}{\small gauthameshwar\_s@mymail.sutd.edu.sg}\,,\quad
  $\dagger$ \href{mailto:kavan@quantumlah.edu}{\small kavan@quantumlah.edu}
\end{center}

\section*{\color{scipostdeepblue}{Abstract}}
\textbf{\boldmath{%
We present \code{ProcessTensors.jl}, a Julia package for constructing and interrogating process tensors using ITensor. 
Alongside the software, we present the theory of quantum stochastic processes from the ground up, taking a pedagogical approach that connects mathematical expressions to tensor diagrams, tagged ITensor indices, and working code. 
Through guided examples, we demonstrate how to construct process tensors, apply sequences of quantum instruments, and design multi-time experiments using testers with ancillary quantum systems. 
While the package offers research-grade numerical tools, both the software and this paper are designed to enable students and researchers with little prior experience in the field to incorporate process tensors into their own research. 
We review the current landscape of process tensor software, benchmark our implementation of the Automated Compression of Environments (ACE) algorithm against the original C++ implementation, and outline future extensions, including improved ACE compression, driven and dissipative bath modes, Gaussian PT-TEMPO, and chain-mapped environments.
Our broader aim is to make process tensor methods accessible to a wider scientific community and encourage their development and application across diverse areas of physics. 
}}

\vspace{\baselineskip}

\noindent\textcolor{white!90!black}{%
\fbox{\parbox{0.975\linewidth}{%
\textcolor{white!40!black}{\begin{tabular}{lr}%
  \begin{minipage}{0.6\textwidth}%
    {\small Copyright attribution to authors. \newline
    This work is a submission to SciPost Physics Codebases. \newline
    License information to appear upon publication. \newline
    Publication information to appear upon publication.}
  \end{minipage} & \begin{minipage}{0.4\textwidth}
    {\small Received Date \newline Accepted Date \newline Published Date}%
  \end{minipage}
\end{tabular}}
}}
}


\vspace{10pt}
\noindent\rule{\textwidth}{1pt}
{\small\color{julialineno}%
\noindent Markers indicate whether a subsection is primarily theoretical
(\mbox{\toctheory}), focuses on Julia walkthroughs (\mbox{\tocjulia}), or both
(\mbox{\tocboth}).%
\par\vspace{4pt}}
\tableofcontents
\noindent\rule{\textwidth}{1pt}
\vspace{10pt}

\newpage
\section{Introduction}
\label{sec:intro}
In principle, describing an open quantum system is straightforward: include every particle in the universe in one enormous quantum state and evolve it according to the Schrödinger equation. 
Somewhere within that wavefunction lies everything we could wish to know about the system of interest.\footnote{Ignoring the complication stemming from measurement apparata and the so-called "measurement problem".}
In practice, however, we cannot track every surrounding particle, lattice vibration, stray electromagnetic field, or experimental imperfection, let alone calculate their joint dynamics. 
We therefore do what physicists have always done when the universe becomes inconveniently large: draw a boundary. 
The degrees of freedom we wish to study are called the \emph{system}; everything beyond this boundary is called the \emph{environment} or \emph{bath}. 
Open quantum system theory asks how the bath affects the system without requiring us to simulate the bath in all its microscopic detail. 

\begin{figure}[htbp]
    \centering
    \resizebox{0.9\textwidth}{!}{
\begingroup
\definecolor{PTMemInk}{HTML}{202D3A}
\definecolor{PTMemStateFill}{HTML}{CAEBE1}
\definecolor{PTMemStateEdge}{HTML}{037758}
\definecolor{PTMemBath}{HTML}{F0C571}
\colorlet{PTMemBathFill}{PTMemBath!42}
\definecolor{PTMemBathEdge}{HTML}{F47A00}
\definecolor{PTMemRed}{HTML}{C20047}
\definecolor{PTMemRedFill}{HTML}{FECED6}
\definecolor{PTMemPurpFill}{HTML}{D3CCFF}
\definecolor{PTMemPurpEdge}{HTML}{482BFF}
\definecolor{PTMemMap}{HTML}{A559AA}
\colorlet{PTMemMapFill}{PTMemMap!36}
\usetikzlibrary{decorations.pathmorphing}
\begin{tikzpicture}[
  x=1cm,y=1cm,
  line cap=round,line join=round,
  font=\sffamily\small,text=PTMemInk,
  pm flow/.style={draw=PTMemStateEdge,line width=2.25pt,
    shorten <=1.7mm,shorten >=1.7mm,
    -{Latex[length=3.3mm,width=2.55mm]}},
  pm memory/.style={draw=PTMemRed,line width=2.35pt,
    shorten <=1.7mm,shorten >=1.7mm,
    rounded corners=3.6mm,
    -{Latex[length=3.4mm,width=2.65mm]}},
  pm red/.style={draw=PTMemRed,line width=2.35pt,
    shorten <=0mm,shorten >=0mm,
    -{Latex[length=3.4mm,width=2.65mm]}},
  pm purp/.style={draw=PTMemPurpEdge,line width=2.35pt,
    shorten <=1.7mm,shorten >=1.7mm,
    rounded corners=3.6mm,
    -{Latex[length=3.4mm,width=2.65mm]}},
  pm purp flat/.style={draw=PTMemPurpEdge,line width=2.35pt,
    shorten <=0mm,shorten >=0mm,
    -{Latex[length=3.4mm,width=2.65mm]}},
  pm wiggle/.style={draw=PTMemPurpEdge,line width=0.95pt,
    decorate,decoration={snake,amplitude=0.72mm,segment length=2.35mm,
      pre length=0.25mm,post length=0.9mm},
    -{Latex[length=1.5mm,width=1.2mm]}},
  pm state/.style={circle,draw=PTMemStateEdge,fill=PTMemStateFill,
    line width=2.25pt,minimum size=12.5mm,inner sep=1pt,
    font=\normalsize\boldmath,text=PTMemStateEdge},
  pm map/.style={rounded corners=3.8pt,
    draw=PTMemRed,fill=PTMemRedFill,line width=2.35pt,
    minimum width=17mm,minimum height=11mm,inner sep=2pt,
    font=\large\boldmath,text=PTMemRed},
  pm map memory/.style={rounded corners=3.8pt,
    draw=PTMemPurpEdge,fill=PTMemPurpFill,line width=2.45pt,
    minimum width=17mm,minimum height=11mm,inner sep=2pt,
    font=\large\boldmath,text=PTMemPurpEdge},
  pm heading/.style={anchor=west,font=\sffamily\bfseries\normalsize},
]
\node[pm heading] at (0,7.05) {(a)\quad Markovian evolution};
\fill[PTMemRedFill] (0.95,5.75) rectangle (12.15,6.55);
\shade[left color=white,right color=PTMemRedFill]
  (0.12,5.75) rectangle (0.95,6.55);
\shade[left color=PTMemRedFill,right color=white]
  (12.15,5.75) rectangle (12.98,6.55);
\draw[PTMemRed,line width=2.35pt] (0.95,6.55) -- (12.15,6.55);
\draw[PTMemRed,line width=2.35pt] (0.95,5.75) -- (12.15,5.75);
\foreach \k in {1,...,7}{
  \pgfmathsetmacro{\op}{\k/7}
  \pgfmathsetmacro{\xa}{0.12+0.118*(\k-1)}
  \pgfmathsetmacro{\xb}{0.12+0.118*\k}
  \draw[PTMemRed,line width=2.35pt,opacity=\op] (\xa,6.55) -- (\xb,6.55);
  \draw[PTMemRed,line width=2.35pt,opacity=\op] (\xa,5.75) -- (\xb,5.75);
  \pgfmathsetmacro{\xc}{12.98-0.118*(\k-1)}
  \pgfmathsetmacro{\xd}{12.98-0.118*\k}
  \draw[PTMemRed,line width=2.35pt,opacity=\op] (\xd,6.55) -- (\xc,6.55);
  \draw[PTMemRed,line width=2.35pt,opacity=\op] (\xd,5.75) -- (\xc,5.75);
}
\node[align=center,font=\sffamily\bfseries,text=PTMemRed,anchor=west]
  at (13.32,6.15) {Bath\\memory};
\node[pm state] (pm-a0) at (1,4.55) {$\rho_S(t_0)$};
\node[pm map]   (pm-a01) at (3.5,4.55) {$\Lambda_{1:0}$};
\node[pm state] (pm-a1) at (6,4.55) {$\rho_S(t_1)$};
\node[pm map]   (pm-a12) at (8.5,4.55) {$\Lambda_{2:1}$};
\node[pm state] (pm-a2) at (11,4.55) {$\rho_S(t_2)$};
\draw[pm flow] (pm-a0.east) -- (pm-a01.west);
\draw[pm flow] (pm-a01.east) -- (pm-a1.west);
\draw[pm flow] (pm-a1.east) -- (pm-a12.west);
\draw[pm flow] (pm-a12.east) -- (pm-a2.west);
\draw[pm flow] (pm-a2.east) -- (12.22,4.55);
\foreach \x in {12.52,12.77,13.02}
  \fill[PTMemStateEdge] (\x,4.55) circle[radius=0.055];
\node[anchor=west,font=\sffamily\bfseries,text=PTMemStateEdge] at (13.32,4.55) {System};
\draw[pm memory,shorten <=0mm,shorten >=0mm] (0.40,6.15) -- (3.28,6.15);
\draw[pm memory] (pm-a01.north) -- (3.5,6.15) -- (4.55,6.15);
\draw[pm memory,shorten <=0mm,shorten >=0mm] (4.55,6.15) -- (8.28,6.15);
\draw[pm memory] (pm-a12.north) -- (8.5,6.15) -- (9.55,6.15);
\draw[pm memory,shorten <=0mm,shorten >=0mm] (9.55,6.15) -- (12.05,6.15);

\node[pm heading] at (0,2.88) {(b)\quad Non-Markovian evolution};

\fill[PTMemPurpFill] (0.95,0.72) rectangle (12.15,1.40);
\shade[bottom color=PTMemPurpFill,top color=PTMemRedFill]
  (0.95,1.40) rectangle (12.15,1.64);
\fill[PTMemRedFill] (0.95,1.64) rectangle (12.15,2.32);
\foreach \k in {1,...,8}{
  \pgfmathsetmacro{\op}{\k/8}
  \pgfmathsetmacro{\xa}{0.12+0.10375*(\k-1)}
  \pgfmathsetmacro{\xb}{0.12+0.10375*\k}
  \fill[PTMemPurpFill,opacity=\op] (\xa,0.72) rectangle (\xb,1.40);
  \shade[bottom color=PTMemPurpFill,top color=PTMemRedFill,opacity=\op]
    (\xa,1.40) rectangle (\xb,1.64);
  \fill[PTMemRedFill,opacity=\op] (\xa,1.64) rectangle (\xb,2.32);
  \pgfmathsetmacro{\xc}{12.98-0.10375*(\k-1)}
  \pgfmathsetmacro{\xd}{12.98-0.10375*\k}
  \fill[PTMemPurpFill,opacity=\op] (\xd,0.72) rectangle (\xc,1.40);
  \shade[bottom color=PTMemPurpFill,top color=PTMemRedFill,opacity=\op]
    (\xd,1.40) rectangle (\xc,1.64);
  \fill[PTMemRedFill,opacity=\op] (\xd,1.64) rectangle (\xc,2.32);
}
\draw[PTMemRed,line width=2.35pt] (0.95,2.32) -- (12.15,2.32);
\draw[PTMemPurpEdge,line width=2.35pt] (0.95,0.72) -- (12.15,0.72);
\foreach \k in {1,...,7}{
  \pgfmathsetmacro{\op}{\k/7}
  \pgfmathsetmacro{\xa}{0.12+0.118*(\k-1)}
  \pgfmathsetmacro{\xb}{0.12+0.118*\k}
  \draw[PTMemRed,line width=2.35pt,opacity=\op] (\xa,2.32) -- (\xb,2.32);
  \draw[PTMemPurpEdge,line width=2.35pt,opacity=\op] (\xa,0.72) -- (\xb,0.72);
  \pgfmathsetmacro{\xc}{12.98-0.118*(\k-1)}
  \pgfmathsetmacro{\xd}{12.98-0.118*\k}
  \draw[PTMemRed,line width=2.35pt,opacity=\op] (\xd,2.32) -- (\xc,2.32);
  \draw[PTMemPurpEdge,line width=2.35pt,opacity=\op] (\xd,0.72) -- (\xc,0.72);
}
\node[align=center,font=\sffamily\bfseries,text=PTMemPurpEdge,anchor=west]
  at (13.32,1.52) {Bath\\memory};

\node[pm map memory] (pm-b01) at (3.5,-0.40) {$\Lambda_{1:0}$};
\node[pm map memory] (pm-b12) at (8.5,-0.40) {$\Lambda_{2:1}$};

\draw[pm red] (0.40,1.98) -- (2.50,1.98);
\draw[pm red] (2.85,1.98) -- (5.40,1.98);
\draw[pm red] (5.75,1.98) -- (8.20,1.98);
\draw[pm red] (8.55,1.98) -- (12.05,1.98);
\draw[pm purp flat] (0.40,1.12) -- (1.55,1.12);
\draw[pm purp] (1.85,1.12) -- (2.82,1.12) -- ([xshift=-6.8mm]pm-b01.north);
\draw[pm purp flat] (3.12,1.12) -- (3.88,1.12);
\draw[pm purp] ([xshift=6.8mm]pm-b01.north) -- (4.18,1.12) -- (5.15,1.12);
\draw[pm purp flat] (5.48,1.12) -- (6.52,1.12);
\draw[pm purp] (6.85,1.12) -- (7.82,1.12) -- ([xshift=-6.8mm]pm-b12.north);
\draw[pm purp flat] (8.12,1.12) -- (8.88,1.12);
\draw[pm purp] ([xshift=6.8mm]pm-b12.north) -- (9.18,1.12) -- (10.15,1.12);
\draw[pm purp flat] (10.48,1.12) -- (12.05,1.12);
\foreach \x in {1.45,3.50,5.55,7.60,9.65,11.70}
  \draw[pm wiggle] (\x,1.22) -- (\x,1.86);

\draw[pm flow] (0.28,-0.40) -- (pm-b01.west);
\draw[pm flow] (pm-b01.east) -- (pm-b12.west);
\draw[pm flow] (pm-b12.east) -- (12.22,-0.40);
\foreach \x in {12.52,12.77,13.02}
  \fill[PTMemStateEdge] (\x,-0.40) circle[radius=0.055];
\node[anchor=west,font=\sffamily\bfseries,text=PTMemStateEdge] at (13.32,-0.40) {System};

\foreach \x/\k in {1/0,6/1,11/2}{
  \node[pm state,font=\small\boldmath] (pm-b\k) at (\x,-1.50) {$A_{\k}(t_{\k})$};
  \draw[draw=PTMemStateEdge,line width=1.85pt] (pm-b\k.north) -- (\x,-0.40);
  \draw[draw=PTMemStateEdge,fill=white,line width=2.2pt]
    (\x,-0.40) circle[radius=2.5mm];
}
\end{tikzpicture}
\endgroup}
    \caption{Two ways in which the environment can influence the evolution of an open quantum system.
    (a) In a Markovian process, the present system state is sufficient to determine the next step, and the evolution can be written as successive maps acting on the system alone.
    (b) In a non-Markovian process, an interaction can leave information in the bath which persists across later times and can later influence the system again.
    Some of it can go to a part of the bath without returning to the system.}
    \label{fig:process-memory-cartoon}
\end{figure}
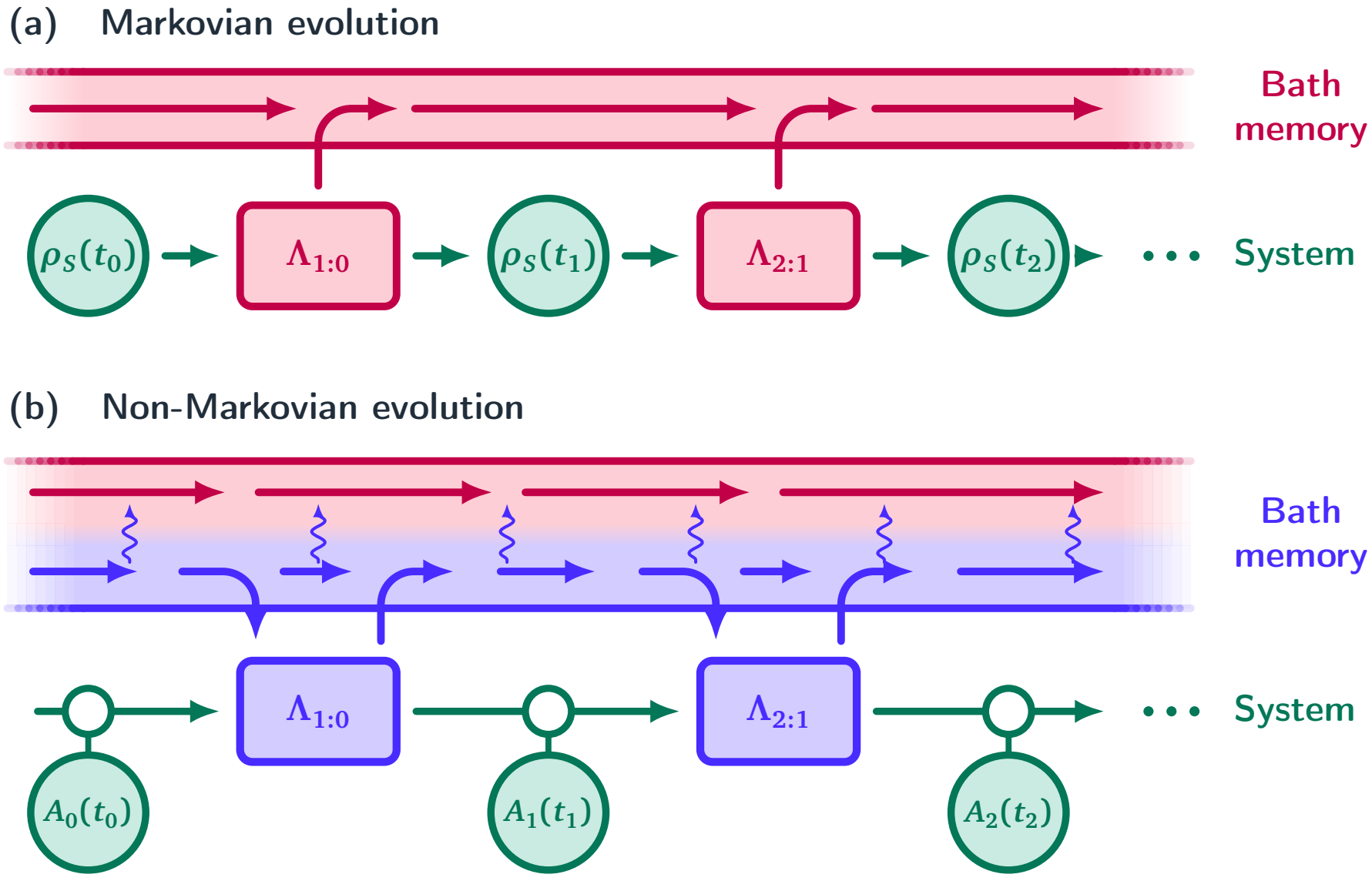

Drawing a boundary between the system and its environment, however, does not prevent information from crossing it.
In Markovian dynamics, any information about the system's past that is lost to the environment has no further bearing on its future evolution, as illustrated in Fig.~\ref{fig:process-memory-cartoon}(a).
The situation becomes more interesting when the imprint left by the system on its environment can, in turn, influence the system at a later time, as illustrated in Fig.~\ref{fig:process-memory-cartoon}(b).
Consequently, two systems in exactly the same state at a given time can evolve quite differently depending on their respective histories.
Such dynamics are called \emph{non-Markovian}.
Over the past several decades, considerable effort has gone into developing analytical and numerical methods to calculate the reduced dynamics of open quantum systems in the presence of environmental memory~\cite{rivasQuantumNonMarkovianityCharacterization2014, devegaDynamicsNonMarkovianOpen2017}.

Suppose, then, that we have succeeded in calculating the reduced state of the system at \emph{every} time. 
Is this sufficient to fully describe its dynamics? We can certainly calculate the expectation value of any system observable at any given time. 
What we cannot infer, in general, from this sequence of states alone is how the system will respond if we intervene along the way~\cite{alonsoMultipleTimeCorrelationFunctions2005, ishizakiNonperturbativeNonMarkovianQuantum2008}. 
In the presence of memory, the response to an intervention can depend on the history of earlier interventions, giving rise to temporal correlations not captured by the reduced states alone. 
This limitation is common to both classical and quantum stochastic processes.

Indeed, temporal correlations are central to many problems in physics, from understanding the response of a system to a sequence of laser pulses to characterising correlations between successive measurement outcomes, even when the system is reset after each measurement. 
More precisely, multi-time correlation functions of the form \(\langle A_n(t_n)\cdots A_1(t_1)A_0(t_0)\rangle\) play an important role in nonlinear response theory, multidimensional spectroscopy, quantum control, noise spectroscopy, and the study of many-body dynamics~\cite{garbelliniUniformProcessTensor2026, butlerOptimizingPerformanceQuantum2024, leroseInfluenceMatrixApproach2021}. 
They can also reveal how information accumulated in the environment over several interactions shapes the subsequent dynamics of the system~\cite{luppiQuantifyingMultitimeMemory2026}.

We are thus led back to our original motivation for drawing a boundary between the system and its environment. 
Our task is to eliminate the microscopic degrees of freedom of the environment while retaining all the information needed to account for the temporal correlations accessible through experiments on the system. 
This is precisely what the process tensor framework achieves~\cite{pollockNonMarkovianQuantumProcesses2018, milzQuantumStochasticProcesses2021}. 
Returning to Fig.~\ref{fig:process-memory-cartoon}(b), the idea is to trace out the environment while leaving open the choice of operations \(\{\mathcal{A}_0,\ldots,\mathcal{A}_n\}\) performed on the system at different times. 
The resulting object, called the \emph{process tensor}, encodes the influence of the environment across time. 
Once constructed, the same process tensor can be interrogated with different sequences of preparations, measurements, and control operations, allowing us to simulate a wide range of experiments without revisiting the microscopic dynamics of the environment.

Keeping track of the numerous temporal correlations in the process tensor framework comes at a cost. 
In the worst case, a dense process tensor grows exponentially. 
Moreover, the information connecting different times can be genuinely quantum in character~\cite{milzGenuineMultipartiteEntanglement2021a, tarantoCharacterisingHierarchyMultitime2024, giarmatziWitnessingQuantumMemory2021, ExperimentalDemonstrationInstrumentSpecific}. 
In such cases, the resulting multi-time statistics need not admit an efficient description as an ordinary classical stochastic process: sampling from a quantum process can itself become as hard as sampling from a classically intractable many-body quantum state~\cite{aloisioSamplingComplexityOpen2023}.
This distinction is especially important because quantum interventions are generally invasive, so measurements and controls can modify the subsequent statistics rather than merely reveal pre-existing classical variables~\cite{milzQuantumStochasticProcesses2021,ExperimentalDemonstrationInstrumentSpecific}.
Some problems also require long temporal windows, either because environmental memory persists across many interventions or because the physics of interest emerges only at late times, as in steady-state correlations, emission spectra, or long-lived memory effects. 
It is therefore important to control the complexity of the process tensor in these settings.

The challenge of retaining rich temporal structure is closely analogous to representing rich entanglement structures in a many-body quantum state. 
A generic wavefunction grows exponentially with system size, while many physically relevant states often explore only a much smaller part of this space because their spatial correlations and entanglement possess considerable structure~\cite{verstraeteMatrixProductStates2006,schollwockDensitymatrixRenormalizationGroup2011,orusPracticalIntroductionTensor2014a}. 
Matrix Product States (MPS) and related tensor network representations exploit this structure to replace an exponentially large many-body object by a network of smaller tensors whose internal dimensions retain the relevant correlations~\cite{eisertColloquiumAreaLaws2010}. 

For a process tensor, the analogous compression takes place along time rather than space. 
Instead of storing every possible temporal correlation explicitly, a tensor network can retain the smaller effective space through which information is carried between different parts of the process. 
Constructing this compact representation from the original bath dynamics is, however, often the most demanding part of the calculation: the representation must be obtained without first building the exponentially large multi-time tensor it is intended to avoid. 
Much of the numerical development in this field has therefore focused on methods for eliminating and compressing environmental degrees of freedom while retaining their relevant temporal influence. 
This has prompted a growing effort to use tensor network software to represent complex quantum dynamics in the process tensor framework. 
Such constructions have made calculations involving strong coupling and environmental memory possible in settings where explicitly tracking the joint system--environment state would be impractical~\cite{cygorekSublinearScalingNonMarkovian2024,keelingProcessTensorApproaches2025,lacroixTensorNetworkMethods2026}.

This paper contributes to the growing collection of software packages for representing process tensors. 
\code{ProcessTensors.jl} is a Julia package for constructing and working with tensor-network representations of multi-time quantum processes.
Before describing the capabilities of the package itself, Sec.~\ref{sec:intro-construction} reviews the main numerical constructions and existing software used to obtain such representations from different classes of environments.
Section~\ref{sec:intro-software} then places \code{ProcessTensors.jl} within this landscape, outlining its current scope and directions for extension.

\subsection{Process tensor construction and the software landscape}
\label{sec:intro-construction}
\begin{figure}[H]
    \centering
    \includegraphics[width=\linewidth]{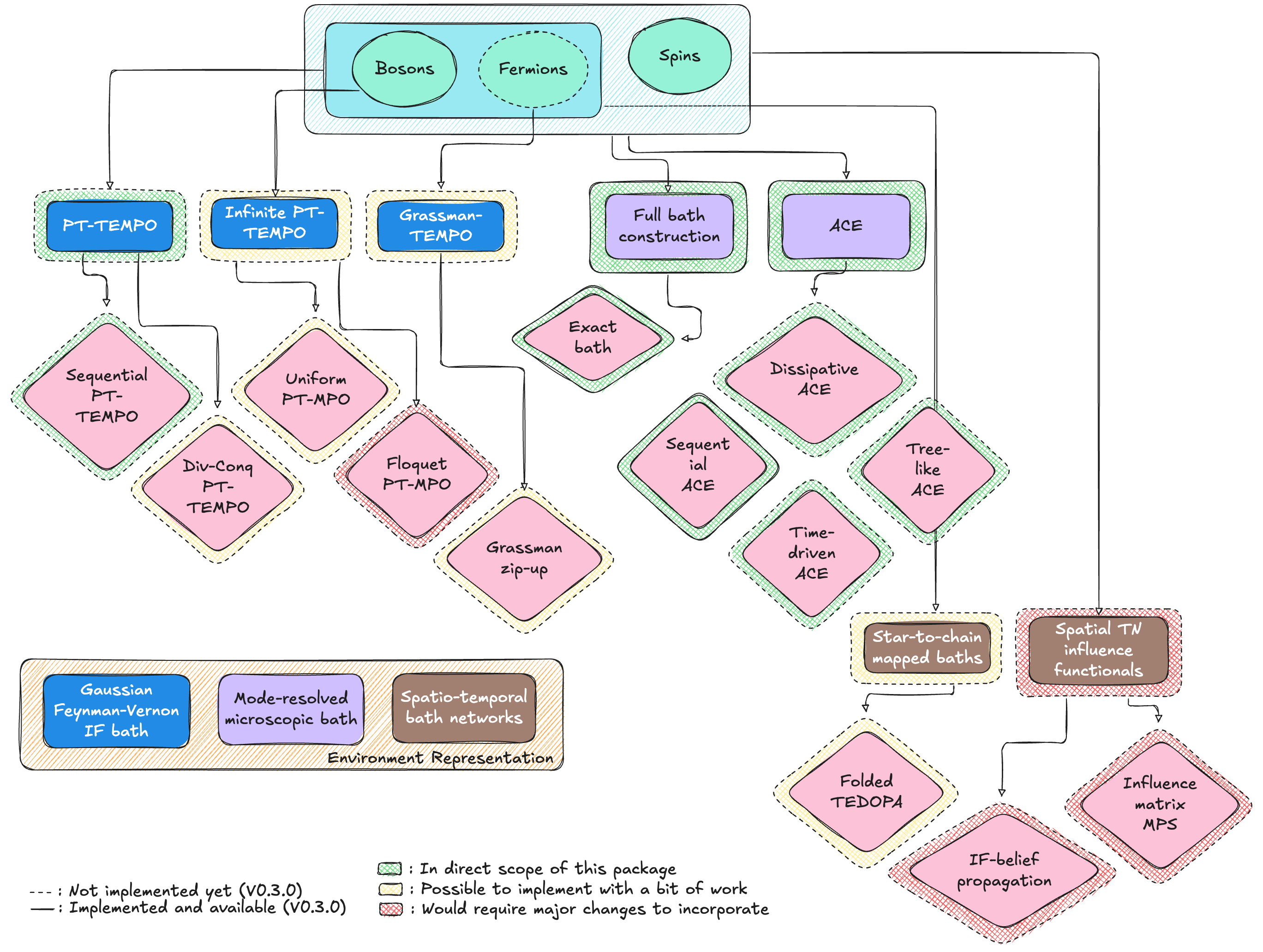}
    \caption{Overview of existing tensor-network routes to construct a process tensor.
    The diamonds identify construction and evaluation schemes or specialisations within these families; their roles are described in the text.
    Solid and dashed outlines distinguish whether a method is available in \code{ProcessTensors.jl} v0.3.0.}
    \label{fig:pt-construction-map}
\end{figure}

A particularly useful tensor network representation is to arrange the process tensor as a Matrix Product Operator (MPO) along the time direction, giving a Process Tensor Matrix Product Operator (PT-MPO).
Instead of storing the complete multi-time tensor explicitly, each intervention time is represented by a small local tensor, while the internal bonds joining neighbouring tensors carry the correlations needed to connect earlier and later timesteps of the process~\cite{jorgensenExploitingCausalTensor2019}.
When these temporal correlations are compressible, the bond spaces provide an effective dimensional reduction of the full multi-time object, with their dimensions controlling how much information must be retained across different temporal cuts. 
The resulting network must still represent a valid quantum process, respecting the appropriate positivity, normalisation, and causal constraints of multi-time maps~\cite{pollockNonMarkovianQuantumProcesses2018,milzQuantumStochasticProcesses2021,GuideHigherOrderQuantum}.
An MPO is not the only possible tensor network geometry: tree-like constructions can reorganise how different contributions are combined, while more general spatio-temporal networks can retain structure in both the bath and time directions~\cite{dowlingCapturingLongRangeMemory2024,TensorNetworkSimulation,keelingProcessTensorApproaches2025}. 
Here we focus primarily on the PT-MPO representation because it provides a common temporal object that can subsequently be connected to preparations, controls, measurements, and other interventions. 

The remaining question is how to obtain this compressed temporal network from the physical environment in the first place. 
As summarised in Fig.~\ref{fig:pt-construction-map}, the answer depends strongly on which bath's structures can be exploited. 
If its influence is characterised efficiently by Gaussian correlation functions, these correlations can be converted directly into a temporal influence network; if the individual microscopic bath constituents are important, their separate influences can instead be constructed and combined; and if the environment has an essential spatial or many-body structure of its own, that structure can be retained while its surrounding network is contracted into a temporal influence on the system. 
Over the past several years, all these routes have led to a family of compression algorithms and software packages that differ in how they construct the same kind of useful object: a manageable representation of the bath's multi-time influence. 
We shall briefly look into the main algorithms and existing software that exist for this purpose. 

\textbf{\emph{Gaussian bath correlations:}}
The blue branch (left) of Fig.~\ref{fig:pt-construction-map} starts from environments whose influence can be described through Gaussian correlation functions.
For a linearly coupled Gaussian bath, whose fluctuations are
fully characterised by its mean and two-point correlation functions, its degrees of freedom can be removed analytically while retaining correlations between the system at different times~\cite{feynmanTheoryGeneralQuantum1963}.
The method, \textit{time-evolving matrix product operator} (TEMPO), exploits this to compress the temporal correlations into a tensor network~\cite{strathearnEfficientNonMarkovianQuantum2018}. 
A process tensor version of TEMPO, called PT-TEMPO, leaves the system intervention slots open and thereby constructs multi-time processes~\cite {jorgensenExploitingCausalTensor2019}. 
The corresponding construction is implemented in the \textit{open-source Python package} \code{OQuPy}, together with tools for dynamics and multi-time correlations~\cite{fuxOQuPyPythonPackage2024}. 

Different contraction strategies then appear as the lower leaves of the same branch. 
\textit{Sequential} PT-TEMPO builds the temporal network step by step, while \textit{divide-and-conquer} methods combine larger temporal blocks to accelerate the construction~\cite{cygorekSublinearScalingNonMarkovian2024, guoEfficientConstructionFeynmanVernon2024}.
For environments with repeated long-time structure, \textit{infinite} or \textit{uniform} PT-MPO constructions avoid explicitly rebuilding the same tensors at every time step and are implemented, for example, in \code{UniformTEMPO.jl}~\cite{OpenQuantumSystem,UniformTEMPOSoftware}; the same idea can also be adapted to periodically driven Floquet problems~\cite{mickiewiczExactFloquetDynamics2026}.

Fermionic baths require an additional treatment of particle anticommutation.
Grassmann-TEMPO introduces Grassmann variables to preserve this structure while constructing the temporal tensor network~\cite{GrassmannTimeevolvingMatrix,GrassmannTimeevolvingMatrixa}, with ``zip-up'' contractions and infinite-time variants providing efficient routes to observables and steady-state impurity problems~\cite{InfiniteGrassmannTimeevolving,thoennissNonequilibriumQuantumImpurity2023,ngRealtimeEvolutionAnderson2023}.
Broader collections of influence-functional and path-integral methods are also available in \code{QuantumDynamics.jl} and \code{PathSum}~\cite{boseQuantumDynamicsjlModularApproach2023,kunduPathSumFortranSuite2023}.
This route is particularly attractive when the bath is naturally specified through correlation functions rather than through its individual microscopic constituents.

\textbf{\emph{Mode-resolved microscopic baths:}}
The purple branch (middle) of Fig.~\ref{fig:pt-construction-map} instead starts from the bath degrees of freedom themselves, which we refer to as \emph{modes}.
These may be spins, truncated oscillators, or other finite-dimensional constituents, and they need not obey Gaussian statistics.
For a sufficiently small bath, the full system--bath evolution can be calculated directly, and the bath traced out afterwards, giving the ``full bath construction'' in Fig.~\ref{fig:pt-construction-map}.
This provides a useful reference, but becomes expensive as the bath Hilbert space grows.

Automated Compression of Environments (ACE) makes this idea scalable by first constructing a small process tensor for each individual bath mode, which records how that mode influences the system across time.
These ``mini'' process tensors are then combined and compressed as more bath modes are added, gradually building up the temporally correlated process tensor of the full environment~\cite{cygorekSimulationOpenQuantum2022}.
Sequential ACE incorporates these contributions one after another, whereas tree-like ACE combines groups of modes hierarchically before merging them into the final process tensor~\cite{TreelikeProcessTensor}.

The same framework extends naturally to cases where individual modes are driven or under dissipation, yielding the time-driven and dissipative ACE branches shown in the figure~\cite{cygorekSimulationOpenQuantum2022,cygorekACEGeneralpurposeNonMarkovian2024}.
The C++ \code{ACE} toolkit implements these mode-resolved constructions and also provides Gaussian-bath PT-MPO methods, together with tools for storing, reusing, and combining the resulting environmental tensors~\cite{cygorekACEGeneralpurposeNonMarkovian2024}.
This microscopic route is therefore useful when the identity and dynamics of the individual bath constituents are themselves important to the physical problem.

\textbf{\emph{Spatio-temporal bath networks:}}
The brown branch (right) of Fig.~\ref{fig:pt-construction-map} exploits structure in how the bath degrees of freedom are connected.
For free bosonic or fermionic reservoirs, star-to-chain mappings can reorganise a bath that is directly coupled to the system into a one-dimensional nearest-neighbour chain, where standard tensor-network techniques can be applied~\cite{chinExactMappingSystemreservoir2010,priorEfficientSimulationStrong2010}.
\code{MPSDynamics.jl} provides open-source simulations of such mapped environments using the Time-Evolving Density operator with Orthogonal Polynomials Algorithm (TEDOPA) at finite temperature~\cite{lacroixMPSDynamicsjlTensorNetwork2024}. To obtain a process tensor rather than only the joint system--bath dynamics, the resulting bath network must then be contracted while leaving the system's intervention times open.
Folding the forward and backward evolution networks in this way leads to the ``folded TEDOPA'' route shown in Fig.~\ref{fig:pt-construction-map}~\cite{yeConstructingTensorNetwork2021,cerezo-roquebrunSpatiotemporalTensornetworkApproaches2025}.

For environments that are already interacting many-body lattices, influence-matrix methods instead contract the surrounding space-time network and retain only its temporal influence on the subsystem of interest~\cite{leroseInfluenceMatrixApproach2021,yeConstructingTensorNetwork2021}.
These influence matrices can themselves be represented as MPOs, while influence-functional (IF) belief propagation extends the same idea to larger spatial networks by passing temporal influence information between neighbouring regions~\cite{IMCodeSoftware,SimulatingQuantumDynamics}.
These methods are particularly useful when the bath cannot naturally be reduced to independent modes because its own spatial dynamics form an essential part of the memory seen by the system.

\subsection{\texttt{ProcessTensors.jl}: a tensor-network framework for multi-time quantum processes}
\label{sec:intro-software}

In this work, we introduce \texttt{ProcessTensors.jl}, an open-source Julia package for constructing, compressing, and interrogating quantum stochastic processes using tensor networks. Built on \texttt{ITensors.jl}, the package provides a common framework for two complementary tasks. The first is to construct a process tensor from a microscopic model of the system and its environment. The second is to use the resulting process tensor to design and simulate multi-time experiments involving measurements, control operations, and ancillary quantum systems. A central feature of our approach is that these two tasks can be performed independently, allowing the same process tensor to be reused across a wide range of experiments.

The current release, \code{v0.3.0}, provides direct finite-bath construction and sequential ACE for spin and truncated bosonic environments, together with the common PT-MPO interface used by the rest of the package.
Figure~\ref{fig:pt-construction-map} also shows how we envisage this framework growing beyond the constructions available today.
Green regions denote extensions that largely reuse the present PT-MPO machinery; yellow regions require a new construction algorithm, algebra, or process representation before their output can be passed to the existing experiment layer; red regions indicate broader frameworks that would require substantial new numerical machinery beyond the present scope of the package.
This distinction is important because the construction of the environmental influence and the experiments performed with it remain separate: a new constructor need not require a new language for measurements, controls, or observables once it can supply a compatible process tensor.

The road map in Sec.~\ref{sec:roadmap} develops these possibilities in detail, including extensions of ACE, Gaussian influence-functional constructions, infinite-time representations, fermionic processes, and spatio-temporal routes.
The same separation also allows us to go beyond independent interventions through \emph{testers}, where an ancillary quantum system is retained between different intervention times.
A tester can therefore carry information---and even quantum correlations---from one experimental operation to the next, while the environmental memory remains stored separately in the process tensor.
This gives the package a common tensor-network language not only for constructing a non-Markovian process, but also for asking increasingly sophisticated questions of it.

The paper is organised to develop this connection between physical ideas, tensor networks, and their implementation step by step. 
Throughout both the package and this paper, we keep the connection between the physical operation, its tensor diagram, and the corresponding code explicit, so that the reader can move naturally between the formalism and a working calculation.
Sections~\ref{sec:liouville-foundations} and~\ref{sec:process-tensors} introduce the Liouville-space and tensor-network language needed to understand what a process tensor is, how it is represented as a PT-MPO, and how the direct and ACE constructions build it.
Section~\ref{sec:quantum-instruments} then introduces quantum instruments and testers, showing how the open intervention slots of the process tensor become actual multi-time experiments in the software.
Section~\ref{sec:pt-workflows} puts these ingredients together in worked examples, including central-spin dynamics, repeated Ramsey measurements with resets, two-time correlations, and control assisted by an ancillary memory.
Section~\ref{sec:ace-benchmarks} examines the numerical side of these calculations---time-step errors, compression, computational cost, and comparisons with direct joint evolution and the C++ \code{ACE} toolkit---while Sec.~\ref{sec:roadmap} returns to Fig.~\ref{fig:pt-construction-map} and discusses how the present framework can be extended along the routes introduced above.

To make the paper useful to readers with different backgrounds, the notebook marker (\mbox{\toctheory}) identifies theory-focused sections, the Julia marker (\mbox{\tocjulia}) highlights implementation walkthroughs, and the combined marker (\mbox{\tocboth}) marks places where the two are developed together.
A reader meeting process tensors for the first time can therefore follow the physical ideas from the theory into the code in sequence, while an experienced user can move directly to the constructions, experiments, benchmarks, or extension points most relevant to their own work.

\section{From tensor diagrams to Liouville-space MPS and MPOs}
\label{sec:liouville-foundations}

The process tensor is a map acting on other maps.
Before constructing such an object, it is useful to place density matrices and quantum operations on equal footing as vectors and linear operators acting on them.
Moving to the Liouville space does precisely this: density matrices become state-like vectors, while operations on density matrices become ordinary linear operators.
This change of language is especially natural for tensor networks, because the same ideas can be read in three equivalent ways---as an equation, as a tensor diagram, and as the corresponding \code{ITensor} code.
We develop these three descriptions together below.
Our graphical conventions are adapted from the open-system tensor calculus of Ref.~\cite{woodTensorNetworksGraphical2015}, with time and contractions drawn from right to left to match the convention used throughout this paper.
In case the readers are not familiar with ITensors and their notations of sites and indices, they are encouraged to read the ITensor documentation~\cite{fishmanITensorSoftwareLibrary2022,ITensorsDocs,ITensorMPSDocs}.
Alternatively, they can also go through the tutorials in the \href{https://gauthameshwar.github.io/ProcessTensors.jl/stable/}{stable documentation} of our package.

\markedsubsection{\tocboth}{A graphical dictionary for tensors}
\label{subsec:graphical-dictionary}

A tensor is represented by a shape with one open wire for every index.
In our conventions, the direction of a wire records which dual space that leg belongs to: a leg pointing to the left is a ket index [Fig.~\ref{fig:graphical-dictionary}a], whereas a leg pointing to the right, with a prime in its leg, is a bra index [Fig.~\ref{fig:graphical-dictionary}b].
Joining two wires means summing over their shared index.
For example, ordinary matrix multiplication,
\begin{equation}
    (AB)_{ij}
    =
    A_{ik}B_{kj},
    \label{eq:tensor-contraction}
\end{equation}
is drawn by joining the right-hand wire of \(A\) to the left-hand wire of \(B\) [Fig.~\ref{fig:graphical-dictionary}e].
Stacking two disconnected tensors vertically, with ket wires on the left and bra wires on the right, represents their tensor product [Fig.~\ref{fig:graphical-dictionary}f].
Closing the two wires of an operator on the same index with a loop gives its trace [Fig.~\ref{fig:graphical-dictionary}g],
\begin{equation}
    \operatorname{Tr}(A)
    =
    A_{ii}.
    \label{eq:graphical-trace}
\end{equation}
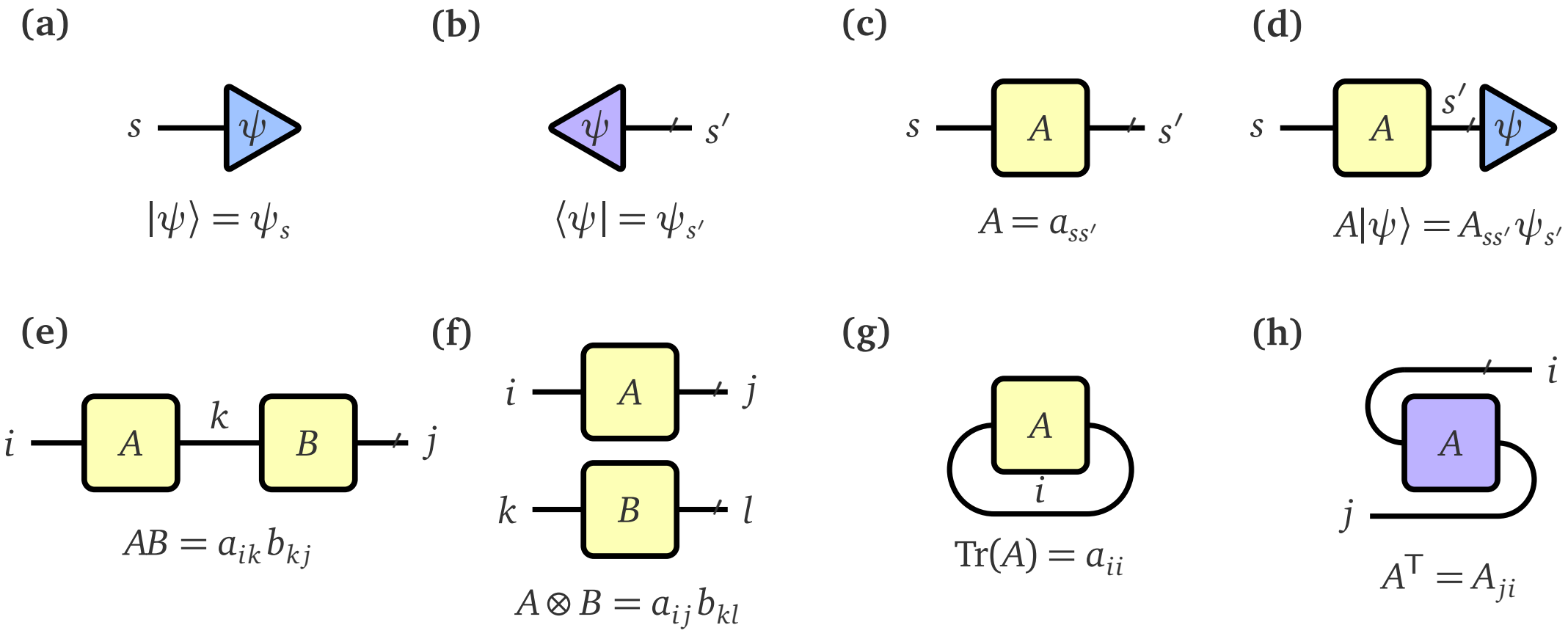
\begin{figure}[H]
    \centering
\begin{tikzpicture}[PTPicture]
  \def\cellW{3.70}%
  \def\cellHtop{2.18}%
  \def\cellHbot{2.52}%
  \def\rowOneY{3.12}
  \tikzset{
    g1lab/.style={
      font=\small\bfseries,
      text=PTLabel,
      inner sep=1.0pt,
      anchor=north west,
    },
    g1eq/.style={
      font=\small,
      text=PTLabel,
      align=center,
      inner sep=0.4pt,
      anchor=north,
    },
  }


  \begin{scope}[shift={(0, \rowOneY)}]
    \node[g1lab] at (0, \cellHtop) {(a)};
    \begin{scope}[shift={(1.85, 0.98)}]
      \PTKet{g1a}{(0.40,0.08)}{\(\psi\)}
      \draw[PTHilbertKetLeg] (g1a.west) -- ++(-0.62,0) coordinate (g1a-s);
      \PTIndexLabel[anchor=east, math={s}, xshift=-1.6pt]{g1a-s}
      \node[g1eq, below=4.0pt] at (0,-0.42) {\(\lvert\psi\rangle=\psi_{s}\)};
    \end{scope}
  \end{scope}

  \begin{scope}[shift={(3.70, \rowOneY)}]
    \node[g1lab] at (0, \cellHtop) {(b)};
    \begin{scope}[shift={(1.85, 0.98)}]
      \PTBra{g1b}{(-0.40,0.08)}{\(\psi\)}
      \draw[PTHilbertBraLeg primed] (g1b.east) -- ++(0.62,0) coordinate (g1b-sp);
      \PTIndexLabel[anchor=west, math={s'}, xshift=1.6pt]{g1b-sp}
      \node[g1eq, below=4.0pt] at (0,-0.42) {\(\langle\psi\rvert=\psi_{s'}\)};
    \end{scope}
  \end{scope}

  \begin{scope}[shift={(7.40, \rowOneY)}]
    \node[g1lab] at (0, \cellHtop) {(c)};
    \begin{scope}[shift={(1.85, 0.98)}]
      \PTOperator[minimum width=8.4mm,minimum height=8.4mm]{g1c}{(0,0.08)}{\(A\)}
      \draw[PTHilbertKetLeg] (g1c.west) -- ++(-0.52,0) coordinate (g1c-s);
      \draw[PTHilbertBraLeg primed] (g1c.east) -- ++(0.52,0) coordinate (g1c-sp);
      \PTIndexLabel[anchor=east, math={s}, xshift=-1.6pt]{g1c-s}
      \PTIndexLabel[anchor=west, math={s'}, xshift=1.6pt]{g1c-sp}
      \node[g1eq, below=4.0pt] at (0,-0.48) {\(A=a_{ss'}\)};
    \end{scope}
  \end{scope}

  \begin{scope}[shift={(11.10, \rowOneY)}]
    \node[g1lab] at (0, \cellHtop) {(d)};
    \begin{scope}[shift={(1.85, 0.98)}]
      \PTOperator[minimum width=8.4mm,minimum height=8.4mm]{g1dA}{(-0.62,0.08)}{\(A\)}
      \PTKet{g1dk}{(0.62,0.08)}{\(\psi\)}
      \draw[PTHilbertKetLeg] (g1dA.west) -- ++(-0.50,0) coordinate (g1d-s);
      \draw[PTHilbertBraLeg primed] (g1dA.east) -- (g1dk.west)
        coordinate[midway] (g1d-sp);
      \PTIndexLabel[anchor=east, math={s}, xshift=-1.6pt]{g1d-s}
      \PTIndexLabel[anchor=south, math={s'}, yshift=1.6pt]{g1d-sp}
      \node[g1eq, below=4.0pt] at (0,-0.48)
        {\(A\lvert\psi\rangle=A_{ss'}\psi_{s'}\)};
    \end{scope}
  \end{scope}


  \begin{scope}[shift={(0, 0)}]
    \node[g1lab] at (0, \cellHbot) {(e)};
    \begin{scope}[shift={(1.85, 1.22)}]
      \PTOperator[minimum width=8.4mm,minimum height=8.4mm]{g1eA}{(-0.80,0.12)}{\(A\)}
      \PTOperator[minimum width=8.4mm,minimum height=8.4mm]{g1eB}{(0.80,0.12)}{\(B\)}
      \draw[PTHilbertKetLeg] (g1eA.west) -- ++(-0.48,0) coordinate (g1e-i);
      \draw[PTBondLeg] (g1eA.east) -- (g1eB.west) coordinate[midway] (g1e-k);
      \draw[PTHilbertBraLeg primed] (g1eB.east) -- ++(0.48,0) coordinate (g1e-j);
      \PTIndexLabel[anchor=east, math={i}, xshift=-1.6pt]{g1e-i}
      \PTIndexLabel[anchor=south, math={k}, yshift=1.6pt]{g1e-k}
      \PTIndexLabel[anchor=west, math={j}, xshift=1.6pt]{g1e-j}
      \node[g1eq, below=4.0pt] at (0,-0.48) {\(AB=a_{ik}b_{kj}\)};
    \end{scope}
  \end{scope}

  \begin{scope}[shift={(3.70, 0)}]
    \node[g1lab] at (0, \cellHbot) {(f)};
    \begin{scope}[shift={(1.85, 1.22)}]
      \PTOperator[minimum width=8.4mm,minimum height=8.4mm]{g1fA}{(0,0.58)}{\(A\)}
      \PTOperator[minimum width=8.4mm,minimum height=8.4mm]{g1fB}{(0,-0.48)}{\(B\)}
      \draw[PTHilbertKetLeg] (g1fA.west) -- ++(-0.46,0) coordinate (g1f-i);
      \draw[PTHilbertBraLeg primed] (g1fA.east) -- ++(0.46,0) coordinate (g1f-j);
      \draw[PTHilbertKetLeg] (g1fB.west) -- ++(-0.46,0) coordinate (g1f-k);
      \draw[PTHilbertBraLeg primed] (g1fB.east) -- ++(0.46,0) coordinate (g1f-l);
      \PTIndexLabel[anchor=east, math={i}, xshift=-1.6pt]{g1f-i}
      \PTIndexLabel[anchor=west, math={j}, xshift=1.6pt]{g1f-j}
      \PTIndexLabel[anchor=east, math={k}, xshift=-1.6pt]{g1f-k}
      \PTIndexLabel[anchor=west, math={l}, xshift=1.6pt]{g1f-l}
      \node[g1eq, below=4.0pt] at (0,-1.02) {\(A\otimes B=a_{ij}b_{kl}\)};
    \end{scope}
  \end{scope}

  \begin{scope}[shift={(7.40, 0)}]
    \node[g1lab] at (0, \cellHbot) {(g)};
    \begin{scope}[shift={(1.85, 1.22)}]
      \PTOperator[minimum width=8.4mm,minimum height=8.4mm]{g1g}{(0,0.28)}{\(A\)}
      \PTTraceLoop{g1g}
      \PTIndexLabel[anchor=south, math={i}, yshift=0.8pt]{g1g-loopmid}
      \node[g1eq, below=5.5pt] at (g1g-loopmid)
        {\(\operatorname{Tr}(A)=a_{ii}\)};
    \end{scope}
  \end{scope}

  \begin{scope}[shift={(11.10, 0)}]
    \node[g1lab] at (0, \cellHbot) {(h)};
    \begin{scope}[shift={(1.85, 1.22)}]
      \PTOperator[fill=PTDual,minimum width=8.4mm,minimum height=8.4mm]{g1h}{(0,0.12)}{\(A\)}
      \PTTransposeBends{g1h}
      \PTIndexLabel[anchor=west, math={i}, xshift=1.6pt]{g1h-i}
      \PTIndexLabel[anchor=east, math={j}, xshift=-1.6pt]{g1h-j}
      \node[g1eq, below=4.0pt] at (0,-0.72) {\(A^{\mathsf T}=A_{ji}\)};
    \end{scope}
  \end{scope}
\end{tikzpicture}
    \caption{Graphical dictionary used throughout this work.
    (a)~A ket \(\lvert\psi\rangle\) with unprimed index \(s\), (b)~A bra \(\langle\psi\rvert\) with primed index \(s'\), (c)~An operator \(A\) with a ket wire \(s\) on the left and a bra wire \(s'\) on the right.
    (d)~Contracting the primed wire of \(A\) with \(\lvert\psi\rangle\).
    (e)~The matrix multiplication \(AB=a_{ik}b_{kj}\).
    (f)~The tensor product \(A\otimes B=a_{ij}b_{kl}\), drawn by stacking \(A\) above \(B\).
    (g)~The trace \(\operatorname{Tr}(A)=a_{ii}\).
    (h)~The transpose \(A^{\mathsf T}=A_{ji}\), obtained by bending the left and right wires in opposite directions.}
    \label{fig:graphical-dictionary}
\end{figure}

Equations~\eqref{eq:tensor-contraction} and~\eqref{eq:graphical-trace}, Fig.~\ref{fig:graphical-dictionary}, and Listing~\ref{lst:itensor-grammar} express the same basic rule: tensors contract when their indices match.
Transposing deserves one warning when we implement it in ITensor code.
For an operator with indices \(s\) and \(s'\), \code{swapinds(A, s, prime(s))} exchanges those index identities and therefore implements \(A^{\mathsf T}\).
An ITensor \code{prime} operation, by contrast, only changes the identity of an index; it does not transpose or conjugate the tensor.
Likewise, \code{dag} conjugates the entries (and reverses index directions when applicable) but does not by itself exchange the two operator indices.
This distinction becomes important when we use an unprimed index for the input and a primed copy for its output when constructing operator ITensors.\footnote{Index priming and the operations \code{dag} and \code{swapinds} are documented at \url{https://docs.itensor.org/ITensors/stable/IndexType.html} and \url{https://docs.itensor.org/ITensors/stable/ITensorType.html}.}

\begin{juliacode}[
  caption={ITensor codes to realise tensor operations in Fig.~\ref{fig:graphical-dictionary}(a)--(h).},
  label={lst:itensor-grammar},
]
using ITensors

s = Index(2, "s")

psi = ITensor([1.0, 0.0], s) # (a) ket |psi> = psi_s

psidag = dag(prime(psi)) # (b) bra <psi| = psi_s'

A = random_itensor(s, prime(s)) # (c) operator A = a_ss'

Apsi = A * prime(psi) # (d) A|psi> = A_ss' psi_s'

i = Index(2, "i")
k = Index(2, "k")
j = Index(2, "j")
AB = random_itensor(i, k) * random_itensor(k, j) # (e) AB = a_ik b_kj

l = Index(2, "l")
AxB = random_itensor(i, j) * random_itensor(k, l) # (f) A ox B = a_ij b_kl  (no shared index)

TrA = A * delta(s, prime(s)) # (g) Tr(A) = a_ii

AT = swapinds(A, s, prime(s)) # (h) AT = a_ji
\end{juliacode}
%

\markedsubsection{\tocboth}{From operator space to Liouville space}
\label{subsec:liouville-vectorisation}

Let \(\mathcal H\) be a \(d\)-dimensional Hilbert space of state vectors.
Associated with it is the operator space
\begin{equation}
    \mathcal B(\mathcal H)
    = \{A:\mathcal H\rightarrow\mathcal H\},
\end{equation}
containing all linear operators acting on \(\mathcal H\).
Density matrices, observables, Hamiltonians, and jump operators are therefore different inhabitants of the same space; the construction below is not restricted to Hermitian operators or physical states.
The operator space becomes a \(d^2\)-dimensional Hilbert space when equipped with the Hilbert--Schmidt inner product
\begin{equation}
    \langle\!\langle B\vert A\rangle\!\rangle
    = \operatorname{Tr}(B^\dagger A).
    \label{eq:hilbert-schmidt-inner-product}
\end{equation}
We refer to this operator Hilbert space as the \emph{Liouville space}, \(\mathcal L(\mathcal H)\).
The name reflects the historical description of dynamics directly in operator space, most notably through the quantum Liouville--von Neumann equation.

To use ordinary vector and tensor-network operations in this space, we choose a vector representation
\begin{equation}
    A\in\mathcal B(\mathcal H) \longmapsto \lvert A\rangle\!\rangle\in\mathcal L(\mathcal H),
\end{equation}
called \emph{vectorisation}.
This does not turn \(A\) into a new physical state; it represents the same operator as a vector in Liouville space by rearranging the elements into a vector.
In particular, density operators, observables, and non-Hermitian operators can all be vectorised in precisely the same way.
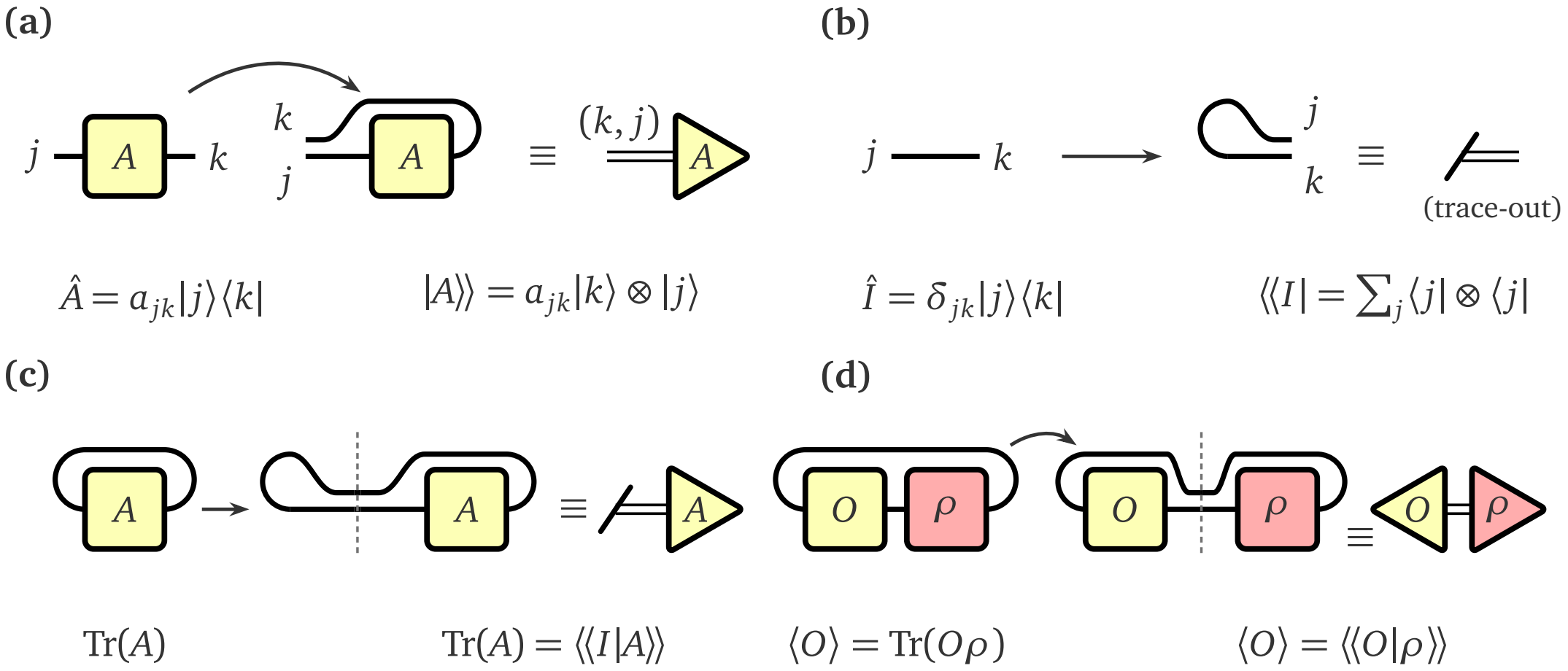
\begin{figure}[H]
    \centering
\begin{tikzpicture}[PTPicture]
  \def\cellW{7.40}%
  \def\cellH{2.95}%
  \def\rowOneY{3.20}%
  \tikzset{
    g2lab/.style={
      font=\small\bfseries,
      text=PTLabel,
      inner sep=1.0pt,
      anchor=north west,
    },
    g2eq/.style={
      font=\small,
      text=PTLabel,
      align=center,
      inner sep=0.4pt,
      anchor=north,
    },
    g2arr/.style={
      -{Stealth[length=1.8mm, width=1.25mm]},
      line width=0.90pt,
      draw=PTLabel,
    },
    g2dash/.style={
      dash pattern=on 1.5pt off 1.2pt,
      draw=black!55,
      line width=0.65pt,
    },
  }

  \begin{scope}[shift={(0, \rowOneY)}]
    \node[g2lab] at (0, \cellH) {(a)};
    \begin{scope}[shift={(3.70, 1.55)}]
      \PTOperator[minimum width=7.2mm,minimum height=7.2mm]{vA}{(-2.55,0)}{\(A\)}
      \draw[PTHilbertKetLeg] (vA.west) -- ++(-0.28,0) coordinate (vA-j);
      \draw[PTHilbertBraLeg] (vA.east) -- ++(0.28,0) coordinate (vA-k);
      \PTIndexLabel[anchor=east, math={j}, xshift=-1.2pt]{vA-j}
      \PTIndexLabel[anchor=west, math={k}, xshift=1.2pt]{vA-k}

      \PTOperator[minimum width=7.2mm,minimum height=7.2mm]{vAb}{(0.05,0)}{\(A\)}
      \PTVectoriseToKet{vAb}
      \coordinate (vAb-tl) at ($ (vAb.west) + (-\PTVecOverhang, 2*\PTVecBendR) $);
      \coordinate (vAb-elbow) at ($ (vAb.east) + (\PTVecBendR, \PTVecBendR) $);
      \coordinate (g2a-s) at ($ (vA.north east) + (2.2mm, 2.2mm) $);
      \path let
        \p1=(g2a-s),
        \p2=(vAb-tl),
        \n{d2}={\y1-\y2}
      in coordinate (g2a-e) at ($ (vAb-tl) + (-\n{d2}, \n{d2}) $);
      \draw[g2arr] (g2a-s) to[bend left=34] (g2a-e);
      \PTIndexLabel[anchor=south east, math={k}, xshift=-1.0pt, yshift=0.4pt]{vAb-bra}
      \PTIndexLabel[anchor=north east, math={j}, xshift=-1.0pt, yshift=-0.4pt]{vAb-ket}

      \PTLiouvilleKet[PTOperatorFill]{vAL}{(2.78,0)}{\(A\)}
      \draw[PTLiouvilleLeg] (vAL.west) -- ++(-0.62,0) coordinate (vAL-ell);
      \path let \p1=(vAb-elbow), \p2=(vAL-ell) in
        node[font=\small, text=PTLabel] at ({0.5*(\x1+\x2)}, 0) {\(\equiv\)};
      \PTIndexLabel[anchor=south, math={(k,j)}, yshift=1.8pt]
        {$(vAL-ell)!0.18!(vAL.west)$}

      \node[g2eq] at (-2.20,-1.05)
        {\(\hat A=a_{jk}\lvert j\rangle\langle k\rvert\)};
      \node[g2eq] at ($ (vAb)!0.5!(vAL) +(0,-1.05) $)
        {\(\lvert A\rangle\!\rangle=a_{jk}\lvert k\rangle\otimes\lvert j\rangle\)};
    \end{scope}
  \end{scope}

  \begin{scope}[shift={(7.40, \rowOneY)}]
    \node[g2lab] at (0, \cellH) {(b)};
    \begin{scope}[shift={(3.70, 1.55)}]
      \draw[PTWire]
        (-3.00,0) coordinate (Id-j) -- (-2.20,0) coordinate (Id-k);
      \PTIndexLabel[anchor=east, math={j}, xshift=-1.2pt]{Id-j}
      \PTIndexLabel[anchor=west, math={k}, xshift=1.2pt]{Id-k}

      \coordinate (Idb-w) at (0.05,0);
      \PTVectoriseIdentityToBra{Idb}{Idb-w}
      \PTIndexLabel[anchor=south west, math={j}, xshift=1.0pt, yshift=0.4pt]{Idb-ket}
      \PTIndexLabel[anchor=north west, math={k}, xshift=1.0pt, yshift=-0.4pt]{Idb-bra}
      \coordinate (Idb-left) at ($ (Idb-w) + (-\PTVecBendR, 0) $);
      \draw[g2arr] let
        \p1=(Id-k),
        \p2=(Idb-left),
        \n{mid}={0.5*(\x1+\x2)+2.0mm},
        \n{half}={(2/3)*(0.5*(\x2-\x1)-3.2mm)}
      in ({\n{mid}-\n{half}},0) -- ({\n{mid}+\n{half}},0);

      \node[font=\small, text=PTLabel] at (1.35,0) {\(\equiv\)};

      \PTTraceOut{Idslash}{(2.45,0)}
      \node[font=\scriptsize, text=PTLabel, below=6.5pt] at (2.45,0)
        {(trace-out)};

      \node[g2eq] at (-2.35,-1.05)
        {\(\hat I=\delta_{jk}\lvert j\rangle\langle k\rvert\)};
      \node[g2eq] at (1.55,-1.05)
        {\(\langle\!\langle I\rvert=\sum_j\langle j\rvert\otimes\langle j\rvert\)};
    \end{scope}
  \end{scope}

  \begin{scope}[shift={(0, 0)}]
    \node[g2lab] at (0, \cellH) {(c)};
    \begin{scope}[shift={(3.70, 1.55)}]
      \PTOperator[minimum width=7.2mm,minimum height=7.2mm]{trA}{(-2.55,0)}{\(A\)}
      \draw[PTWire]
        (trA.west)
        arc[start angle=270, delta angle=-180, radius=2.7mm]
        -- ([yshift=5.4mm]trA.east)
        arc[start angle=90, delta angle=-180, radius=2.7mm];

      \draw[g2arr] (-1.85,0) -- (-1.42,0);

      \coordinate (cI-w) at (-1.05,0);
      \PTVectoriseIdentityToBra{cI}{cI-w}
      \PTOperator[minimum width=7.2mm,minimum height=7.2mm]{trAb}{(0.55,0)}{\(A\)}
      \PTVectoriseToKet{trAb}
      \draw[PTHilbertKetLeg] (cI-ket) -- (trAb-bra);
      \draw[PTHilbertBraLeg] (cI-bra) -- (trAb-ket);
      \draw[g2dash] let
        \p1=(cI-ket),
        \p2=(trAb-bra)
      in ({0.5*(\x1+\x2)}, 0.70) -- ({0.5*(\x1+\x2)}, -0.40);

      \node[font=\small, text=PTLabel] at (1.52,0) {\(\equiv\)};

      \PTTraceOut{cslash}{(2.18,0)}
      \PTLiouvilleKet[PTOperatorFill]{cAL}{(2.72,0)}{\(A\)}
      \draw[PTLiouvilleLeg] (cslash-east) -- (cAL.west);

      \node[g2eq] at (-2.55,-1.05)
        {\(\operatorname{Tr}(A)\)};
      \node[g2eq] at (1.35,-1.05)
        {\(\operatorname{Tr}(A)=\langle\!\langle I\vert A\rangle\!\rangle\)};
    \end{scope}
  \end{scope}

  \begin{scope}[shift={(7.40, 0)}]
    \node[g2lab] at (0, \cellH) {(d)};
    \begin{scope}[shift={(3.70, 1.55)}]
      \PTOperator[fill=PTOperatorFill,minimum width=7.2mm,minimum height=7.2mm]{dO}{(-3.42,0)}{\(O\)}
      \PTOperator[fill=PTNeighbor,minimum width=7.2mm,minimum height=7.2mm]{dr}{(-2.50,0)}{\(\rho\)}
      \draw[PTBondLeg] (dO.east) -- (dr.west);
      \draw[PTWire]
        (dO.west)
        arc[start angle=270, delta angle=-180, radius=2.7mm]
        -- ([yshift=5.4mm]dr.east)
        arc[start angle=90, delta angle=-180, radius=2.7mm];

      \begingroup
      \setlength{\PTVecDipH}{2.0mm}%
      \setlength{\PTVecRun}{1.0mm}%
      \PTOperator[fill=PTOperatorFill,minimum width=7.2mm,minimum height=7.2mm]{dOb}{(-0.88,0)}{\(O\)}
      \PTVectoriseToBra{dOb}
      \PTOperator[fill=PTNeighbor,minimum width=7.2mm,minimum height=7.2mm]{drb}{(0.50,0)}{\(\rho\)}
      \PTVectoriseToKet{drb}
      \draw[PTHilbertKetLeg] (dOb-ket) -- (drb-bra);
      \draw[PTHilbertBraLeg] (dOb-bra) -- (drb-ket);
      \draw[g2dash] let
        \p1=(dOb-ket),
        \p2=(drb-bra)
      in ({0.5*(\x1+\x2)}, 0.70) -- ({0.5*(\x1+\x2)}, -0.40);
      \endgroup

      \coordinate (g2d-s) at ($ (dr.north east) + (2.2mm, 2.2mm) $);
      \coordinate (g2d-tl) at ($ (dOb.west) + (0, 2*\PTVecBendR) $);
      \path let
        \p1=(g2d-s),
        \p2=(g2d-tl),
        \n{d2}={\y1-\y2}
      in coordinate (g2d-e) at ($ (g2d-tl) + (-\n{d2}, \n{d2}) $);
      \draw[g2arr] (g2d-s) to[bend left=34] (g2d-e);

      \PTLiouvilleBra[PTOperatorFill]{dOL}{(1.68,0)}{\(O\)}
      \PTLiouvilleKet[PTNeighbor]{drL}{(2.60,0)}{\(\rho\)}
      \draw[PTLiouvilleLeg] (dOL.east) -- (drL.west);
      \node[font=\small, text=PTLabel] at ($ (drb.east)!0.5!(dOL.west) + (1.5mm,-2.6mm) $)
        {\(\equiv\)};

      \node[g2eq] at ($ (dO)!0.5!(dr) +(0,-1.05) $)
        {\(\langle O\rangle=\operatorname{Tr}(O\rho)\)};
      \node[g2eq] at ($ (drb)!0.5!(dOL) +(0,-1.05) $)
        {\(\langle O\rangle=\langle\!\langle O\vert\rho\rangle\!\rangle\)};
    \end{scope}
  \end{scope}
\end{tikzpicture}
    \caption{Vectorisation and Liouville-space closures.
    (a)~An operator \(\hat A=a_{jk}\lvert j\rangle\langle k\rvert\) is vectorised by bending the bra index \(k\) over the top, giving column-major order.
    The fused pair is a double Liouville wire.
    (b)~The identity \(\hat I=\delta_{jk}\lvert j\rangle\langle k\rvert\) is a straight wire.
    Bending the left index to the right yields the trace-out operation.
    (c)~The Hilbert-space trace is the Liouville inner product \(\operatorname{Tr}(A)=\langle\!\langle I\vert A\rangle\!\rangle\).
    (d)~An expectation value is the same contraction with an observable, \(\langle O\rangle=\langle\!\langle O\vert\rho\rangle\!\rangle\).}
    \label{fig:wire-bending-vectorisation}
\end{figure}
Different vectorisation conventions arrange the matrix entries differently.
The package follows Julia's column-major ordering.
For \(a_{jk}=\langle j\vert A\vert k\rangle\), we define
\begin{equation}
    \lvert A\rangle\!\rangle \equiv \operatorname{vec}(A)
    = \sum_{j,k} a_{jk} \lvert k\rangle\otimes\lvert j\rangle,
    \label{eq:column-vectorisation}
\end{equation}
where the first factor records the bra index \(k\) (slowest varying index) and the second the ket index \(j\) (fastest varying index), and the new double-wired index is a Liouville wire of the tuple \((k,j)\).
This is represented as a bent wire with two indices pointing in the same direction in Fig.~\ref{fig:wire-bending-vectorisation}a (note that if we bend the ket index \(k\) downwards, that would correspond to a row-major order because the tuple has \(j\) as the slowest varying index, and \(k\) as the fastest varying index, i.e. the order \((j,k)\)).
Equivalently, if we look at the matrix elements of \(A\) as a 2D array, the columns of \(A\) are stacked vertically in a column-major order:
\begin{equation}
    \begin{pmatrix}
        a_{11} & a_{12}\\
        a_{21} & a_{22}
    \end{pmatrix}
    \longmapsto
    \begin{pmatrix}
        a_{11}\\ a_{21}\\ a_{12}\\ a_{22}
    \end{pmatrix}.
    \label{eq:qubit-column-vectorisation}
\end{equation}
Thus,
\begin{equation}
    \operatorname{vec} \bigl(\lvert j\rangle\langle k\rvert\bigr)
    = \lvert k\rangle\otimes\lvert j\rangle.
\end{equation}

An important Liouville vector used repeatedly below is the vectorised identity.
Graphically, it is represented as a bent wire with two indices pointing in the same direction,
\begin{equation}
    \lvert I\rangle\!\rangle
    = \sum_j \lvert j\rangle\otimes\lvert j\rangle,
    \label{eq:vectorised-identity}
\end{equation}
as also shown in panel (b) of Fig.~\ref{fig:wire-bending-vectorisation}.
Using Eq.~\eqref{eq:hilbert-schmidt-inner-product} and substituting $B$ with the identity operator, we see in Fig.~\ref{fig:wire-bending-vectorisation}(c) that the corresponding trace operation in Liouville space is expressed as an inner product:
\begin{equation}
    \operatorname{Tr}(A)
    = \langle\!\langle I\vert A\rangle\!\rangle.
\end{equation}
The identity operator, \(I\), is the maximally mixed state up to a normalisation \(\rho_{\mathrm{mm}}=I/d\).
Vectorising it (panel~(b)) graphically yields the operation of closing a leg, or tracing out that subsystem, as illustrated in Fig.~\ref{fig:wire-bending-vectorisation}(b) and (c).
More generally, an observable \(O=O^\dagger\) closes the same Liouville leg and returns its expectation value, as depicted in Fig.~\ref{fig:wire-bending-vectorisation}(d):
\begin{equation}
    \operatorname{Tr}(\rho)
    = \langle\!\langle I\vert\rho\rangle\!\rangle, \qquad \langle O\rangle
    = \operatorname{Tr}(O\rho)
    = \langle\!\langle O\vert\rho\rangle\!\rangle.
    \label{eq:liouville-trace-expectation}
\end{equation}
Leaving the leg unclosed, as in panel~(a), instead retains the state-like object \(\lvert\rho\rangle\!\rangle\).
These closure rules, visualised in the respective panels of Fig.~\ref{fig:wire-bending-vectorisation}, will reappear when process tensor outputs are traced, measured, or left open.

Listing~\ref{lst:fig2-vectorisation} realises the four panels of Fig.~\ref{fig:wire-bending-vectorisation} with the package converters: an operator becomes a Liouville vector, the identity becomes the trace-out effect, and traces or expectation values are ordinary inner products.\footnote{\code{siteinds}, local operators, and \code{OpSum} are documented at \url{https://docs.itensor.org/ITensorMPS/stable/SiteType.html} and \url{https://docs.itensor.org/ITensorMPS/stable/OpSum.html}.}

\begin{juliacode}[
  caption={Vectorisation, the identity, and Liouville closures matching Fig.~\ref{fig:wire-bending-vectorisation}(a)--(d).},
  label={lst:fig2-vectorisation},
]
using ProcessTensors

sites = siteinds("S=1/2", 1)
sites_L = liouv_sites(sites)

A = OpSum()
A += 1.0, "Sx", 1
A_L = to_liouville(MPO(A, sites); sites=sites_L) # (a) |A>>

Id = OpSum()
Id += 1.0, "Id", 1
Id_L = to_liouville(MPO(Id, sites); sites=sites_L) # (b) <<I|

TrA = inner(Id_L, A_L) # (c) Tr(A) = <<I|A>>

rho_L = to_liouville(to_dm(MPS(sites, ["Up"])); sites=sites_L)
O = OpSum()
O += 1.0, "Sz", 1
O_L = to_liouville(MPO(O, sites); sites=sites_L)
expect_O = inner(O_L, rho_L) # (d) <O> = <<O|rho>>
\end{juliacode}
%

\markedsubsection{\tocboth}{Left and right actions}
\label{subsec:left-right-actions}

Vectorisation becomes especially useful when we want to describe an operation such as \(A\rho B\) as a linear action on the Liouville-space vector \(\lvert\rho\rangle\!\rangle\), because it brings the operations on the bra and ket bases to the same space.
This allows Hamiltonian evolution, dissipative jumps, and process tensor contractions to be written as ordinary tensor-network operations or MPOs.
The only small surprise is that multiplication from the right does not look exactly like multiplication from the left after vectorisation.
The transpose appearing below is the bookkeeping rule that keeps the two descriptions consistent.

This viewpoint is closely related to the Choi--Jamio\l{}kowski isomorphism \cite{choiCompletelyPositiveLinear1975,jamiolkowskiLinearTransformationsWhich1972}.
A linear map \(\Phi:\mathcal B(\mathcal H)\rightarrow\mathcal B(\mathcal H)\) can be represented in several equivalent ways.
It may be described by its action on operators, \[ \rho\longmapsto\Phi(\rho), \] by a Liouville-space superoperator \(\mathsf S_{\Phi}\), \[ \lvert\Phi(\rho)\rangle\!\rangle
    = \mathsf S_{\Phi}\lvert\rho\rangle\!\rangle, \] or by its Choi operator, \[
    J(\Phi)
    = (\mathcal I\otimes\Phi) \bigl( \lvert I\rangle\!\rangle \langle\!\langle I\rvert \bigr).
\]
The Liouville-space matrix and the Choi operator are two representations of the same linear map, where one can be obtained from the other via index reshuffling.
Here we primarily use the Liouville representation, in which maps act on vectorized operators by ordinary matrix multiplication.
The Choi representation is useful because it connects properties of maps to properties of operators, as discussed in Sec.~\ref{subsec:choi-instruments}.
Introductory material can be found in Refs.~\cite{nielsenQuantumComputationQuantum2010,watrousTheoryQuantumInformation2018}.

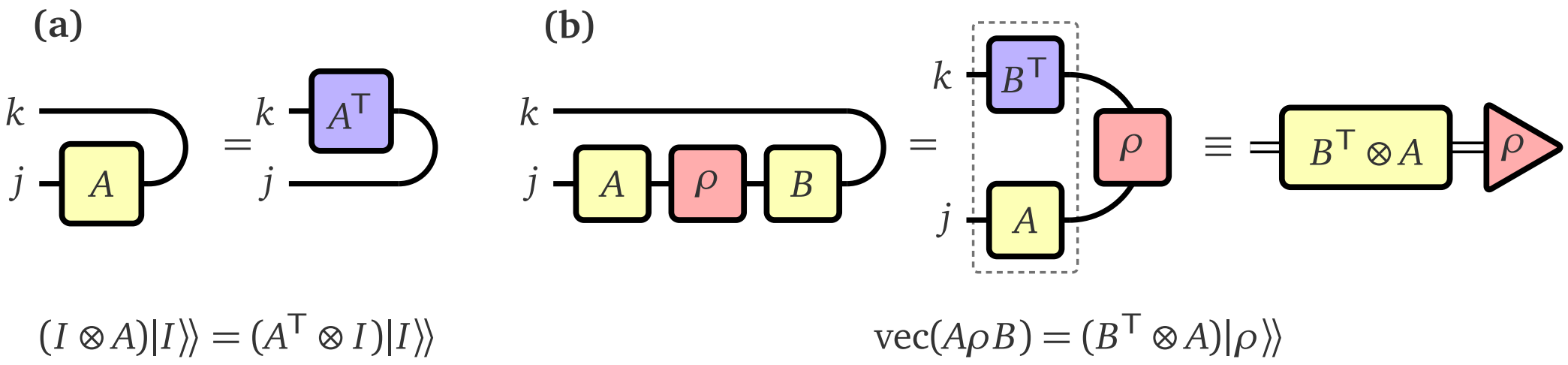
\begin{figure}[H]
    \centering
\begin{tikzpicture}[PTPicture]
  \def\railY{0.64}%
  \def\stubL{2.0mm}%
  \def\preCap{0.7mm}%
  \def\capR{3.2mm}%
  \tikzset{
    g3lab/.style={
      font=\small\bfseries,
      text=PTLabel,
      inner sep=1.0pt,
      anchor=north west,
    },
    g3eq/.style={
      font=\small,
      text=PTLabel,
      align=center,
      inner sep=0.4pt,
      anchor=north,
    },
    g3dash/.style={
      dash pattern=on 1.5pt off 1.2pt,
      draw=black!55,
      line width=0.65pt,
      rounded corners=1.2pt,
    },
  }
  \newcommand{\GThreeCap}[1]{%
    \draw[PTWire]
      (#1) arc[start angle=90, delta angle=-180, radius=\capR];
  }

  \begin{scope}[shift={(0.12, 1.28)}]
    \node[g3lab] at (-0.08, 1.58) {(a)};
    \node[g3lab] at (4.42, 1.58) {(b)};

    \PTOperator[minimum width=7.0mm,minimum height=7.0mm]{aA}{(0.58,0)}{\(A\)}
    \coordinate (aL-k) at ($(aA.west)+(-\stubL,\railY)$);
    \coordinate (aL-j) at ($(aA.west)+(-\stubL,0)$);
    \coordinate (aL-cap) at ($(aA.east)+(\preCap,\railY)$);
    \draw[PTHilbertKetLeg] (aL-k) -- (aL-cap);
    \draw[PTHilbertKetLeg] (aL-j) -- (aA.west);
    \draw[PTHilbertKetLeg] (aA.east) -- (aL-cap |- aA.east);
    \GThreeCap{aL-cap}
    \PTIndexLabel[anchor=east, math={k}, xshift=-1.2pt]{aL-k}
    \PTIndexLabel[anchor=east, math={j}, xshift=-1.2pt]{aL-j}

    \node[font=\small, text=PTLabel] at (1.78,0.32) {\(=\)};

    \PTOperator[fill=PTDual,minimum width=7.0mm,minimum height=7.0mm]
      {aAT}{(2.78,\railY)}{\(A^{\mathsf T}\)}
    \coordinate (aR-k) at ($(aAT.west)+(-\stubL,0)$);
    \coordinate (aR-j) at ($(aAT.west)+(-\stubL,-\railY)$);
    \coordinate (aR-cap) at ($(aAT.east)+(\preCap,0)$);
    \draw[PTHilbertKetLeg] (aR-k) -- (aAT.west);
    \draw[PTHilbertKetLeg] (aAT.east) -- (aR-cap);
    \draw[PTHilbertKetLeg] (aR-j) -- (aR-cap |- aR-j);
    \GThreeCap{aR-cap}
    \PTIndexLabel[anchor=east, math={k}, xshift=-1.2pt]{aR-k}
    \PTIndexLabel[anchor=east, math={j}, xshift=-1.2pt]{aR-j}

    \PTOperator[minimum width=6.4mm,minimum height=6.4mm]{bA}{(5.08,0)}{\(A\)}
    \PTOperator[fill=PTNeighbor,minimum width=6.4mm,minimum height=6.4mm]{br}{(5.92,0)}{\(\rho\)}
    \PTOperator[minimum width=6.4mm,minimum height=6.4mm]{bB}{(6.76,0)}{\(B\)}
    \coordinate (bL-k) at ($(bA.west)+(-\stubL,\railY)$);
    \coordinate (bL-j) at ($(bA.west)+(-\stubL,0)$);
    \coordinate (bL-cap) at ($(bB.east)+(\preCap,\railY)$);
    \draw[PTHilbertKetLeg] (bL-k) -- (bL-cap);
    \draw[PTHilbertKetLeg] (bL-j) -- (bA.west);
    \draw[PTHilbertKetLeg] (bA.east) -- (br.west);
    \draw[PTHilbertKetLeg] (br.east) -- (bB.west);
    \draw[PTHilbertKetLeg] (bB.east) -- (bL-cap |- bB.east);
    \GThreeCap{bL-cap}
    \PTIndexLabel[anchor=east, math={k}, xshift=-1.2pt]{bL-k}
    \PTIndexLabel[anchor=east, math={j}, xshift=-1.2pt]{bL-j}

    \node[font=\small, text=PTLabel] at (7.82,0.32) {\(=\)};

    \def\midR{6.4mm}%
    \def\rhoHalf{3.2mm}%
    \pgfmathsetlengthmacro{\rhoOff}{sqrt(\midR*\midR-\rhoHalf*\rhoHalf)}%
    \PTOperator[fill=PTDual,minimum width=6.4mm,minimum height=6.4mm]
      {bBT}{($(8.72,0.32)+(0,\midR)$)}{\(B^{\mathsf T}\)}
    \PTOperator[minimum width=6.4mm,minimum height=6.4mm]
      {bAr}{($(8.72,0.32)+(0,-\midR)$)}{\(A\)}
    \coordinate (bR-capT) at ($(bBT.east)+(\preCap,0)$);
    \coordinate (bR-capB) at ($(bAr.east)+(\preCap,0)$);
    \PTOperator[fill=PTNeighbor,minimum width=6.4mm,minimum height=6.4mm]
      {bRhoBox}{($(bR-capT)+(\rhoOff,-\midR)$)}{\(\rho\)}
    \draw[g3dash]
      ($(bAr.south west)+(-1.4mm,-1.4mm)$)
      rectangle ($(bBT.north east)+(1.4mm,1.4mm)$);
    \coordinate (bR-k) at ($(bBT.west)+(-\stubL,0)$);
    \coordinate (bR-j) at ($(bAr.west)+(-\stubL,0)$);
    \draw[PTHilbertKetLeg] (bR-k) -- (bBT.west);
    \draw[PTHilbertKetLeg] (bR-j) -- (bAr.west);
    \draw[PTHilbertKetLeg] (bBT.east) -- (bR-capT);
    \draw[PTHilbertKetLeg] (bAr.east) -- (bR-capB);
    \draw[PTHilbertKetLeg]
      (bR-capT) arc[start angle=90, end angle=30, radius=\midR]
      -- (bRhoBox.north);
    \draw[PTHilbertKetLeg]
      (bR-capB) arc[start angle=-90, end angle=-30, radius=\midR]
      -- (bRhoBox.south);
    \PTIndexLabel[anchor=east, math={k}, xshift=-1.2pt]{bR-k}
    \PTIndexLabel[anchor=east, math={j}, xshift=-1.2pt]{bR-j}

    \node[font=\small, text=PTLabel] at (10.42,0.32) {\(\equiv\)};

    \PTSuperoperator[minimum width=14.8mm,minimum height=7.0mm]
      {bSup}{(11.72,0.32)}{\(B^{\mathsf T}\otimes A\)}
    \PTLiouvilleKet[PTNeighbor]{bRhoL}{(13.12,0.32)}{\(\rho\)}
    \draw[PTLiouvilleLeg] (bSup.west) -- ++(-0.28,0);
    \draw[PTLiouvilleLeg] (bSup.east) -- (bRhoL.west);

    \node[g3eq] at (1.78,-1.12)
      {\((I\otimes A)\lvert I\rangle\!\rangle
        =(A^{\mathsf T}\otimes I)\lvert I\rangle\!\rangle\)};
    \node[g3eq] at (9.20,-1.12)
      {\(\operatorname{vec}(A\rho B)
        =(B^{\mathsf T}\otimes A)\lvert\rho\rangle\!\rangle\)};
  \end{scope}
\end{tikzpicture}
    \caption{Wire sliding and Roth's lemma.
    (a)~An operator that slides through the cup emerges transposed.
    (b)~The same move on a product yields \(\operatorname{vec}(A\rho B)=(B^{\mathsf T}\otimes A)\lvert\rho\rangle\!\rangle\).}
    \label{fig:left-right-wire-sliding}
\end{figure}

The connection between operator multiplication and Liouville-space action is most easily seen by sliding an operator around the same bend used to vectorise the identity in Fig.~\ref{fig:wire-bending-vectorisation}b.
For the vectorised identity,
\begin{equation}
    (I\otimes A)\lvert I\rangle\!\rangle
    = (A^{\mathsf T}\otimes I)\lvert I\rangle\!\rangle.
    \label{eq:operator-sliding}
\end{equation}
Graphically, \(A\) sits on the ket rail of the cup; after it slides through the bend, it reappears transposed on the bra rail [Fig.~\ref{fig:left-right-wire-sliding}a].
The transpose is not an additional physical operation; it records the change in index ordering induced by our column-major vectorisation convention.
Applying this identity to a product gives Roth's lemma~\cite{Roth1934},
\begin{equation}
    \operatorname{vec}(A\rho B)
    = (B^{\mathsf T}\otimes A) \lvert\rho\rangle\!\rangle.
    \label{eq:roth-lemma}
\end{equation}
Figure~\ref{fig:left-right-wire-sliding}b draws the same statement: \(A\), \(\rho\), and \(B\) on the ket rail are equivalent to \(B^{\mathsf T}\) and \(A\) acting on the two legs of the bent \(\rho\), which after connecting to Fig.~\ref{fig:graphical-dictionary}f, gives the Liouville operator \(B^{\mathsf T}\otimes A\) on \(\lvert\rho\rangle\!\rangle\).
Thus the same transformation can be viewed in three equivalent ways, \[
    A\rho B \quad\longleftrightarrow\quad \Phi_{A,B}(\rho)=A\rho B \quad\longleftrightarrow\quad \mathsf S_{A,B}=B^{\mathsf T}\otimes A.
\]
The first expression is ordinary operator multiplication, the second is a linear map acting on operator space, and the third is its matrix representation in Liouville space.

The two special cases used throughout the package are
\begin{align}
    A\rho
    &\longleftrightarrow (I\otimes A)\lvert\rho\rangle\!\rangle \equiv
    A_{\mathrm L}\lvert\rho\rangle\!\rangle,
    \label{eq:left-action}\\
    \rho B
    &\longleftrightarrow (B^{\mathsf T}\otimes I)\lvert\rho\rangle\!\rangle \equiv
    B_{\mathrm R}\lvert\rho\rangle\!\rangle.
    \label{eq:right-action}
\end{align}
Setting \(B=I\) in Eq.~\eqref{eq:roth-lemma} leaves \(A\) on the ket rail and gives the left action \(A_{\mathrm L}\), likewise setting \(A=I\) leaves \(B^{\mathsf T}\) on the bra rail and gives the right action \(B_{\mathrm R}\).
The suffixes \(\mathrm L\) and \(\mathrm R\) describe multiplication from the left and right of the density operator before vectorisation.
Listing~\ref{lst:left-right-actions} realises the two special cases of Fig.~\ref{fig:left-right-wire-sliding}b, together with the left-right jump that follows from the same identity.

\begin{juliacode}[
    caption={Package notation for left, right, and left-right actions.},
    label={lst:left-right-actions},
]
using ProcessTensors

sites = siteinds("S=1/2", 1)
sites_L = liouv_sites(sites)
sL = only(sites_L)

A_L = op("Sx_L", sL)        # vec(Sx * rho)
B_R = op("Sz_R", sL)        # vec(rho * Sz)
A_jump = op("S-_Jump", sL)  # vec(S- * rho * S+)
\end{juliacode}

In this notation, \code{Sx_L} represents multiplication by \(S_x\) from the left, while \code{Sz_R} represents multiplication by \(S_z\) from the right.
The \code{_Jump} suffix represents the corresponding left-right action, also known as the sandwich action in the context of Local Master Equation (LME) superoperators.
Together, these local operators provide the elementary building blocks for the Liouville-space dynamics and process tensor constructions developed below.

\markedsubsection{\tocboth}{Vectorised many-body MPS and Liouvillian MPOs}
\label{subsec:liouville-mpos}

A single quantum degree of freedom lives in one Hilbert space.
A many-body system brings several of them together: if site \(j\) has a local Hilbert space \(\mathcal H_j\) of dimension \(d_j\), then the full state belongs to the joint Hilbert space
\begin{equation}
    \mathcal H
    = \bigotimes_{j=1}^{N}\mathcal H_j, \qquad \dim\mathcal H=\prod_{j=1}^{N}d_j.
    \label{eq:many-body-hilbert-space}
\end{equation}
The price of adding sites is therefore immediate: the number of amplitudes grows exponentially.
Tensor networks tame this growth by storing the local degrees of freedom in the form of a matrix-product state (MPS),
\begin{equation}
    \lvert\psi\rangle
    = \sum_{s_1,\ldots,s_N}
    A_1^{s_1}A_2^{s_2}\cdots A_N^{s_N} \lvert s_1\cdots s_N\rangle.
    \label{eq:many-body-mps}
\end{equation}
Neighbouring cores are joined by virtual bonds.
Their dimensions control how much correlation and entanglement the MPS can represent across each spatial cut, and truncating them provides the compression that makes the calculation practical.
Standard introductions to MPS and matrix-product operators (MPOs) can be found in Refs.~\cite{schollwockDensitymatrixRenormalizationGroup2011,orusPracticalIntroductionTensor2014a}; the ITensor implementation used here is described in Ref.~\cite{fishmanITensorSoftwareLibrary2022}.\footnote{MPS and MPO representations and inner products are documented at \url{https://docs.itensor.org/ITensorMPS/stable/MPSandMPO.html}.}

A mixed many-body state is described by a density operator on this joint Hilbert space,
\begin{equation}
    \rho
    = \sum_{\boldsymbol{s},\boldsymbol{s}'} \rho_{\boldsymbol{s},\boldsymbol{s}'} \lvert s_1\cdots s_N\rangle \langle s'_1\cdots s'_N\rvert,
    \label{eq:many-body-density-operator}
\end{equation}
where \(\boldsymbol{s}=(s_1,\ldots,s_N)\).
When converted to an MPO, each local core now has two physical legs: an unprimed ket index \(s_j\) and a primed bra index \(s'_j\), along with the virtual bond indices connecting adjacent cores.

\begin{figure}[H]
    \centering
\begin{tikzpicture}[PTPicture]
  \def\siteDy{1.24}%
  \tikzset{
    g4eq/.style={
      font=\footnotesize,
      text=PTLabel,
      align=center,
      inner sep=0.4pt,
      anchor=north,
    },
    g4bond/.style={
      PTBondLeg,
      draw=black!32,
      line width=\PTLinkLW,
    },
  }

  \newcommand{\GFourSites}[3]{%
    \foreach \j/\yy in {1/\siteDy, 2/0, 3/-\siteDy} {
      \PTOperator[fill=#3,minimum width=7.2mm,minimum height=7.2mm]
        {#1-\j}{(#2,\yy)}{\(\rho^{[\j]}\)}
    }
    \draw[g4bond] (#1-1.south) -- (#1-2.north);
    \draw[g4bond] (#1-2.south) -- (#1-3.north);
  }

  \begin{scope}[shift={(0.10, 1.95)}]
    \GFourSites{a}{1.15}{PTState}
    \foreach \j in {1,2,3} {
      \draw[PTHilbertKetLeg]
        (a-\j.west) -- ++(-0.42,0) coordinate (a-\j-s);
      \draw[PTHilbertBraLeg primed]
        (a-\j.east) -- ++(0.42,0) coordinate (a-\j-sp);
    }
    \PTIndexLabel[anchor=east, math={s_1}, xshift=-1.2pt]{a-1-s}
    \PTIndexLabel[anchor=west, math={s'_1}, xshift=1.2pt]{a-1-sp}
    \PTIndexLabel[anchor=east, math={s_2}, xshift=-1.2pt]{a-2-s}
    \PTIndexLabel[anchor=west, math={s'_2}, xshift=1.2pt]{a-2-sp}
    \PTIndexLabel[anchor=east, math={s_3}, xshift=-1.2pt]{a-3-s}
    \PTIndexLabel[anchor=west, math={s'_3}, xshift=1.2pt]{a-3-sp}

    \node[g4eq] at (1.15,-1.92)
      {\(\hat\rho=\rho_{s_1 s_2 s_3}^{s'_1 s'_2 s'_3}
        \lvert s_1 s_2 s_3\rangle\langle s'_1 s'_2 s'_3\rvert\)};
  \end{scope}

  \PTMapsTo{(3.55,1.95)}

  \begin{scope}[shift={(4.05, 1.95)}]
    \GFourSites{b}{1.55}{PTState}
    \foreach \j in {1,2,3} {
      \PTVectoriseToKet{b-\j}
      \PTIndexLabel[anchor=south east, math={s'_{\j}}, xshift=-0.6pt, yshift=0.3pt]
        {b-\j-bra}
      \PTIndexLabel[anchor=north east, math={s_{\j}}, xshift=-0.6pt, yshift=-0.3pt]
        {b-\j-ket}
    }
  \end{scope}

  \node[font=\small, text=PTLabel] at (7.28,1.95) {\(\equiv\)};

  \begin{scope}[shift={(8.70, 1.95)}]
    \GFourSites{c}{1.35}{PTState}
    \foreach \j in {1,2,3} {
      \draw[PTLiouvilleLeg]
        (c-\j.west) -- ++(-0.62,0) coordinate (c-\j-a);
    }
    \PTIndexLabel[anchor=east, math={\alpha_1}, xshift=-1.4pt]{c-1-a}
    \PTIndexLabel[anchor=east, math={\alpha_2}, xshift=-1.4pt]{c-2-a}
    \PTIndexLabel[anchor=east, math={\alpha_3}, xshift=-1.4pt]{c-3-a}

    \node[g4eq] at (1.45,-1.92)
      {\(\lvert\rho\rangle\!\rangle
        =\rho_{\alpha_1\alpha_2\alpha_3}\,
        \lvert\alpha_1\rangle\otimes
        \lvert\alpha_2\rangle\otimes
        \lvert\alpha_3\rangle\)};
  \end{scope}
\end{tikzpicture}
    \caption{Local many-body vectorisation of a three-site density matrix.
    A Hilbert-space \code{MPO}\{\code{Hilbert}\} has an unprimed ket \(s_j\) and a primed bra \(s'_j\) on every site.
    Bending each bra over its ket gives the column-major pair \((s'_j,s_j)\), which is fused into the Liouville index \(\alpha_j\) of the resulting \code{MPS}\{\code{Liouville}\}.}
    \label{fig:mpo-to-liouville-mps}
\end{figure}
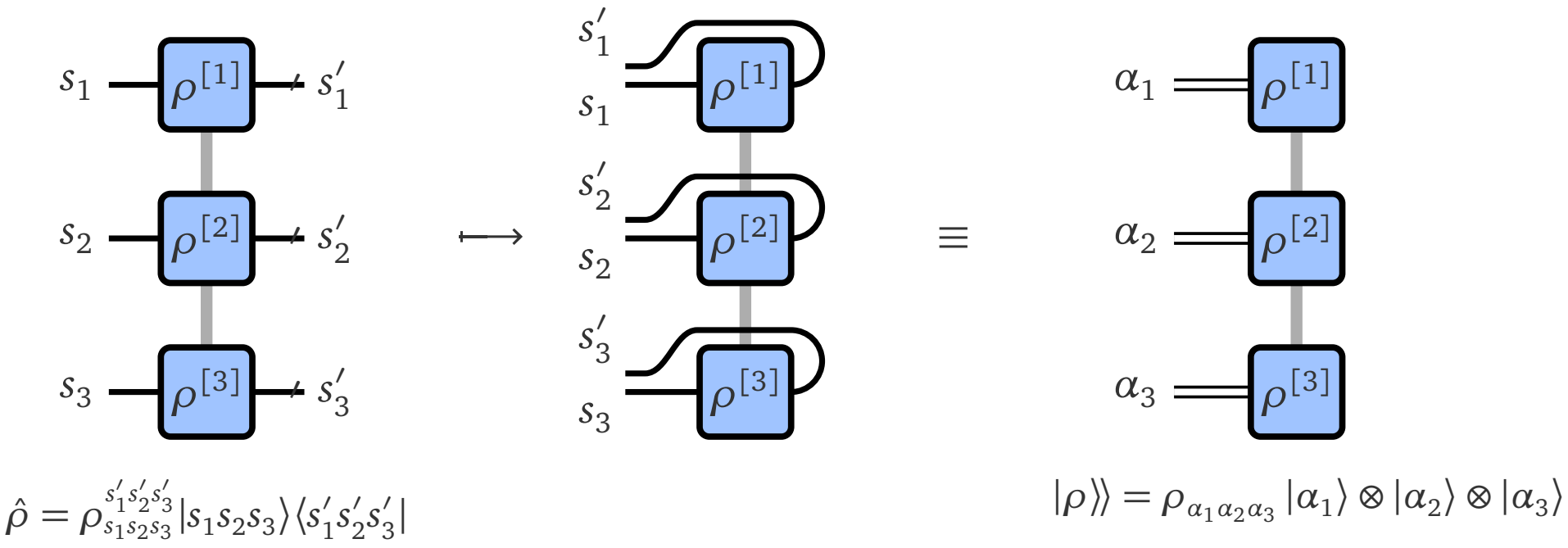

Vectorisation of this density operator can now be performed one site at a time.
As shown in Fig.~\ref{fig:mpo-to-liouville-mps}, bending each bra wire towards its ket wire produces the column-major pair \((s'_j,s_j)\).
A local combiner \(C_j\) then fuses this pair into the Liouville index
\begin{equation}
    \alpha_j=(s'_j,s_j), \qquad
    C_j: \mathcal H_j^*\otimes\mathcal H_j \longrightarrow \mathcal L_j, \qquad \dim\mathcal L_j=d_j^2.
    \label{eq:local-liouville-combiner}
\end{equation}
Applying these combiners across the chain turns the \code{MPO}\{\code{Hilbert}\} representation of \(\rho\) into an \code{MPS}\{\code{Liouville}\} representation of \(\lvert\rho\rangle\!\rangle\).
The virtual bonds are untouched; only the two local physical legs are fused.
Thus vectorisation changes how the same object is represented, without introducing a second physical state.
In \code{ProcessTensors.jl}, \code{to_dm} constructs a Hilbert-space density MPO and \code{to_liouville} applies the local fusion.
The resulting Liouville MPS can then be contracted with vectorised observables or the vectorised identity, exactly as in the single-site discussion.

\begin{juliacode}[
  caption={Three-site mixed state matching Fig.~\ref{fig:mpo-to-liouville-mps}.},
  label={lst:hilbert-to-liouville},
]
using ProcessTensors

sites = siteinds("S=1/2", 3)
sites_L = liouv_sites(sites)

psi1 = MPS(sites, ["Up", "Up", "Up"])
psi2 = MPS(sites, ["Dn", "Dn", "Dn"])
rho = to_dm([psi1, psi2]; coeffs=[0.8, 0.2])
rho_L = to_liouville(rho; sites=sites_L)

Id = OpSum()
Id += 1.0, "Id", 1
O = OpSum()
O += 1.0, "Sz", 2

Id_L = to_liouville(MPO(Id, sites); sites=sites_L)
O_L = to_liouville(MPO(O, sites); sites=sites_L)
normalisation = inner(Id_L, rho_L)
expectation = inner(O_L, rho_L)
\end{juliacode}

There is a point worth noting while defining the Liouville indices and using them to construct the corresponding Liouville-space object.
The Liouville indices should be created once and reused.
Calling \code{liouv_sites} independently produces indices with the same dimensions and tags but different identities (IDs), so ITensor will not contract them as the same legs.
The same issue appears when one constructs a density matrix without inputting the \code{liouv_sites}.
This would internally create a new set of indices from the Hilbert-space indices with a different index ID.

For a closed system, the density operator obeys the von Neumann equation
\begin{equation}
    \frac{d\rho(t)}{dt}
    =
    -\frac{\mathrm i}{\hbar}[H,\rho(t)]
    =
    -\frac{\mathrm i}{\hbar}\bigl(H\rho(t)-\rho(t)H\bigr).
    \label{eq:von-neumann-equation}
\end{equation}
Using the left and right actions from Eqs.~\eqref{eq:left-action} and~\eqref{eq:right-action}, this becomes one operator acting on a Liouville vector,
\begin{equation}
    \frac{d}{dt}\lvert\rho(t)\rangle\!\rangle
    = \mathcal L_H\lvert\rho(t)\rangle\!\rangle, \qquad \mathcal L_H=-\frac{\mathrm i}{\hbar}\bigl(H_{\mathrm L}-H_{\mathrm R}\bigr).
    \label{eq:hamiltonian-liouvillian}
\end{equation}
In the Julia listings, we choose a time unit \(t_\ast\) and supply the dimensionless Hamiltonian \(t_\ast H/\hbar\) as an \code{OpSum}.
The package constructs the generator term by term, converting each operator string into its \code{_L} and \code{_R} actions before building the Liouville MPO.
It does not first construct the full Hilbert-space Hamiltonian MPO and vectorise that object.
This keeps the construction local and preserves the structure already present in the \code{OpSum}.

Going beyond the unitary time evolution, the most common Markovian open-system generator is the Gorini--Kossakowski--Lindblad--Sudarshan (GKLS) master equation~\cite{lindbladGeneratorsQuantumDynamical1976,goriniCompletelyPositiveDynamical1976},
\begin{equation}
    \frac{d\rho}{dt}
    =
    -\frac{\mathrm i}{\hbar}[H,\rho]
    + \sum_{\mu}\gamma_{\mu} \left(
        L_{\mu}\rho L_{\mu}^{\dagger}
        -\frac{1}{2}L_{\mu}^{\dagger}L_{\mu}\rho
        -\frac{1}{2}\rho L_{\mu}^{\dagger}L_{\mu} \right).
    \label{eq:gkls-master-equation}
\end{equation}
The dictionary developed above translates it directly into
\begin{equation}
    \mathcal L
    =
    -\frac{\mathrm i}{\hbar}\bigl(H_{\mathrm L}-H_{\mathrm R}\bigr)
    + \sum_{\mu}\gamma_{\mu} \left[ (L_{\mu})_{\mathrm{Jump}}
        -\frac{1}{2}(L_{\mu}^{\dagger}L_{\mu})_{\mathrm L}
        -\frac{1}{2}(L_{\mu}^{\dagger}L_{\mu})_{\mathrm R} \right],
    \label{eq:gkls-liouville-generator}
\end{equation}
where \((L_{\mu})_{\mathrm{Jump}}=L_{\mu}^{*}\otimes L_{\mu}\).
For dimensionless jump operators, the numerical rates are \(\gamma_\mu t_\ast\), and the numerical timestep is \(\Delta t/t_\ast\).
The package suffixes \code{_Jump}, \code{_LdagL_L}, and \code{_LdagL_R} implement precisely these three dissipative terms.

\begin{juliacode}[
  caption={Constructing Hamiltonian and dissipative Liouville MPOs.},
  label={lst:liouvillian-construction},
]
H = OpSum()
H += 0.7, "Sx", 1
H += 0.2, "Sz", 1

L_H = liouvillian_mpo(H, sites_L)
L_open = liouvillian_mpo(
    H,
    sites_L;
    jump_ops=[(0.1, "S-", 1)],
)
\end{juliacode}

We have arrived at a familiar place where we have described the generator of the Liouville-space dynamics in the form of a Liouville MPO.
This can be readily used to perform open-quantum system dynamics, analogous to how we use the Hamiltonian MPO to perform unitary time evolution.
Over a short interval \(\Delta t\), the time-evolution operator is given by
\begin{equation}
    \lvert\rho(t+\Delta t)\rangle\!\rangle
    = e^{\Delta t\mathcal L} \lvert\rho(t)\rangle\!\rangle.
    \label{eq:liouville-time-step}
\end{equation}
TEBD approximates this propagator by a product of local gates, applied with MPS compression~\cite{vidalEfficientClassicalSimulation2003,vidalEfficientSimulationOneDimensional2004,MixedStateDynamicsOneDimensional,paeckelTimeevolutionMethodsMatrixproduct2019}.
TDVP instead projects the evolution equation onto MPS tangent spaces and integrates the resulting dynamics~\cite{haegemanTimeDependentVariationalPrinciple2011,haegemanUnifyingTimeEvolution2016,paeckelTimeevolutionMethodsMatrixproduct2019}.
Both methods implement Liouville-space evolution under a generally non-Hermitian generator.
Appendix~\ref{app:time-dynamics} gives minimal examples where we can use the existing algorithms in \code{ITensorMPS.jl}, extend it to the Liouville space, and perform open-quantum dynamics.

\begin{table}[H]
    \centering \caption{Hilbert-space expressions, Liouville-space representations, and their \code{ProcessTensors.jl} counterparts.}
    \label{tab:liouville-dictionary}
    \begin{tabular}{p{0.25\linewidth}p{0.38\linewidth}p{0.25\linewidth}}
        \hline
        Hilbert-space object
        & Liouville-space object
        & Package representation \\ \hline \(\lvert\psi\rangle\)
        & state vector
        & \code{MPS}\{\code{Hilbert}\} \\ \(\rho\)
        & \(\lvert\rho\rangle\!\rangle\)
        & \code{MPS}\{\code{Liouville}\} \\ density operator
        & ket--bra legs fused locally
        & \code{to_liouville} \\ \(A\rho\)
        & \(A_{\mathrm L}\lvert\rho\rangle\!\rangle\)
        & \code{"A_L"} \\ \(\rho A\)
        & \(A_{\mathrm R}\lvert\rho\rangle\!\rangle\)
        & \code{"A_R"} \\ \(A\rho B\)
        & \((B^{\mathsf T}\otimes A)\lvert\rho\rangle\!\rangle\)
        & left--right action \\ \(A\rho A^\dagger\)
        & \((A^*\otimes A)\lvert\rho\rangle\!\rangle\)
        & \code{"A_Jump"} \\ \(\operatorname{Tr}\rho\)
        & \(\langle\!\langle I\vert\rho\rangle\!\rangle\)
        & \code{inner(Id_L,rho_L)} \\ \(\langle O\rangle\)
        & \(\langle\!\langle O\vert\rho\rangle\!\rangle\)
        & \code{inner(O_L,rho_L)} \\ \(-\frac{\mathrm i}{\hbar}[H,\rho]\)
        & \(\mathcal L_H\lvert\rho\rangle\!\rangle\)
        & \code{liouvillian_mpo} \\ \hline
    \end{tabular}
\end{table}
%


\section{Process tensor theory and its implementation}
\label{sec:process-tensors}

The previous section placed density operators, quantum operations, and many-body generators within a common Liouville-space tensor-network language.
We now use that language to describe dynamics in which the system may be intervened upon at several times.
In this section, we first show why a state-to-state quantum channel is insufficient for such experiments and introduce the process tensor as its multi-time generalisation.
We then connect its operational and Choi representations to the temporal MPO stored by \code{ProcessTensors.jl}, identify the system and memory indices carried by its cores, and assemble the microscopic ingredients required for its construction.
Finally, we construct the same \code{ProcessTensor} representation using the dense and ACE builders, with some details on the compression methods used by \code{ACE()}, and obtain the Choi MPO representation of the constructed process.

\markedsubsection{\toctheory}{From quantum channels to multi-time processes}
\label{subsec:from-channels}

Let us zoom out from the tensor-network details of Sec.~\ref{sec:liouville-foundations} for a moment.
There, density operators were vectorised, generators were written as many-body MPOs, and their action became an ordinary tensor contraction.
Beneath this machinery lies a simple physical requirement: a state evolving from one time to another must remain a valid quantum state.
In particular, it must remain Hermitian and positive so that measurement probabilities are real and non-negative, and it must retain unit trace so that those probabilities add up to one.
A quantum channel is the linear map that enforces these requirements.
Writing
\begin{equation}
    \rho'
    = \Phi[\rho], \qquad \Phi: \mathcal B(\mathcal H_{ \mathrm{in}}) \longrightarrow \mathcal B(\mathcal H_{ \mathrm{out}}),
\end{equation}
the map \(\Phi\) is required to be completely positive and trace-preserving (CPTP),
\begin{align}
    (\Phi\otimes\mathcal I_A)[X] &\geq 0
    &&\text{for every }X\geq0,
    \label{eq:channel-complete-positivity}\\
    \operatorname{Tr}\!\left(\Phi[\rho]\right)
    &= \operatorname{Tr}(\rho).
    \label{eq:channel-trace-preservation}
\end{align}
The word \emph{complete} is important.
Positivity must be preserved not only for an isolated system, but also when the map acts on one part of a larger state entangled with an otherwise untouched ancilla \(A\).
Thus, behind the formal acronym ``CPTP'' are the familiar probability rules of quantum mechanics, together with the demand that they remain consistent when the system is embedded in a larger experiment~\cite{GuideHigherOrderQuantum}.

We have already encountered one such example, although we did not call it a channel at the time.
In Sec.~\ref{sec:liouville-foundations}, Markovian open-system dynamics was generated by the GKLS equation
\begin{equation}
    \frac{\mathrm d\rho}{\mathrm dt}
    = \mathcal L_t[\rho]
    =
    -\frac{\mathrm i}{\hbar}[H(t),\rho]
    + \sum_{\mu}\gamma_{\mu}(t) \left(
        L_{\mu}\rho L_{\mu}^{\dagger}
        - \frac{1}{2} \left\{
            L_{\mu}^{\dagger}L_{\mu},\rho \right\} \right), \qquad \gamma_{\mu}(t)\geq0.
    \label{eq:gkls-generator-channel}
\end{equation}
Strictly speaking, the Liouvillian \(\mathcal L_t\) is the generator rather than the channel itself.
The corresponding propagator
\begin{equation}
    \Phi_{t:s}
    = \overleftarrow{\mathcal T} \exp\!\left[ \int_s^t \mathrm d\tau\,\mathcal L_{\tau} \right], \qquad \rho(t)=\Phi_{t:s}[\rho(s)],
    \label{eq:gkls-propagator-channel}
\end{equation}
is CPTP; for a time-independent generator this reduces to \(\Phi_{t:s}=\exp[(t-s)\mathcal L]\).
The Liouvillian MPO introduced previously is therefore the tensor-network representation of the generator whose propagation carries one density operator to another without leaving the space of physical states.

A second, and more general, route to a quantum channel is to regard the apparent non-unitarity of the system as part of a larger unitary evolution.
It is straightforward to see that a unitary transformation on a many-body denstiy operator is a CPTP map: they preserve the state norm by definition, \(U\rho U^\dagger\) is Hermitian if \(\rho\) is Hermitian, and it keeps the same eigenvalues under the transformation, ensuring positivity.
If the system begins uncorrelated with an environment in a fixed state \(\rho_E\), then
\begin{equation}
    \Phi_{t:s}[\rho_S]
    = \operatorname{Tr}_E \left[
        U_{t:s} (\rho_S\otimes\rho_E)
        U_{t:s}^{\dagger} \right]
    = \sum_{\mu}
    K_{\mu}\rho_S K_{\mu}^{\dagger},
    \label{eq:channel-dilation-kraus}
\end{equation}
where the Kraus operators obey
\begin{equation}
    \sum_{\mu}K_{\mu}^{\dagger}K_{\mu}
    =
    I_S.
    \label{eq:kraus-completeness}
\end{equation}
In finite dimensions, a linear map is CPTP if and only if it admits such a Kraus representation; equivalently, every quantum channel can be realised by adjoining an initially uncorrelated environment, evolving the joint state unitarily, and discarding the environment afterwards~\cite{GuideHigherOrderQuantum}.
Unitary evolution and GKLS propagation are therefore not separate ideas, but familiar members of the same family of physical state-to-state maps.


The generators introduced above give rise to channels describing the evolution of the system over a prescribed time interval.
For a Markovian process, these channels can be applied successively,
\begin{equation}
    \rho_S(t_{k+1})
    = \Phi_{k+1:k}[\rho_S(t_k)],
    \label{eq:stepwise-channel-picture}
\end{equation}
where the same channel $\Phi_{k+1:k}$ applies irrespective of the experimental history preceding $t_k$.

To see where this picture can break down, let us revisit Eq.~\eqref{eq:channel-dilation-kraus}.
There, the environment was initially in a fixed state and uncorrelated with the system.
After their first interaction, however, the environment may itself have changed and developed correlations with the system.
The subsequent evolution is then given by
\begin{equation}
    \rho_S(t_{k+1})
    = \operatorname{Tr}_E\!\left[
        U_{k+1:k}\rho_{SE}(t_k)U_{k+1:k}^\dagger
    \right].
    \label{eq:correlated-joint-evolution}
\end{equation}
Two experimental histories can therefore lead to exactly the same reduced state $\rho_S(t_k)$ while leaving behind different joint states $\rho_{SE}(t_k)$.
As illustrated in Fig.~\ref{fig:process-memory-cartoon}(b), information retained by the environment can subsequently influence the system, leading to different reduced states at $t_{k+1}$ even under the same joint evolution.
A single history-independent channel $\Phi_{k+1:k}$ can no longer describe both experiments~\cite{pollockOperationalMarkovCondition2018}.

\begin{figure}[t]
    \centering
    \input{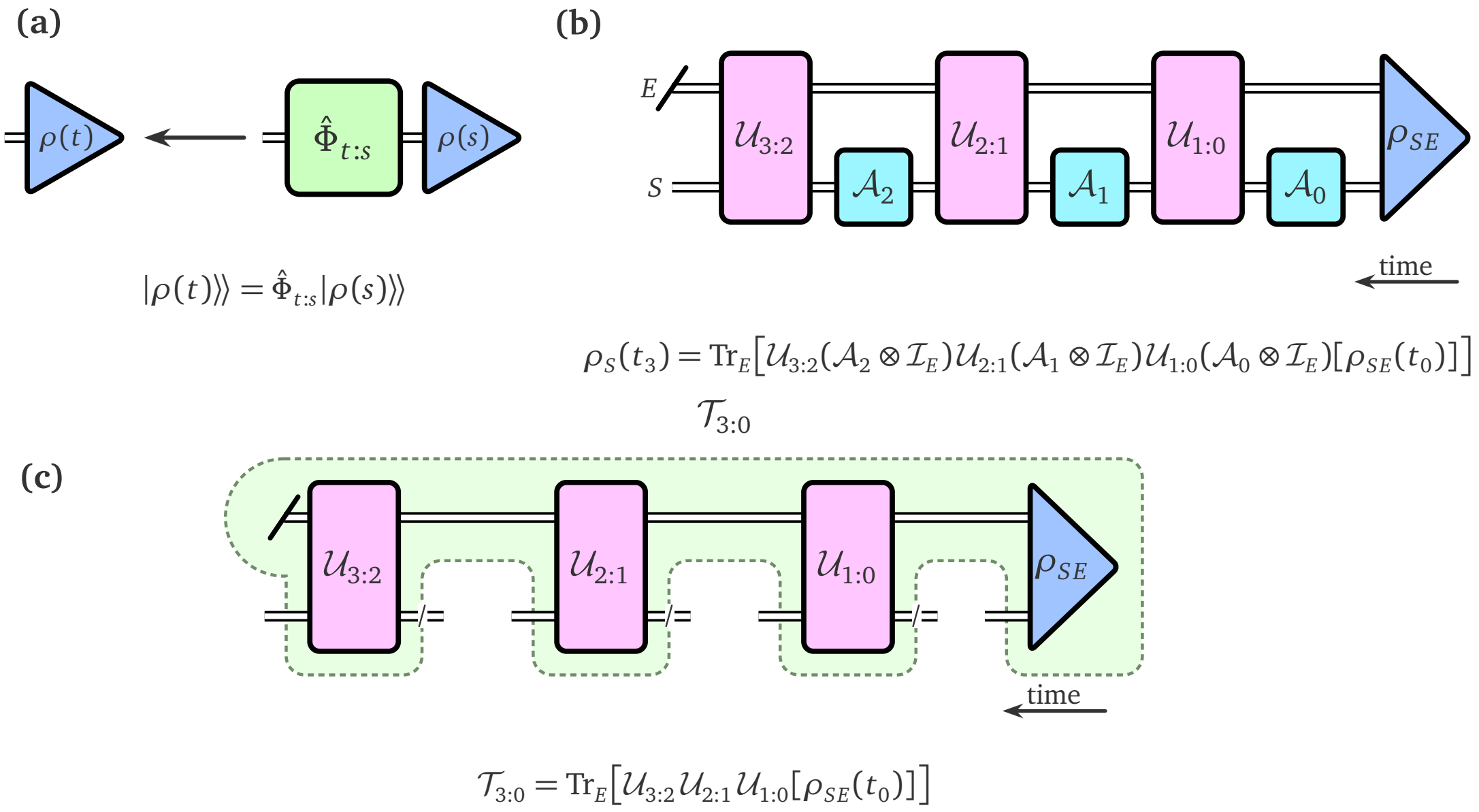}
    \caption{ (a)~A CPTP map \(\hat{\Phi}_{t:s}\) takes a Liouville state \(\lvert\rho(s)\rangle\!\rangle\) to \(\lvert\rho(t)\rangle\!\rangle\) with $s<t$.
        (b)~Joint system--environment evolution with interventions \(\mathcal A_k\) on the system only; both rails are Liouville wires, the environment is traced out, and the final system leg is left open.
        Time runs from right to left.
        (c)~The same network with the interventions removed: the remaining object is the process tensor \(\mathcal T_{3:0}\), with open
        Liouville slots at each intervention time.
    }
    \label{fig:channel-to-multitime-process}
\end{figure}

A natural solution is to promote the history of interventions to an input of the dynamical description.
Let $\mathcal B(\mathcal H_S)$ denote the space of operators on the system Hilbert space $\mathcal H_S$, and $\mathcal V_S=\mathcal L(\mathcal B(\mathcal H_S), \mathcal B(\mathcal H_S))$ the space of linear maps acting on these operators.
Given a sequence of interventions $\mathcal A_k\in\mathcal V_S$ at times $t_k$, the \emph{process tensor} (also known as \emph{quantum comb}) is a multilinear map
\begin{equation}
    \mathcal T_{n:0}:
    \underbrace{\mathcal V_S\times\cdots\times\mathcal V_S}
    _{n\ \mathrm{interventions}}
    \longrightarrow \mathcal B(\mathcal H_S),
    \qquad
    (\mathcal A_{n-1},\ldots,\mathcal A_0)
    \longmapsto \rho_S(t_n).
    \label{eq:process-tensor-map}
\end{equation}
For a possibly correlated initial state $\rho_{SE}(t_0)$ and joint system--environment propagators $\mathcal U_{k+1:k}$ between consecutive interventions, its action is defined by~\cite{pollockNonMarkovianQuantumProcesses2018,milzQuantumStochasticProcesses2021,GuideHigherOrderQuantum}
\begin{align}
    \mathcal T_{n:0}
    \bigl[\mathcal A_{n-1},\ldots,\mathcal A_0\bigr]
    &= \operatorname{Tr}_E \Bigl[
        \mathcal U_{n:n-1} (\mathcal A_{n-1}\otimes\mathcal I_E)
        \cdots
        \mathcal U_{1:0} (\mathcal A_0\otimes\mathcal I_E)
        [\rho_{SE}(t_0)]
    \Bigr].
    \label{eq:process-tensor-operational-definition}
\end{align}
Figure~\ref{fig:channel-to-multitime-process} illustrates how this generalises the familiar notion of a quantum channel.
While a channel in panel (a) takes a system state as its input and returns another state, panel (b) shows the joint evolution of the system and its environment interspersed with operations on the system alone.
Leaving these operations unspecified and tracing out the environment gives the process tensor in panel (c), with an open slot for each intervention.
This higher-order map can now be contracted with different sequences of operations to obtain the corresponding final system states.
For interventions associated with specific measurement outcomes, the resulting state is generally subnormalised, with its trace giving the joint probability of obtaining those outcomes.

Although it acts on operations rather than directly on states, a physical process tensor inherits three familiar structural properties from quantum mechanics~\cite{pollockNonMarkovianQuantumProcesses2018,milzQuantumStochasticProcesses2021,GuideHigherOrderQuantum}.
First, it is \emph{linear in every intervention}.
If an operation at time \(t_k\) is chosen as a probabilistic mixture \(p\mathcal A_k+(1-p)\mathcal B_k\), then the resulting output is the same mixture of the outputs obtained from \(\mathcal A_k\) and \(\mathcal B_k\).
For example,
\begin{equation}
    \mathcal T_{n:0} \bigl[ \ldots, p\mathcal A_k+(1-p)\mathcal B_k, \ldots \bigr] \nonumber = p\, \mathcal T_{n:0} \bigl[\ldots,\mathcal A_k,\ldots\bigr]
    +(1-p)\, \mathcal T_{n:0} \bigl[\ldots,\mathcal B_k,\ldots\bigr].
    \label{eq:process-tensor-linearity}
\end{equation}

Second, the process tensor is \emph{completely positive}.
Inserting completely positive operations at its open times must produce a positive final state, even when those operations act jointly on the system and an arbitrary untouched ancilla.
This is the multi-time counterpart of Eq.~\eqref{eq:channel-complete-positivity}.
It guarantees that the process remains physically meaningful when it is embedded inside a larger circuit, rather than only for the isolated sequence used to define it.

Finally, the process tensor is \emph{causal}.
A choice made at a later time cannot alter statistics already recorded at an earlier time.
Operationally, once the future slots are filled with deterministic trace-preserving operations and their outputs are discarded, the reduced state (or outcome statistics) at time \(t_k\) cannot depend on which future operations were chosen:
\begin{equation}
    \operatorname{Tr}_{>k}\, \mathcal T_{n:0} \bigl[\mathcal A_{n-1},\ldots,\mathcal A_0\bigr]
    = \mathcal T_{k:0} \bigl[\mathcal A_{k-1},\ldots,\mathcal A_0\bigr],
    \label{eq:process-tensor-causality}
\end{equation}
for every \(k\) and every pair of future CPTP fillings of the remaining slots.
This no-signalling-from-the-future condition also supplies the appropriate multi-time notion of normalisation: every deterministic sequence must preserve total probability.
In the Choi representation it becomes a hierarchy of partial-trace constraints, which we introduce in the following subsection.
Together, linearity, complete positivity, and causality distinguish a physical time-ordered process from an arbitrary multilinear tensor with matching dimensions.

A point worth emphasising is that an individual trajectory selected from a process tensor need not be deterministic.
An operation inserted at an intermediate time may represent a probabilistic event, which would then reduce the trace of the outcome quantum state.
Unit trace is fixed by the instruments contracted with the process, so a process tensor itself is not required to describe a trace-preserving trajectory.
We return to this distinction in Sec.~\ref{sec:quantum-instruments}, where instruments are defined as families of completely positive maps that need not preserve the trace individually, while the complete experiment remains CPTP.

\markedsubsection{\toctheory}{Choi representation, instruments, and process contraction}
\label{subsec:choi-instruments}

The Choi representation recalled in Sec.~\ref{subsec:left-right-actions} extends naturally to multi-time processes.
For the construction used below, we consider an initially uncorrelated system and environment and supply the system preparation \(\rho_S(t_0)\) separately.
Each dynamical step from \(t_{k-1}\) to \(t_k\), with \(k=1,\ldots,n\), has an input space \(\mathcal{H}_{\mathrm{in},k}\) and an output space \(\mathcal{H}_{\mathrm{out},k}\).
The process Choi operator therefore belongs to
\begin{equation}
    \Upsilon_{n:0} \in \mathcal{B}\left[\bigotimes_{k=1}^{n}(\mathcal{H}_{\mathrm{in},k} \otimes \mathcal{H}_{\mathrm{out},k})\right].
\end{equation}
The intervention \(\mathcal{A}_k\) connects the output of step \(k\) to the input of step \(k+1\), so its Choi operator \(J(\mathcal{A}_k)\) acts on \(\mathcal H_{\mathrm{out},k}\otimes\mathcal H_{\mathrm{in},k+1}\).

The action of the process tensor in Eq.~\eqref{eq:process-tensor-operational-definition} in terms of its Choi operator is expressed as
\begin{equation}
    \rho_S(t_n)
    = \operatorname{Tr}_{\overline{\mathrm{out},n}}[\Upsilon_{n:0}(\rho_S(t_0)^T \otimes J(\mathcal{A}_1)^T \otimes \cdots \otimes J(\mathcal{A}_{n-1})^T \otimes I)].
\end{equation}
Here \(\operatorname{Tr}_{\overline{\mathrm{out},n}}\) traces over all subsystems except the final output space \(\mathcal H_{\mathrm{out},n}\), on which \(I\) acts.

The properties discussed in Sec~\ref{subsec:from-channels} translate into conditions on \(\Upsilon_{n:0}\).
Complete positivity is equivalent to positive semidefiniteness, and the unnormalized Choi convention gives
\begin{equation}
    \Upsilon_{n:0} \succeq 0, \qquad \operatorname{Tr} \Upsilon_{n:0} = d^n_S,
\end{equation}
for deterministic dynamics.
Causality additionally requires the recursive partial trace conditions
\begin{equation}
    \begin{aligned}
        \operatorname{Tr}_{\mathrm{out},k} \Upsilon_{k:0} &= \Upsilon_{k-1:0} \otimes I_{\mathrm{in},k}, \qquad k = 2, \dots, n, \\ \operatorname{Tr}_{\mathrm{out},1} \Upsilon_{1:0} &= I_{\mathrm{in},1}.
    \end{aligned}
\end{equation}
These constraints impose that later interventions cannot affect past statistics and ensure normalization under trace-preserving interventions.

Instruments, outcome-resolved probabilities, and the numerical contraction of a schedule against a stored process tensor are developed in Sec.~\ref{sec:quantum-instruments}.
The object stored by the package is not the dense Choi matrix, but its Liouville-space matrix-product representation, which we turn to now.

\markedsubsection{\tocjulia}{Anatomy of a \texttt{ProcessTensor}}
\label{subsec:pt-anatomy}

The Choi representation introduced above is complete, but its size grows exponentially with the number of intervention times.
This is the temporal counterpart of the many-body problem encountered in Sec.~\ref{sec:liouville-foundations}: writing down every possible history as one dense tensor quickly becomes impractical.
In this package, the process tensor is represented in matrix-product operator form.
The environmental degrees of freedom are compressed into bond indices that carry only the influence of the environment that remains relevant to the system at each timestep.
The outcome is an MPO whose physical indices are ordered in time rather than in space; we write this stored object as \(\Upsilon_{n:0}\), shown in Fig.~\ref{fig:process-tensor-anatomy},
\begin{equation}
    \bigl[\Upsilon_{n:0}\bigr]_%
    {\boldsymbol{o},\boldsymbol{i}}
    = \sum_{\chi_1,\ldots,\chi_{n-1}} [Q^{[n]}]_{o_{n} i_{n}}^{\chi_{n-1}} [Q^{[n-1]}]_{o_{n-1} i_{n-1}}^{\chi_{n-1} \chi_{n-2}} \cdots [Q^{[k]}]_{o_{k} i_{k}}^{\chi_{k} \chi_{k-1}} \cdots [Q^{[1]}]_{o_{1} i_{1}}^{\chi_{1}}
    \label{eq:pt-mpo-decomposition}
\end{equation}
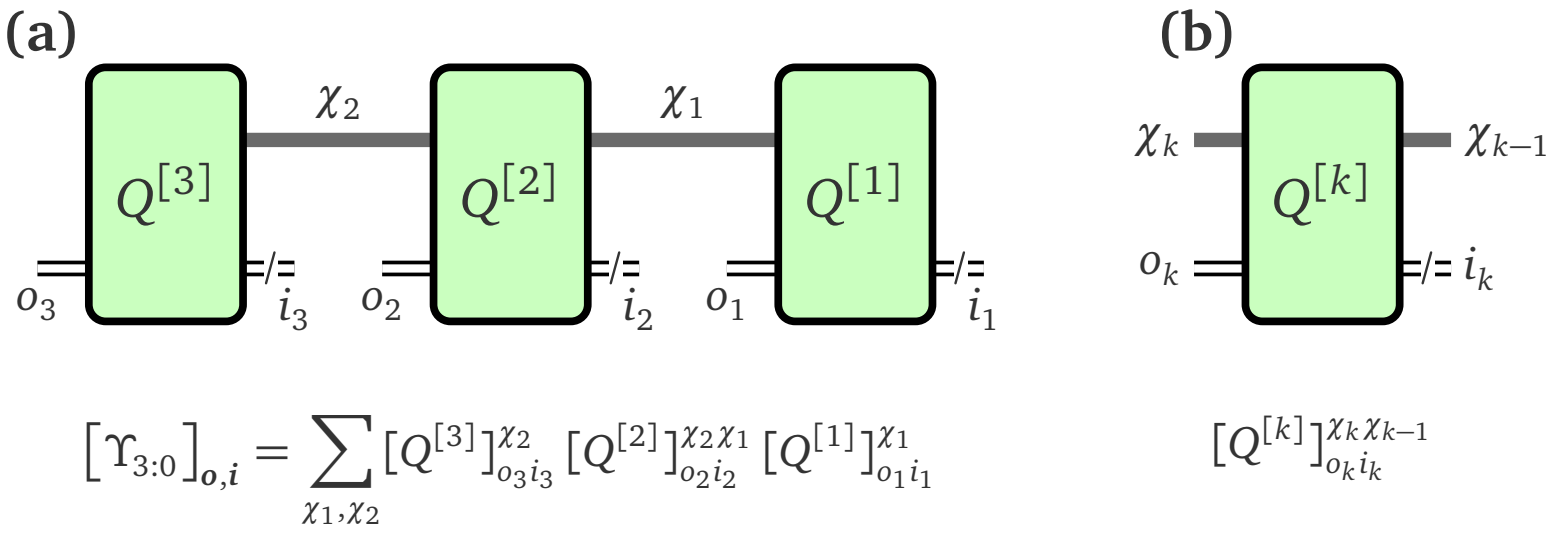
\begin{figure}[H]
    \centering \scalebox{1.0}{
\begin{tikzpicture}[PTPicture]
  \def\QACoreW{10.2mm}%
  \def\QACoreH{16.8mm}%
  \def\QAIOLen{3.4mm}%
  \def\QAIORaise{3.5mm}%
  \def\QABondRaise{3.6mm}%
  \tikzset{
    qalab/.style={
      font=\normalsize\bfseries,
      text=PTLabel,
      inner sep=1.0pt,
    },
    qaleg/.style={
      font=\footnotesize,
      text=PTLabel,
      inner sep=0.6pt,
    },
    qamem/.style={
      draw=PTBond,
      line width=\PTLinkLW,
      line cap=butt,
      line join=round,
      double=none,
      on background layer,
    },
    qaeq/.style={
      font=\footnotesize,
      text=PTLabel,
      align=center,
      inner sep=1.0pt,
    },
  }

  \newcommand{\QACore}[3]{%
    \PTTensor[
      fill=QAMPOcore,
      minimum width=\QACoreW,
      minimum height=\QACoreH,
      font=\normalsize,
    ]{#1}{#2}{#3}%
    \coordinate (#1-o) at ([yshift=\QAIORaise]#1.south west);
    \coordinate (#1-i) at ([yshift=\QAIORaise]#1.south east);
    \coordinate (#1-L) at ([yshift=\QABondRaise]#1.west);
    \coordinate (#1-R) at ([yshift=\QABondRaise]#1.east);
  }

  \begin{scope}[shift={(0.20,0.15)}]
    \QACore{a-Q2}{(0.00,0)}{\(Q^{[3]}\)}
    \QACore{a-Q1}{(2.28,0)}{\(Q^{[2]}\)}
    \QACore{a-Q0}{(4.56,0)}{\(Q^{[1]}\)}

    \draw[qamem] (a-Q2-R) -- (a-Q1-L)
      coordinate[midway] (a-a2);
    \draw[qamem] (a-Q1-R) -- (a-Q0-L)
      coordinate[midway] (a-a1);
    \node[qaleg, above=3.2pt] at (a-a2) {\(\chi_2\)};
    \node[qaleg, above=3.2pt] at (a-a1) {\(\chi_1\)};

    \draw[PTLiouvilleLeg] (a-Q2-o) -- ++(-\QAIOLen,0) coordinate (a-o2);
    \draw[PTLiouvilleLeg primed] (a-Q2-i) -- ++(\QAIOLen,0) coordinate (a-i2);
    \draw[PTLiouvilleLeg] (a-Q1-o) -- ++(-\QAIOLen,0) coordinate (a-o1);
    \draw[PTLiouvilleLeg primed] (a-Q1-i) -- ++(\QAIOLen,0) coordinate (a-i1);
    \draw[PTLiouvilleLeg] (a-Q0-o) -- ++(-\QAIOLen,0) coordinate (a-o0);
    \draw[PTLiouvilleLeg primed] (a-Q0-i) -- ++(\QAIOLen,0) coordinate (a-i0);

    \node[qaleg, below=2.8pt] at (a-o2) {\(o_3\)};
    \node[qaleg, below=2.8pt] at (a-i2) {\(i_3\)};
    \node[qaleg, below=2.8pt] at (a-o1) {\(o_2\)};
    \node[qaleg, below=2.8pt] at (a-i1) {\(i_2\)};
    \node[qaleg, below=2.8pt] at (a-o0) {\(o_1\)};
    \node[qaleg, below=2.8pt] at (a-i0) {\(i_1\)};

    \node[qalab, anchor=south east, inner sep=1.4pt]
      at (a-Q2.north west) {(a)};

    \node[qaeq, anchor=north] at (2.28,-1.42) {%
      \(\displaystyle
        \bigl[\Upsilon_{3:0}\bigr]_{\boldsymbol{o},\boldsymbol{i}}
        =\sum_{\chi_1,\chi_2}
        [Q^{[3]}]_{o_3 i_3}^{\chi_2}\,
        [Q^{[2]}]_{o_2 i_2}^{\chi_2\chi_1}\,
        [Q^{[1]}]_{o_1 i_1}^{\chi_1}
      \)%
    };
  \end{scope}

  \begin{scope}[shift={(7.85,0.15)}]
    \QACore{b-Qk}{(0,0)}{\(Q^{[k]}\)}
    \draw[qamem] (b-Qk-L) -- ++(-\QAIOLen,0) coordinate (b-akp);
    \draw[qamem] (b-Qk-R) -- ++(\QAIOLen,0) coordinate (b-ak);
    \node[qaleg, anchor=east, xshift=-1.4pt] at (b-akp) {\(\chi_{k}\)};
    \node[qaleg, anchor=west, xshift=1.4pt] at (b-ak) {\(\chi_{k-1}\)};

    \draw[PTLiouvilleLeg] (b-Qk-o) -- ++(-\QAIOLen,0) coordinate (b-ok);
    \draw[PTLiouvilleLeg primed] (b-Qk-i) -- ++(\QAIOLen,0) coordinate (b-ik);
    \node[qaleg, anchor=east, xshift=-1.4pt] at (b-ok) {\(o_k\)};
    \node[qaleg, anchor=west, xshift=1.4pt] at (b-ik) {\(i_k\)};

    \node[qalab, anchor=south east, inner sep=1.4pt]
      at (b-Qk.north west) {(b)};

    \node[qaeq, anchor=north] at (0,-1.42) {%
      \(\displaystyle
        [Q^{[k]}]_{o_k i_k}^{\chi_{k}\chi_{k-1}}
      \)%
    };
  \end{scope}
\end{tikzpicture}} \caption{
        Matrix-product representation of a process tensor.
        (a)~A three-step PT-MPO with time running from right to left: each core \(Q^{[k]}\) carries a pair of double-wired system legs (output \(o_k\), input \(i_k\)) and neighbouring cores are joined by a thick memory link \(\chi_k\).
        (b)~Index anatomy of a generic interior core.
        Open system legs mark the times at which operations may be inserted, while the horizontal bonds transmit the compressed influence of the environment between different parts of the experiment.
    }
    \label{fig:process-tensor-anatomy}
\end{figure}
In the present implementation, core \(Q^{[k]}\), \(k=1,\ldots,n\), propagates the system over \([t_{k-1},t_k]\) and carries input and output legs \(i_k,o_k\), both tagged \code{tstep=k}; instruments between consecutive cores connect \(o_k\) to \(i_{k+1}\).
Here \(i_k\) and \(o_k\) are the system input and output indices of that core, while \(\chi_k\) is an internal memory index joining neighbouring cores.
The bond dimensions \(D_k=\dim(\chi_k)\) quantify how large an effective space must be carried across each temporal cut.
A Markovian process factorises into independent channels, so its Choi operator is a tensor product of ordinary single-step Choi operators and the corresponding PT-MPO needs only trivial memory links.
A non-Markovian process generally has \(D_k>1\).
A small value of \(D_k\) does not imply the absence of memory; it means that the relevant memory is compressible~\cite{pollockNonMarkovianQuantumProcesses2018,jorgensenExploitingCausalTensor2019}.

To illustrate the indices that exist in our Process Tensor MPO (PT-MPO), let us consider a three-step dense process tensor with one bath spin and a system spin (we will see how to construct this in the next subsection).
The first core contains the following site indices:
\begin{julialistingpair}[
    caption={Site indices of the first PT-MPO core.}, label={lst:pt-anatomy-siteinds},
    ]
    \begin{juliacode}[paired]
siteinds(pt, 1)
    \end{juliacode}
    \begin{juliaoutput}[paired]
2-element Vector{Index{Int64}}:
 (dim=4|id=810|"Liouv,n=1,ptype=S=1/2,tstep=1")'
 (dim=4|id=810|"Liouv,n=1,ptype=S=1/2,tstep=1")
    \end{juliaoutput}
\end{julialistingpair}
The primed index is \(i_1\), the unprimed index is \(o_1\), and their common \code{id} shows that they are two prime levels of the same ITensor index.
The numerical ID is generated at runtime and can change from what is shown above.

The temporal memory indices are equally direct:
\begin{julialistingpair}[
    caption={Memory-link indices of the three-step process tensor.}, label={lst:pt-anatomy-linkinds},
    ]
    \begin{juliacode}[paired]
linkinds(pt)
    \end{juliacode}
    \begin{juliaoutput}[paired]
2-element Vector{Index{Int64}}:
 (dim=4|id=388|"Link,PT,tstep=1")
 (dim=4|id=209|"Link,PT,tstep=2")
    \end{juliaoutput}
\end{julialistingpair}
These tags distinguish a PT-MPO from a conventional spatial MPO.
A physical PT leg has \code{Liouv} (Liouville rather than Hilbert space), \code{ptype=S=1/2} (the underlying physical site type), and \code{tstep=k} (temporal position); its prime level distinguishes input from output.
A memory bond has \code{PT} and \code{tstep=k} in addition to \code{Link}, replacing the usual spatial link position.
Here each bond has dimension \(4\), the retained bath Liouville dimension; under compression the effective dimensions \(D_k=\dim(\chi_k)\) may vary with \(k\).

Unknown property access is delegated to \code{core}, so familiar tensor-network inspection functions can be applied directly to \code{pt}.
For example, \code{linkdims(pt)} and \code{maxlinkdim(pt)} inspect the temporal memory bonds.
The package-specific helpers \code{input_sites}, \code{output_sites}, and \code{coupling_times} then expose the exact temporal legs on which instruments will act.
We postpone those contractions to the later sections.

Finally, connecting this object back to its Choi representation, the Liouville legs \(i_k\) and \(o_k\) are simply the column-major packing of the Hilbert-space Choi indices of Sec.~\ref{subsec:choi-instruments}.
Let \(a_k\) (\(a_k'\)) label the unprimed (primed) basis of \(\mathcal H_{\mathrm{in},k}\) and \(b_k\) (\(b_k'\)) likewise for \(\mathcal H_{\mathrm{out},k}\).
Eq.~\eqref{eq:column-vectorisation} then identifies
\begin{equation}
    i_k=(a_k',a_k),\qquad o_k=(b_k',b_k),
    \label{eq:choi-liouville-index-map}
\end{equation}
and the two representations of the same process are related by the reshuffling
\begin{equation}
    \bigl[\Upsilon_{n:0}^{\mathrm{Choi}}\bigr]_{(a_1 b_1\dots a_{n}b_{n}),(a_1' b_1'\dots a_{n}'b_{n}')}
    =
    \bigl[\Upsilon_{n:0}^{\mathrm{Liouville}}\bigr]_{(o_1\dots o_{n}),(i_1\dots i_{n})}.
    \label{eq:choi-to-liouville}
\end{equation}
ITensor primes on a PT core distinguish the input leg \(i_k\) from the output leg \(o_k\); they should not be confused with the Hilbert-space primes packed inside each Liouville index.

\markedsubsection{\tocjulia}{Ingredients to construct a \texttt{ProcessTensor}}
\label{subsec:pt-ingredients}

Having identified the anatomy of a \code{ProcessTensor}, we now specify the microscopic data needed to construct it.
We introduce these inputs in the same order in which they define the physics: first the accessible system and its free Hamiltonian, then the environment together with its initial state, free Hamiltonian, and coupling to the system, and finally the discrete time grid on which the process is represented.
Throughout, we use one system spin coupled to one bath spin for three time steps---the smallest running example that exhibits a non-trivial memory bond---so that each ingredient can be followed directly into the dense construction in the next subsection.

\textbf{1.
System}: The first ingredient is the accessible system.
The PT-MPO constructor infers the type of particle that the system represents from the site index used to construct it.
In v0.3.0 of \code{ProcessTensors.jl}, the supported system site types are \code{Spin-1/2}, \code{Spin-1}, \code{Qubit}, and \code{Boson}.
The system's free Hamiltonian is also used by the constructor to append the free evolution of the system to the PT-MPO.
In our small example, we use a single \code{Spin-1/2} system with the Hamiltonian
\begin{equation}
    H_S=hS_S^x, \qquad h=0.7.
    \label{eq:dense-example-system-hamiltonian}
\end{equation}
It is constructed from an ordinary Hilbert-space spin index:
\begin{julialistingpair}[
    caption={System Hamiltonian and \code{SpinSystem} constructor.}, label={lst:pt-ingredients-system},
    ]
    \begin{juliacode}[paired]
system_sites = siteinds("S=1/2", 1)

h = 0.7
H_S = OpSum()
H_S += h, "Sx", 1

system = spin_system(system_sites, H_S)
println(system)
    \end{juliacode}
    \begin{juliaoutput}[paired]
ProcessTensors.SpinSystem
  sites: 1
  space: Liouville
  site dims: 4
  dissipative: false
    \end{juliaoutput}
\end{julialistingpair}
The first line identifies the model type.
Although we supplied a Hilbert index of dimension \(2\), \code{spin_system} converted it internally into a Liouville index of dimension \(2^2=4\); this accounts for the next three lines.
The final line reports that no Lindblad jump operators were supplied.
The present process tensor builder requires a single-site system because the free-system propagation is embedded into every temporal core.
An initial system state is intentionally absent: it is an experimental preparation and will later be inserted into the first open process tensor leg as an instrument.

\textbf{2.
Environment}: The next ingredient is the non-Markovian environment and its microscopic content that dictates how it influences the system.
We store this microscopic content in an \code{AbstractBathMode}.
An environment is a collection of individual bath modes, and it may be empty.
In v0.3.0 of \code{ProcessTensors.jl}, the supported bath-mode site types are \code{Spin-1/2}, \code{Spin-1}, and \code{Boson}.
For each bath mode we need its Liouville site, local Hamiltonian, initial state, and coupling to the system.
The present implementation does not include initially correlated bath states.
In our example, we take
\begin{equation}
    H_E=\frac{\omega_E}{2}S_E^z, \qquad
    H_{SE}=gS_E^zS_S^z, \qquad \rho_E(0)=\lvert\!\downarrow\rangle \langle\downarrow\!\rvert,
    \label{eq:dense-example-bath-model}
\end{equation}
with \(\omega_E=1.1\) and \(g=0.35\):
\begin{julialistingpair}[
    caption={Bath Hamiltonian, initial state, coupling, and \code{SpinBath} constructor.}, label={lst:pt-ingredients-bath},
    ]
    \begin{juliacode}[paired]
bath_sites = siteinds("S=1/2", 1)
bath_sites_L = liouv_sites(bath_sites)

omega_E = 1.1
H_E = OpSum()
H_E += (omega_E / 2), "Sz", 1

psi_E0 = MPS(bath_sites, ["Dn"])
rho_E0 = to_dm(psi_E0)
rho_E0_L = to_liouville(rho_E0; sites=bath_sites_L)

g = 0.35
H_SE = OpSum()
H_SE += g, "Sz", 1, "Sz", 2

mode = spin_mode(
    bath_sites_L,
    H_E,
    rho_E0_L;
    coupling=H_SE,
)
environment = spin_bath([mode])

println(environment)
    \end{juliacode}
    \begin{juliaoutput}[paired]
ProcessTensors.SpinBath
  modes: 1
  space: Liouville
  site dims: 4
  bath Liouville dimension: 4

  mode summary:
    [1] SpinMode(dim=4, H_terms=1, coupling_terms=1)
    \end{juliaoutput}
\end{julialistingpair}
The two site labels in \(H_{SE}\) follow a local convention used by every independent bath mode: site \(1\) is the bath mode and site \(2\) is the system coupling site.
They do not refer to two sites inside the system.
This output first identifies a spin bath containing one mode.
Its single Liouville site again has dimension \(4\), so the complete bath Liouville space also has dimension \(D_E=4\).
The mode summary confirms that both the local bath Hamiltonian and the mode--system coupling contain one \code{OpSum} term.
Notice that \(\rho_E(0)\) was vectorised on the exact indices stored in \code{bath_sites_L}.
Two Liouville indices with the same dimension and tags are not interchangeable if they have different ITensor identities.

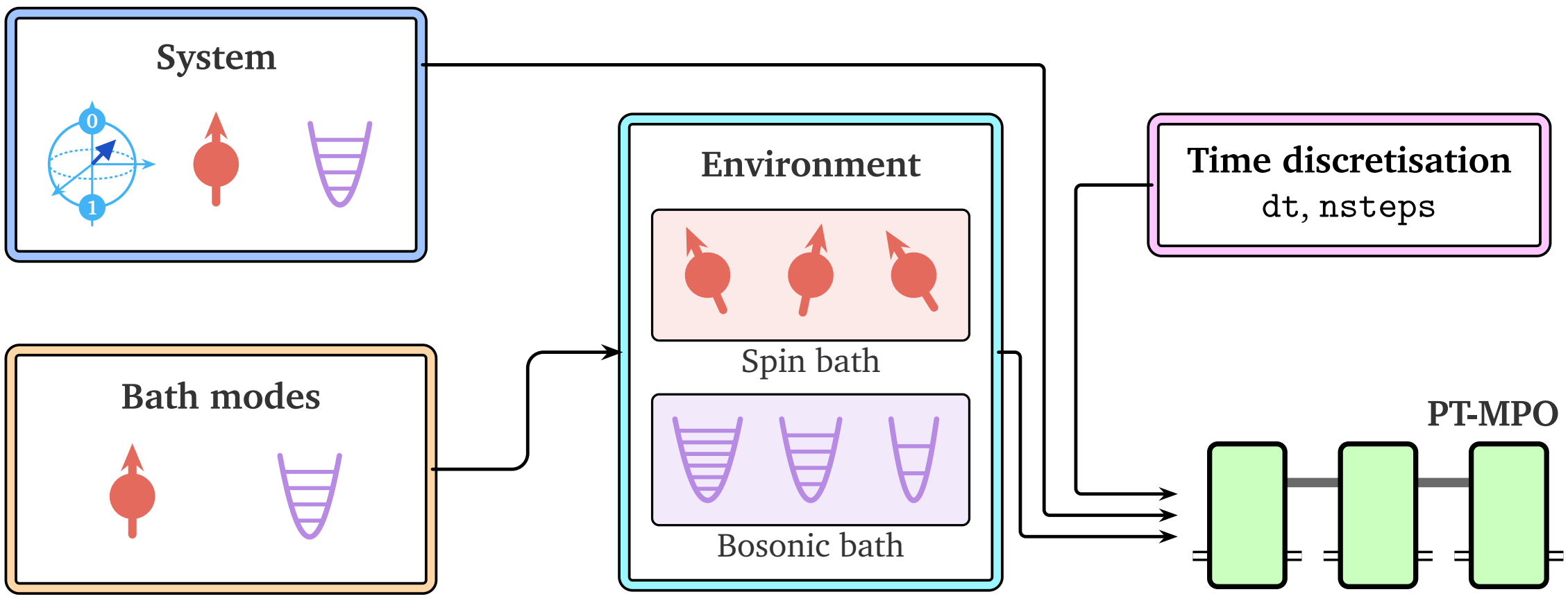
\begin{figure}[t]
    \centering \resizebox{\linewidth}{!}{
\begin{tikzpicture}[PTPicture]
  \definecolor{PTQubit}{HTML}{42B3F5}
  \definecolor{PTBlochVec}{HTML}{1D50C4}
  \definecolor{PTSpin}{HTML}{E36A5C}
  \definecolor{PTBoson}{HTML}{B78AE3}
  \colorlet{PTIngSys}{PTState}
  \colorlet{PTIngBath}{PTOutput}
  \colorlet{PTIngEnv}{PTInstrument}
  \colorlet{PTIngTime}{PTUnitaryFill}

  \tikzset{
    ingred box/.style={
      draw=black,
      line width=0.75pt,
      double,
      double distance=2.15pt,
      rounded corners=2.4pt,
      inner sep=2.7mm,
      fill=none,
    },
    time box/.style={
      draw=black,
      line width=0.75pt,
      double=PTIngTime,
      double distance=2.15pt,
      rounded corners=2.4pt,
      inner xsep=3.4mm,
      inner ysep=2.6mm,
      fill=white,
      align=center,
    },
    bath group/.style={
      draw=black,
      line width=0.65pt,
      rounded corners=2.0pt,
      inner xsep=2.4mm,
      inner ysep=2.0mm,
    },
    flow/.style={
      draw=black,
      line width=0.95pt,
      line cap=round,
      line join=round,
      rounded corners=1.6mm,
      -{Stealth[length=2.2mm, width=1.6mm]},
    },
    box title/.style={
      font=\normalsize\bfseries,
      text=PTLabel,
      inner sep=1.0pt,
    },
    box sub/.style={
      font=\small,
      text=PTLabel,
      inner sep=0.3pt,
    },
    icon slot/.style={
      inner sep=0pt,
      outer sep=0pt,
      minimum width=11.0mm,
      minimum height=13.2mm,
    },
    pt leg/.style={
      draw=black,
      line width=0.95pt,
      line cap=round,
      on background layer,
    },
    bloch axis/.style={
      draw=PTQubit,
      line width=0.62pt,
      line cap=round,
      -{Stealth[length=1.45mm, width=1.10mm, fill=PTQubit]},
    },
    bloch vec/.style={
      draw=PTBlochVec,
      line width=1.05pt,
      line cap=butt,
      -{Triangle[length=2.10mm, width=1.85mm, fill=PTBlochVec]},
    },
  }

  \newcommand{\IngQubit}[1]{%
    \begin{scope}[shift={#1}]
      \def\BlochR{4.35mm}%
      \draw[PTQubit, line width=0.75pt] (0,0) circle[radius=\BlochR];
      \draw[
        PTQubit,
        dash pattern=on 0.85pt off 0.65pt,
        line width=0.55pt,
      ] (0,0) ellipse[x radius=\BlochR, y radius=0.34*\BlochR];
      \draw[bloch axis] (0,-1.42*\BlochR) -- (0,1.48*\BlochR);
      \draw[bloch axis] (0,0) -- (1.48*\BlochR,0);
      \draw[bloch axis] (0,0) -- (-0.95*\BlochR,-0.74*\BlochR);
      \fill[PTQubit] (0,\BlochR) circle[radius=1.35mm];
      \fill[PTQubit] (0,-\BlochR) circle[radius=1.35mm];
      \node[
        font=\tiny\bfseries,
        text=white,
        inner sep=0pt,
      ] at (0,\BlochR) {0};
      \node[
        font=\tiny\bfseries,
        text=white,
        inner sep=0pt,
      ] at (0,-\BlochR) {1};
      \draw[bloch vec] (0,0) -- (0.56*\BlochR,0.58*\BlochR);
    \end{scope}%
  }
  \newcommand{\IngSpin}[2][0]{%
    \begin{scope}[shift={#2}, rotate=#1]
      \def\SpinLen{9.20mm}%
      \def\SpinR{2.30mm}%
      \def\SpinTailGap{1.55mm}%
      \fill[PTSpin] (0,0) circle[radius=\SpinR];
      \draw[
        PTSpin,
        line width=2.40pt,
        line cap=round,
        -{Stealth[length=2.80mm, width=2.30mm, fill=PTSpin]},
      ] (0,-\SpinR-\SpinTailGap) -- (0,-\SpinR-\SpinTailGap+\SpinLen);
    \end{scope}%
  }
  \newcommand{\IngBoson}[2][1]{%
    \begin{scope}[shift={#2}]
      \def\BosonH{0.820}%
      \pgfmathsetmacro{\BosonW}{min(0.33, 0.300/sqrt(#1))}%
      \pgfmathsetmacro{\BosonA}{\BosonH/(\BosonW*\BosonW)}%
      \pgfmathtruncatemacro{\BosonN}{max(2, round(4.2/#1))}%
      \draw[
        PTBoson,
        line width=1.55pt,
        line cap=round,
        line join=round,
      ] plot[domain=-\BosonW:\BosonW, samples=49]
        (\x, {\BosonA*\x*\x - 0.5*\BosonH});
      \pgfmathsetmacro{\BosonDy}{\BosonH/(\BosonN+1)}%
      \foreach \k in {1,...,\BosonN} {
        \pgfmathsetmacro{\BosonE}{-\BosonH/2 + \k*\BosonDy}%
        \pgfmathsetmacro{\BosonHW}{sqrt((\BosonE+0.5*\BosonH)/\BosonA)}%
        \draw[PTBoson, line width=1.15pt, line cap=round]
          (-\BosonHW, \BosonE) -- (\BosonHW, \BosonE);
      }
    \end{scope}%
  }

  \node[icon slot] (sys-q) at (0.20,3.50) {};
  \node[icon slot] (sys-s) at (1.45,3.50) {};
  \node[icon slot] (sys-b) at (2.70,3.50) {};
  \node[box title, above=1.8mm] (sys-lab) at ($(sys-q.north)!0.5!(sys-b.north)$) {System};
  \IngQubit{(sys-q.center)}
  \IngSpin{(sys-s.center)}
  \IngBoson{(sys-b.center)}
  \node[ingred box, double=PTIngSys, fit=(sys-lab)(sys-q)(sys-s)(sys-b)] (sys) {};

  \node[icon slot] (bm-box-l) at (0.20,0.15) {};
  \node[icon slot] (bm-box-r) at (2.80,0.15) {};
  \node[box title, above=1.8mm] (bath-lab)
    at ($(bm-box-l.north)!0.5!(bm-box-r.north)$) {Bath modes};
  \node[ingred box, double=PTIngBath, fit=(bath-lab)(bm-box-l)(bm-box-r)] (bath) {};
  \path let
    \p1 = (bath.west),
    \p2 = (bath.east),
    \p3 = (bm-box-l.center),
    \n1 = {(\x2-\x1-22mm)/3}
  in
    coordinate (bm-s-c) at (\x1+\n1+5.5mm,\y3)
    coordinate (bm-b-c) at (\x2-\n1-5.5mm,\y3);
  \node[icon slot] (bm-s) at (bm-s-c) {};
  \node[icon slot] (bm-b) at (bm-b-c) {};
  \IngSpin{(bm-s.center)}
  \IngBoson{(bm-b.center)}

  \node[
    bath group,
    fill=PTBoson!18,
    minimum width=3.20cm,
    minimum height=1.32cm,
    anchor=south,
  ] (bosonbath) at ([yshift=6.4mm]7.45,0 |- bath.south) {};
  \IngBoson[0.72]{([xshift=-10.4mm]bosonbath.center)}
  \IngBoson[1.05]{(bosonbath.center)}
  \IngBoson[1.70]{([xshift=10.4mm]bosonbath.center)}
  \node[box sub, below=1.2pt] (bosonbath-lab) at (bosonbath.south) {Bosonic bath};

  \node[
    bath group,
    fill=PTSpin!14,
    minimum width=3.20cm,
    minimum height=1.32cm,
    above=5.2mm of bosonbath,
  ] (spinbath) {};
  \IngSpin[24]{([xshift=-10.4mm]spinbath.center)}
  \IngSpin[-12]{(spinbath.center)}
  \IngSpin[32]{([xshift=10.4mm]spinbath.center)}
  \node[box sub, below=1.2pt] (spinbath-lab) at (spinbath.south) {Spin bath};

  \node[box title, above=2.8mm] (env-lab) at (spinbath.north) {Environment};
  \node[ingred box, double=PTIngEnv, fit=(env-lab)(spinbath)(bosonbath)(spinbath-lab)(bosonbath-lab)] (env) {};

  \path let
    \p1 = (env.east),
    \p2 = (env.south)
  in
    coordinate (pt-orig) at (\x1+5.15cm,\y2+7.2mm);
  \begin{scope}[shift={(pt-orig)}]
    \foreach \k in {0,1,2} {
      \PTTensor[
        fill=QAMPOcore,
        minimum width=7.6mm,
        minimum height=14.4mm,
      ]{ing-Q-\k}{(-\k*1.32,0)}{}
      \draw[PTLiouvilleLeg]
        ([yshift=3.1mm]ing-Q-\k.south west) -- ++(-1.7mm,0);
      \draw[PTLiouvilleLeg]
        ([yshift=3.1mm]ing-Q-\k.south east) -- ++(1.7mm,0);
    }
    \foreach \k [evaluate=\k as \knext using int(\k+1)] in {0,1} {
      \draw[PTLinkLeg, draw=PTBond]
        ([yshift=3.3mm]ing-Q-\k.west) -- ([yshift=3.3mm]ing-Q-\knext.east);
    }
    \node[box title, anchor=south east] (ptlab)
      at ([xshift=1.7mm, yshift=1.4mm]ing-Q-0.north east) {PT-MPO};
    \coordinate (pt-face) at (ing-Q-2.west);
    \coordinate (pt-in-sys)  at ([xshift=-3.2mm]pt-face);
    \coordinate (pt-in-time) at ([yshift=2.15mm]pt-in-sys);
    \coordinate (pt-in-env)  at ([yshift=-2.15mm]pt-in-sys);
    \coordinate (pt-right) at (ing-Q-0.east);
  \end{scope}

  \node[time box, anchor=north east] (time) at (pt-right |- env.north) {%
    \textbf{\normalsize Time discretisation}\\[-0.08em]
    {\small\texttt{dt}, \texttt{nsteps}}%
  };

  \coordinate (env-jog)  at ([xshift=2.2mm]env.east);
  \coordinate (sys-run)  at ([xshift=4.6mm]env.east);
  \coordinate (time-run) at ([xshift=3.2mm]sys-run);
  \tikzset{
    into pt/.style={
      flow,
      rounded corners=0.55mm,
      -{Stealth[length=1.9mm, width=1.35mm]},
    },
  }
  \path let
    \p1 = (bath.east),
    \p2 = (env.west)
  in
    coordinate (bath-turn) at ({0.5*(\x1+\x2)},\y1);
  \draw[flow] (bath.east) -- (bath-turn) |- (env.west);
  \draw[into pt] (env.east) -- (env-jog) -- (env-jog |- pt-in-env) -- (pt-in-env);
  \draw[into pt]
    (time.west) -- (time.west -| time-run) -- (time-run |- pt-in-time) -- (pt-in-time);
  \path (sys.north) -- (env.north) coordinate[midway] (sys-clear);
  \coordinate (sys-out) at (sys.east |- sys-clear);
  \draw[into pt]
    (sys-out) -- (sys-out -| sys-run)
    -- (sys-run |- pt-in-sys) -- (pt-in-sys);
\end{tikzpicture}} \caption{
        Microscopic ingredients of a \code{ProcessTensor}.
    }
    \label{fig:pt-ingredients-schematic}
\end{figure}

\textbf{3.
Time grid}: The last physical ingredient is the time grid,
\begin{equation}
    t_k=k\Delta t, \qquad k=0,\ldots,n_{\mathrm{steps}},
    \label{eq:process-tensor-time-grid}
\end{equation}
which is specified by
\begin{julialistingpair}[
    caption={Time grid for the dense process tensor example.}, label={lst:pt-ingredients-time},
    ]
    \begin{juliacode}[paired]
dt = 0.05
nsteps = 3
t_final = round(dt * nsteps; digits=10)
println("time grid: dt=$dt, nsteps=$nsteps, t_final=$t_final")
    \end{juliacode}
    \begin{juliaoutput}[paired]
time grid: dt=0.05, nsteps=3, t_final=0.15
    \end{juliaoutput}
\end{julialistingpair}
Process labels count the stored intervention slots, not the number of time stamps.
An \code{nsteps}\(=N\) process contains the cores \(Q^{[1]},\ldots,Q^{[N]}\), tagged \(\texttt{tstep}=1,\ldots,N\), and is denoted \(\Upsilon_{N:0}\); \code{t_final}\(=N\,\Delta t\) is the endpoint of the last propagation interval.
The present example is therefore \(\texttt{nsteps}=3\Longleftrightarrow Q^{[1]},Q^{[2]},Q^{[3]}\Longleftrightarrow\Upsilon_{3:0}\), with \(t_3=\texttt{t\_final}=0.15\).
Fig.~\ref{fig:pt-ingredients-schematic} summarises how these ingredients combine: a single-site system, an environment assembled from bath modes, and the chosen time grid.

%

\markedsubsection{\tocboth}{Builders to construct a \texttt{ProcessTensor}}
\label{subsec:pt-builders}

Having specified the physical ingredients in Sec.~\ref{subsec:pt-ingredients}, we now need to choose how to construct the corresponding process tensor.
In \code{ProcessTensors.jl}, this choice of construction algorithm is specified through a \emph{builder}.
The package currently provides two builders, \code{Dense()} and \code{ACE()}, both of which return the same \code{ProcessTensor} representation.
\code{Dense()} retains the complete environmental Liouville space and is suited to a single mode, a small multimode bath, or an exact reference calculation.
\code{ACE()} incorporates independent bath modes sequentially and compresses the temporal memory after each addition.

For the one-spin environment introduced above, the complete joint Liouville space is still sufficiently small for the \code{Dense()} builder.
To see what this method constructs, we return to the operational definition in Eq.~\eqref{eq:process-tensor-operational-definition}.
Between two consecutive intervention times, the system and environment evolve together under the one-step map
\begin{equation}
    \mathcal G_{S+E}(\Delta t)
    = \exp \left[ \Delta t \left( \mathcal L_S
    + \mathcal L_E
    + \mathcal L_{SE} \right) \right].
    \label{eq:complete-system-environment-step}
\end{equation}
Constructing the process tensor amounts to repeating this map across the chosen time grid while leaving the system input and output legs at every step open.
The initial environmental leg is contracted with the supplied state \(\lvert\rho_E(0)\rangle\!\rangle\), the environmental output of one step is connected to the environmental input of the next, and the final environmental leg is contracted with the trace effect \(\langle\!\langle I_E\rvert\).
These contractions implement precisely the initialization and final partial trace appearing in Eq.~\eqref{eq:process-tensor-operational-definition}; the system legs remain open because the corresponding preparations and interventions will be supplied later.

The environmental legs connecting successive propagators are the microscopic origin of the memory links introduced in Eq.~\eqref{eq:pt-mpo-decomposition}.
In a dense construction, they retain the complete bath Liouville space.
A bath with Hilbert-space dimension \(d_E\) therefore produces uncompressed memory links of dimension \(d_E^2\).
For \(N_E\) modes with local dimensions \(d_m\), the complete joint Liouville dimension is
\begin{equation}
    D_{S+E}^{(L)}
    = d_S^2 \prod_{m=1}^{N_E}d_m^2,
    \label{eq:dense-joint-liouville-dimension}
\end{equation}
which makes direct exponentiation practical only for a single mode or a small multimode environment.

Although Eq.~\eqref{eq:complete-system-environment-step} gives the complete physical propagator, the package does not construct it as one inseparable exponential.
Instead, it writes
\begin{equation}
    \mathcal L_{S+E}
    = \mathcal L_S+\mathcal L_{E+SE}, \qquad \mathcal L_{E+SE}
    := \mathcal L_E+\mathcal L_{SE}.
    \label{eq:system-environment-generator-separation}
\end{equation}
This separation reflects the architecture shared by the process tensor builders.
The bath and interaction generator \(\mathcal L_{E+SE}\) constructs the environmental influence and its temporal memory links, whereas \(\mathcal L_S\) generates the deterministic free evolution of the accessible system.
Free-system evolution does not itself create environmental memory, but it changes how the system interacts with that memory and must therefore remain part of the final process tensor.
Accordingly, \code{ProcessTensors.jl} constructs the environmental slab first and embeds the free-system map into every PT-MPO core afterwards; the system evolution is separated during construction, not discarded.

Because \(\mathcal L_S\) and \(\mathcal L_{E+SE}\) need not commute, their propagators cannot generally be multiplied without approximation.
Defining
\begin{equation}
    \mathcal M_S(\tau)
    = \exp(\tau\mathcal L_S), \qquad \mathcal Q_{E+SE}(\tau)
    = \exp(\tau\mathcal L_{E+SE}),
\end{equation}
the exact one-step map and the two available splittings are
\begin{equation}
    \begin{aligned}
    \mathcal G_{S+E}(\Delta t)
    &= \exp \left[ \Delta t \left( \mathcal L_S+\mathcal L_{E+SE} \right) \right] \\[1em]
    &\approx
    \begin{cases}
        \mathcal Q_{E+SE}(\Delta t)\, \mathcal M_S(\Delta t)
        &\quad \text{for \texttt{Trotter\{1\}()}}, \\[0.8em] \mathcal M_S(\Delta t/2)\, \mathcal Q_{E+SE}(\Delta t)\, \mathcal M_S(\Delta t/2)
        &\quad \text{for \texttt{Trotter\{2\}()}}.
    \end{cases}
    \end{aligned}
    \label{eq:system-bath-splitting}
\end{equation}
The first line is the first-order Lie--Trotter splitting; because it applies the two maps in a fixed order, we refer to it as the asymmetric choice.
The second is the Strang splitting, the familiar symmetric second-order formula~\cite{Trotter1959,strangConstructionComparisonDifference1968}.
For Hamiltonian evolution, \(\mathcal M_S(\tau)\) is the unitary channel generated by \(U_S(\tau)=\exp(-\mathrm{i}H_S\tau/\hbar)\); when the system contains Lindblad terms, it denotes the corresponding free-system CPTP map.
The symmetric choice reduces the local splitting error from \(\mathcal O(\Delta t^2)\) to \(\mathcal O(\Delta t^3)\), and hence the accumulated error at fixed final time from \(\mathcal O(\Delta t)\) to \(\mathcal O(\Delta t^2)\).
It does not eliminate time-discretisation error, so physical results will be more accurate as \(\Delta t\) is decreased.

With this construction, the process tensor for the one-spin example is obtained by
\begin{julialistingpair}[
    caption={Dense construction of the one-spin-bath process tensor.}, label={lst:pt-build-dense},
    ]
    \begin{juliacode}[paired]
using ITensors.Ops: Trotter

pt_dense = build_process_tensor(
    system;
    method=Dense(),
    environment=environment,
    dt=dt,
    nsteps=nsteps,
    sys_alg=Trotter{2}(),
    progress=false,
)

println(pt_dense)
    \end{juliacode}
    \begin{juliaoutput}[paired]
3-step ProcessTensor{SpinSystem, SpinBath} | dt=0.05 | t_final=0.15 | maxlinkdim=4

  system:      SpinSystem(nsites=1, dissipative=false)
  environment: SpinBath(nmodes=1, D_bath=4, coupling=true)
  core:        MPO{Liouville}(length=3, linkdims=[4, 4])
    \end{juliaoutput}
\end{julialistingpair}
The three MPO tensors correspond to the three propagation intervals specified by \code{nsteps}.
Each memory link has dimension \(4=2^2\), confirming that the dense builder has retained the complete Liouville space of the single bath spin.
No temporal compression has been introduced at this stage.

The dense product space becomes impractical for many microscopic modes.
However, when the environment constructed in Sec.~\ref{subsec:pt-ingredients} is a collection of initially uncorrelated modes, each with its own Hamiltonian and system coupling but no direct mode--mode coupling, its generator separates as
\begin{equation}
    \mathcal L_{E+SE}
    = \sum_{m=1}^{N_E}\mathcal L_{E_m+SE_m},
    \label{eq:ace-independent-mode-decomposition}
\end{equation}
This star-topology structure of the environment, where individual bath modes don't couple directly to each other, lets \code{ACE()} propagate each mode independently in its small Hilbert space, convert it to a closed influence PT-MPO, and absorb it sequentially without ever forming the full dense environmental operator.

Joining the influence of mode $m$ with the accumulated influence of the previous $m-1$ modes increases the temporal bond dimensions of the PT-MPO.
Each temporal bond now has to carry information about the past interactions of the system with all $m$ bath modes.
Fortunately, much of this information can often be represented using a smaller number of effective memory states.
ACE exploits this by compressing the temporal bonds using singular value decomposition (SVD) as each mode is incorporated.

Two parameters control this compression.
The \code{cutoff} ($\varepsilon$) sets the threshold for discarding singular values relative to the largest singular value at each decomposition, while \code{maxdim} ($\chi_{\max}$) places an upper bound on the number of singular values retained.
The resulting compressed PT-MPO serves as the starting point for incorporating the next bath mode.
When the mode generators do not commute, \code{combine_alg=Trotter{2}()} combines their influences using a symmetric second-order splitting.
We illustrate the sequential construction and compression of the PT-MPO in Appendix~\ref{app:sequential-ace}.
Further details and applications of ACE can be found in Refs.~\cite{cygorekSimulationOpenQuantum2022,cygorekACEGeneralpurposeNonMarkovian2024,lacroixTensorNetworkMethods2026}.

The two compression schedules available in \code{ACE()} differ in when the temporal bonds are truncated.
While \code{:zipup_cpp} truncates each temporal bond as the corresponding time blocks are joined, the default \code{:canonzip} first joins the entire PT-MPO and brings it into canonical form.
It then truncates each temporal bond as the orthogonality centre is moved along the chain.
We discuss the two schedules in Appendix~\ref{app:sequential-ace} and compare their accuracy and computational cost in Sec.~\ref{subsec:ace-compressors}.

For a vector \code{modes} whose elements were constructed as in the preceding subsection, the many-mode process is built with
\begin{juliacode}[
  caption={ACE construction for a bath of independent microscopic modes.},
  label={lst:pt-build-ace},
]
ace_environment = spin_bath(modes)

pt_ace = build_process_tensor(
    system;
    method=ACE(
        cutoff=1e-10,
        maxdim=512,
        compression=:canonzip,
    ),
    environment=ace_environment,
    dt=dt,
    nsteps=nsteps,
    sys_alg=Trotter{2}(),
    combine_alg=Trotter{2}(),
)
\end{juliacode}
The cutoff is a convergence parameter, not a target observable accuracy: increasing it discards more directions, while a smaller \code{maxdim} may force truncation above the cutoff.
Because generic SVD truncation need not preserve complete positivity or causal normalisation, aggressive compression can cause trace drift, small negative eigenvalues, or unstable observables.
Convergence therefore requires smaller cutoffs and larger caps while monitoring trace, Hermiticity, minimum eigenvalue, and target observables.

We can obtain the Choi operator defined in Sec.~\ref{subsec:choi-instruments} from a \code{ProcessTensor} using the function \code{choi_pt_mpo}.
\begin{julialistingpair}[
    caption={Choi MPO of the dense one-spin process tensor.}, label={lst:choi-pt-mpo},
    ]
    \begin{juliacode}[paired]
W = choi_pt_mpo(pt_dense)

j = 1
i = only(siteinds(W, j; tags="in", plev=0))
o = only(siteinds(W, j; tags="out", plev=0))
println((i, prime(i), o, prime(o)))
println(tr(W))
    \end{juliacode}
    \begin{juliaoutput}[paired]
((dim=2|id=95|"Choi,Site,in,tstep=1"), (dim=2|id=95|"Choi,Site,in,tstep=1")', (dim=2|id=556|"Choi,Site,out,tstep=1"), (dim=2|id=556|"Choi,Site,out,tstep=1")')
8.0 + 0.0im
    \end{juliaoutput}
\end{julialistingpair}
Here \(W\) is the unnormalized Choi operator, returned as an \code{MPO{Hilbert}} with one core for each propagation interval.
On each core there are four Hilbert indices of dimension \(d_S\): two for the input and output legs, and two for the ket and bra.
The tags \code{in} and \code{out} label the input and output ports, the unprimed index is ket-facing, and the primed index is bra-facing.
A point worth noting here is that priming changes its role: on the stored PT-MPO a prime separates the input leg from the output leg, whereas on \(W\) a prime separates the bra-facing index from the ket-facing index.


\section{Quantum instruments and multi-time experiments}
\label{sec:quantum-instruments}

Constructing a process tensor is only the first half of the story; the physics appears from it when we construct and contract the intermediate interventions of the system at each timestep.
The process tensor constructed in the previous section is deliberately left as an abstract object with its system input and output legs open for later intervention.
This is what makes the object reusable.
The same PT-MPO can describe uninterrupted reduced dynamics, a controlled experiment, a post-selected measurement trajectory, or a multi-time correlation function; what changes between these calculations is not the process tensor, but the instruments contracted with its temporal legs.
We first introduce these instruments in their strict operational sense, then explain the instrument interface and classification in \code{ProcessTensors.jl}, the lazy schedules that organise them, and the memory-bearing testers that correlate controls across time.
The section concludes with two key functions that turn these ingredients into physical results: \code{evaluate_process} and \code{evolve}.

\markedsubsection{\toctheory}{Operational meaning of instruments}
\label{subsec:instrument-operational-meaning}

A quantum operation describes one possible transformation of a system, including the possibility that the transformation occurs only for a selected measurement outcome.
For an outcome \(x\), it is a completely positive, trace-non-increasing map
\begin{equation}
    \mathcal A_x : \mathcal B(\mathcal H_{\mathrm{in}}) \longrightarrow \mathcal B(\mathcal H_{\mathrm{out}}), \qquad \mathcal A_x(\rho)
    = \sum_{\mu} K_{x\mu}\rho K_{x\mu}^{\dagger},
    \label{eq:instrument-operation-kraus}
\end{equation}
with
\begin{equation}
    \sum_{\mu} K_{x\mu}^{\dagger} K_{x\mu}\preceq \mathbb I.
    \label{eq:instrument-tni}
\end{equation}
Here, \(\mu\) labels the unresolved Kraus components associated with that outcome.
Complete positivity guarantees that
\begin{equation}
    (\mathcal A_x\otimes\mathcal I_R)(X)\geq0 \qquad\text{for every }X\geq0
    \label{eq:instrument-cp}
\end{equation}
and for an arbitrarily large untouched reference \(R\).
This requirement is essential in a multi-time setting: the system on which an intervention acts may already be correlated with an environment, an ancillary memory, or other degrees of freedom that are not part of the local description.
The inequality in Eq.~\eqref{eq:instrument-tni} then ensures that the trace of the unnormalised output can be interpreted as the probability of the selected event,
\begin{equation}
    p(x)=\operatorname{Tr}[\mathcal A_x(\rho)], \qquad \rho_x=\frac{\mathcal A_x(\rho)}{p(x)} \quad\text{when }p(x)>0.
    \label{eq:instrument-outcome-state}
\end{equation}

A quantum instrument is the complete family of such outcome maps,
\begin{equation}
    \mathfrak I=\{\mathcal A_x\}_{x\in\mathsf X},
    \qquad
    \sum_{x\in\mathsf X}\mathcal A_x
    \text{ is completely positive and trace preserving},
    \label{eq:quantum-instrument-family}
\end{equation}
or, equivalently,
\begin{equation}
    \sum_{x,\mu} K_{x\mu}^{\dagger} K_{x\mu}=\mathbb I.
    \label{eq:instrument-normalisation}
\end{equation}
The selected map \(\mathcal A_x\) is generally probabilistic and trace-non-increasing, while the non-selective operation \(\sum_x\mathcal A_x\), obtained by forgetting the outcome, is deterministic and trace preserving.
This distinction between an individual event and the complete experiment is the central operational content of the instrument formalism \cite{daviesOperationalApproachQuantum1970,ozawaQuantumMeasuringProcesses1984}.

Most familiar laboratory operations fit into this hierarchy.
An initial preparation has no incoming quantum state and is formally represented as a map from the one-dimensional space \(\mathbb C\) to the prepared state, $\mathcal P_{\rho_0}(\lambda)=\lambda\rho_0,$ where \(\lambda\) is a scalar weight, normally equal to one for a deterministic preparation.
A unitary pulse and a noise channel are deterministic two-sided maps from one system state to another.
A measurement outcome \(x\), by contrast, is represented by a positive operator \(E_x\), called a quantum effect.
The effects associated with all possible outcomes form a positive operator-valued measure (POVM),
\begin{equation}
    E_x\geq0, \qquad \sum_x E_x=\mathbb I,
\end{equation}
so each \(E_x\) is referred to, henceforth, as a POVM element and satisfies \(0\leq E_x\leq\mathbb I\).
For an input state \(\rho\), this POVM element assigns the outcome probability
\[
p(x)=\operatorname{Tr}(E_x\rho).
\]
Combining the POVM element \(E_x\) with a newly prepared state \(\sigma_x\) gives the measure-and-prepare operation
\begin{equation}
    \mathcal A_x^{\mathrm{MP}}(\rho)
    = \operatorname{Tr}(E_x\rho)\,\sigma_x,
    \label{eq:measure-and-prepare}
\end{equation}
where \(\operatorname{Tr}(E_x\rho)\) is the probability of obtaining outcome \(x\).
The original system state is discarded and replaced by \(\sigma_x\), while information about its past interactions may still remain in the environment.

An observable should be distinguished from an instrument outcome.
A positive effect \(E_x\) defines a physical event, whereas a general Hermitian observable \(O=\sum_x o_xE_x\) defines the weighted combination
\begin{equation}
    \langle O\rangle=\sum_x o_xp(x).
    \label{eq:observable-from-outcomes}
\end{equation}
The direct insertion of \(O\) into a tensor-network contraction is therefore a convenient linear probe, not necessarily a completely positive outcome map.
The package supports both uses: physical operations are used to describe experimental trajectories, while general operator insertions efficiently evaluate expectation values and correlation functions.

For a sequence of outcomes \(\boldsymbol{x}=(x_0,\ldots,x_{N-1})\), the process tensor in Eq.~\eqref{eq:process-tensor-operational-definition} returns the unnormalised conditional state
\begin{equation}
    \widetilde\rho_S^{(\boldsymbol{x})}(t_N)
    = \mathcal T_{N:0} \bigl[ \mathcal A_{x_{N-1}}^{(N-1)},\ldots, \mathcal A_{x_0}^{(0)} \bigr], \qquad p(\boldsymbol{x})
    = \operatorname{Tr} \widetilde\rho_S^{(\boldsymbol{x})}(t_N).
    \label{eq:instrument-trajectory}
\end{equation}
Summing over every outcome at every time replaces the selected maps by deterministic CPTP operations and restores unit total probability.
Thus, a process tensor itself is causally normalised, but a trajectory obtained from it need not have unit trace.
This is precisely the distinction anticipated at the end of Sec.~3.1 and formalised by the operational process tensor framework \cite{pollockNonMarkovianQuantumProcesses2018}.

\markedsubsection{\tocjulia}{Instrument organisation in \texttt{ProcessTensors.jl}}
\label{subsec:instrument-organisation}

The package uses the word \emph{instrument} slightly more broadly than the strict definition in Eq.~\eqref{eq:quantum-instrument-family}.
An \code{AbstractInstrument} is any lazily specified tensor that can be inserted on the system legs of a \code{ProcessTensor}.
This interface includes physical preparations and channels, but also observable insertions, arbitrary left--right actions, open-leg instructions, and user-supplied tensors.
The common interface is computational: it tells the contraction how to materialise an object on the correct PT indices.
As of v0.3.0, complete positivity and trace preservation are not inferred for an arbitrary custom tensor, so users who construct a physical protocol remain responsible for supplying physical maps.
\begin{figure}[t]
    \centering
    \scalebox{1.25}{\input{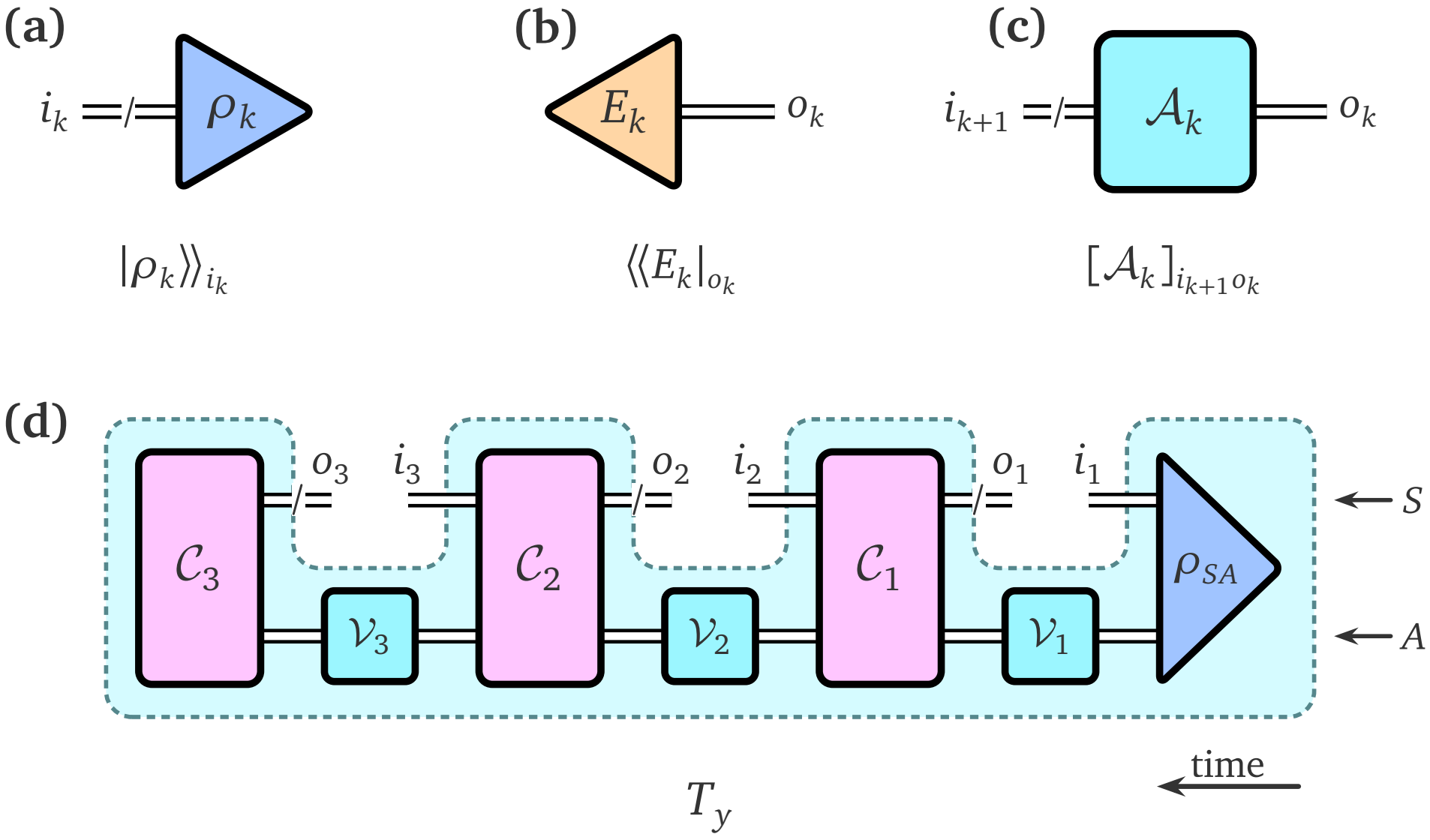}}
    \caption{
        Anatomy of the instrument objects contracted with a PT-MPO.
        (a)~An input-only preparation occupies the primed system index \(i_k\).
        (b)~An output-only effect occupies the unprimed index \(o_k\).
        (c)~A two-leg map joins \(o_k\) to \(i_{k+1}\) between adjacent cores.
        (d)~A tester \(T_y\): the joint initial state \(\rho_{SA}\) (blue triangle) meets the first process input \(i_1\), and there is no process output before that core; the open process ports are \(i_1,o_1,i_2,o_2,i_3,o_3\).
        Subsequent joint maps \(\mathcal C_1,\mathcal C_2,\mathcal C_3\) span both rails, while ancilla-only operations \(\mathcal V_1,\mathcal V_2,\mathcal V_3\) sit on the persistent \(A\) wire.
        The aqua dashed comb is the dual of Fig.~\ref{fig:channel-to-multitime-process}(c), with open Liouville slots above the boundary.
        Note that the primed and unprimed legs appear in the opposite direction in a tester instrument to match the indices of the PT-MPO.
    }
    \label{fig:instrument-anatomy}
\end{figure}

Two abstract subtypes encode the first structural distinction: \code{SingleLegInstrument} and \code{TwoLegInstrument}.
The first occupies one process tensor leg and therefore begins or terminates a system wire.
The second joins an output of one PT core to the input of the next and acts as a map between adjacent intervention slots.
Using the notation of Eq.~\eqref{eq:pt-mpo-decomposition}, the unprimed system index \(o_k\) is the output of the core \(Q^{[k]}\), whereas the primed index \(i_k\) is its input.
Their ITensor tags contain the same \code{tstep=k}; their prime levels distinguish the two roles,
\begin{equation}
    \operatorname{plev}(o_k)=0, \qquad \operatorname{plev}(i_k)=1.
    \label{eq:instrument-prime-convention}
\end{equation}
A between-attachment at anchor \(k\) connects \(o_k\) to \(i_{k+1}\),
\begin{equation}
    [\mathcal A_k]_{i_{k+1} o_k},
    \label{eq:two-leg-instrument-indices}
\end{equation}
while the initial preparation and terminal effect have only one leg,
\begin{equation}
    [\mathcal P_{\rho_0}]_{i_1}=\lvert\rho_0\rangle\!\rangle_{i_1}, \qquad [\mathcal M]_{o_{N}}=\langle\!\langle M\rvert_{o_{N}}.
    \label{eq:single-leg-instrument-indices}
\end{equation}
Figure~\ref{fig:instrument-anatomy} collects these cases and places them beside the persistent ancillary wire used by a tester.

The single-leg types are intentionally restrictive where the physics fixes their orientation.
\code{StatePreparation} acts only on an input leg, and \code{TraceOut} acts only on an output leg by inserting the vectorised identity effect \(\langle\!\langle\mathbb I\rvert\).
Likewise, \code{OpenInput} and \code{OpenOutput} are fixed to prime levels one and zero, respectively.
\code{ObservableMeasurement} targets an output leg by default, but may be placed on an input leg with \code{leg_plev=1}; the latter is useful when an operator must act from the right in a correlation-function schedule.
The two-leg constructors validate the neighbouring-time rule in Eq.~\eqref{eq:two-leg-instrument-indices} whenever concrete PT sites are supplied.

Table~\ref{tab:instrument-dictionary} gives the compact constructor dictionary needed for the remainder of the paper.
These constructors store Hilbert-space states, Hamiltonians, observables, or maps without immediately producing a dense tensor.
The corresponding Liouville-space \code{ITensor} is created only after a schedule is bound to a specific \code{ProcessTensor} in a contraction function.
\begin{table}[t]
    \centering
    \small
    {\rowcolors{2}{black!8}{white}
    \begin{tabular}{@{}p{0.35\linewidth}p{0.15\linewidth}p{0.40\linewidth}@{}}
        \hline
        Constructor & PT legs & Role in a contraction \\
        \hline
        \code{state_preparation(}\(\rho\)\code{)} & input & Initial or replacement state \\
        \code{observable_measurement(}\(O\)\code{)} & output/input & Effect or general observable insertion \\
        \code{trace_out()} & output & Deterministic identity effect \\
        \code{identity_operation()} & output--input & Identity channel between adjacent slots \\
        \code{unitary_propagation(}\(H\)\code{, sites)} & output--input & Control generated by a Hamiltonian; \(H(t)\) is also accepted \\
        \code{left_right_operator(}\(A,B\)\code{)} & output--input & Linear map \(\rho\mapsto A\rho B\) \\
        \code{left_action}, \code{right_action} & output--input & Convenient one-sided operator actions \\
        \code{ProductInstrument} & separate pair & Output effect multiplied by an input preparation \\
        \code{custom_twoleg_}\newline\code{instrument(...)} & output--input & User-supplied dense Liouville map \\
        \code{open_output()}, \code{open_input()} & one open leg & Keep a selected output or input unresolved \\
        \code{open_inout()} & two open legs & Keep both legs unresolved and independent \\
        \hline
    \end{tabular}}
    \caption{
        Principal lazy instrument constructors in \code{ProcessTensors.jl}.
        ``PT legs'' specifies which temporal indices the materialised object occupies.
    }
    \label{tab:instrument-dictionary}
\end{table}
Several physicality distinctions in Table~\ref{tab:instrument-dictionary} are worth retaining.
\code{identity_operation()} and unitary propagation are CPTP.
A normalised density operator defines a deterministic preparation, and a positive effect bounded by the identity defines a probabilistic measurement outcome.
By contrast, the general map \(\rho\mapsto A\rho B\) is not necessarily completely positive, an arbitrary observable is not necessarily an effect, and a \code{CustomTwoLegInstrument} is not automatically checked for complete positivity or trace preservation.
Even though these objects need not correspond to an operational instrument, they are still useful to compute physically relevant quantities such as multi-time correlation functions.
A \code{ProductInstrument} is produced by multiplying an output-side and an input-side single-leg object; for a POVM measurement and a normalised preparation it realises the causal break in Eq.~\eqref{eq:measure-and-prepare}.

\code{open_in, open_out, open_inout} constructors are bookkeeping operations rather than physical maps to keep track of which legs we wish to leave uncontracted by the end of a process evaluation.
They materialise as the scalar tensor \code{ITensor(1.0)} during contraction, deliberately leaving the claimed PT indices uncontracted.
They are different from \code{identity_operation()}.
The former retains two independent indices, whereas the latter contracts them through an identity channel.
Selective opening is important because \code{evaluate_process} returns a dense tensor whenever several system legs remain.
If \(m\) Liouville legs of a \(d\)-dimensional system are open, the dense object contains \(d^{2m}\) complex entries.
For a qubit, sixteen open legs already require \(4^{16}\) complex numbers, or \(64\,\mathrm{GiB}\) in \code{ComplexF64} before tensor overhead.
Open-leg schedules should therefore expose only the temporal indices required by the calculation.

\markedsubsection{\tocjulia}{Assembling multi-time experiments using \texttt{InstrumentSeq}}
\label{subsec:instrument-seq}

An experiment rarely contains only one operation.
\code{InstrumentSeq} is the lazy, time-indexed dictionary that records which instrument is inserted at every logical timestep.
Its three fields are
\begin{equation}
    \texttt{InstrumentSeq}
    = (\texttt{default},\texttt{entries},\texttt{nsteps}).
    \label{eq:instrument-seq-fields}
\end{equation}
The \code{default} fills ordinary between-attachments for which no explicit action is given; \code{entries} is a sparse dictionary of overrides; and \code{nsteps} sets the upper core index within which the instruments will act.
An attachment is stored by core index and leg role: \((k,\texttt{:input})\), \((k,\texttt{:output})\), or \((k,\texttt{:between})\).
A preparation is \((1,\texttt{:input})\), a terminal effect is \((N,\texttt{:output})\), and a map between consecutive cores is \((k,\texttt{:between})\), which joins \(o_k\) to \(i_{k+1}\).
The input of core 1 has no default, because the initial system state is not part of the process tensor.
An \(N\)-core process therefore materialises one preparation, \(N-1\) between-attachments, and one terminal action.

The three-step process \code{pt_dense} from Sec.~3.5 can be probed by preparing an up spin, applying an additional control Hamiltonian during the second bridge, and reading out \(S^z\) at the final output:

\begin{juliacode}[
    caption={A lazy instrument schedule for a controlled three-step experiment.},
    label={lst:instrument-seq-example},
]
psi0 = MPS(system_sites, ["Up"])
rho0 = to_dm(psi0)

H_control = OpSum()
H_control += 0.4, "Sy", 1

O_final = OpSum()
O_final += 1.0, "Sz", 1

seq = InstrumentSeq(
    default=identity_operation(),
    nsteps=pt_dense.nsteps,
)
seq += state_preparation(rho0), 1
seq += unitary_propagation(H_control, system.sites), 2
seq += observable_measurement(O_final), pt_dense.nsteps
\end{juliacode}

This incremental \code{+=} syntax resembles the use of \code{OpSum} in \code{ITensorMPS.jl}, but each tuple assigns an instrument to a time slot rather than adding an operator term.

The schedule in Listing~\ref{lst:instrument-seq-example} corresponds to the scalar contraction
\begin{equation}
    z
    = \langle\!\langle S^z\rvert_{o_3}
    Q^{[3]} \mathcal U_{\mathrm c}
    Q^{[2]} \mathcal I
    Q^{[1]} \lvert\rho_0\rangle\!\rangle_{i_1},
    \label{eq:instrument-seq-example}
\end{equation}
where the tensor contraction over the temporal memory indices \(\chi_1,\chi_2\) and the joined system indices is implicit.
The default identity supplies \(\mathcal I\) at step 1, the explicit entry at step 2 supplies \(\mathcal U_{\mathrm c}\), and the terminal observable closes the last output.
A callable control Hamiltonian on a between-attachment at anchor \(k\) is sampled at \((k-\tfrac12)\Delta t\), which is the midpoint of that propagation interval and is not the same statement as the attachment time \(k\Delta t\).
Replacing the terminal observable by \code{open_output()} turns the same history into a final reduced state; changing an intermediate entry to a measurement and preparation pair implements a causal break.
The
PT-MPO itself is unchanged in all three experiments.

During materialisation, consecutive single-leg output and input entries form their two-leg product.
This allows a measurement at one side of a temporal cut and a preparation at the other to be written separately while retaining the product structure in Eq.~\eqref{eq:measure-and-prepare}.
Conversely, incompatible placements are rejected before the costly contraction begins: an unpaired physical input action, a two-leg object at the terminal slot, or a timestep beyond \code{nsteps} produces an informative \code{ArgumentError} rather than a malformed tensor network.

\markedsubsection{\tocboth}{Memory-bearing instruments: process testers}
\label{subsec:process-testers}

An \code{InstrumentSeq} describes a product schedule whose entries are chosen independently at different intervention times.
A \emph{process tester} is the more general multi-time experimental apparatus inserted into the open system legs of a process tensor \cite{TheoreticalFrameworkQuantum,whiteUnifyingNonMarkovianCharacterization2025}.
It may contain an ancillary quantum system \(A\) that is initialised once and retained throughout the experiment, allowing information acquired from the system at one intervention to influence controls applied at a later time.

A constructive realisation of such a tester is specified by
\begin{equation}
    \mathbf T
    = \left( \rho_{SA},\; \{\mathcal C_k^{SA}\}_{k=1}^{N},\; \{\mathcal V_k^{A}\}_{k=1}^{N} \right),
    \label{eq:tester-sequential-realisation}
\end{equation}
where \(\rho_{SA}\) is the initial joint system--ancilla state,
\begin{equation}
    \mathcal C_k^{SA}: \mathcal B(\mathcal H_S\otimes\mathcal H_A) \longrightarrow \mathcal B(\mathcal H_S\otimes\mathcal H_A)
    \label{eq:tester-joint-map}
\end{equation}
is a joint system--ancilla operation, and
\begin{equation}
    \mathcal V_k^{A}: \mathcal B(\mathcal H_A) \longrightarrow \mathcal B(\mathcal H_A)
    \label{eq:tester-ancilla-map}
\end{equation}
acts only on the retained ancilla.
These ingredients correspond directly to Fig.~\ref{fig:instrument-anatomy}(d): \(\rho_{SA}\) enters at the right boundary, the maps \(\mathcal C_k^{SA}\) span the system and ancillary rails, and the maps \(\mathcal V_k^A\) act on the persistent ancillary wire as \(\mathcal I_S\otimes\mathcal V_k^A\).
Numerically, the former become two-site Liouville tensors and the latter one-site tensors, while the same ancillary index is contracted forward through the complete network.
The system legs between successive joint maps remain available for contraction with the PT-MPO and therefore carry the opposite prime-level orientation to the matching process tensor legs.

Because the ancillary degree of freedom is not reset between interventions, the Choi tensor of a correlated tester generally does not factorise into time-local operations,
\begin{equation}
    \mathbf T \neq \bigotimes_{k=0}^{N-1} \widehat{\mathcal A}_k .
    \label{eq:correlated-tester}
\end{equation}
The product form is recovered when the ancilla is trivial or is independently reset after every intervention.
An outcome-valued tester is obtained by terminating the network with a POVM \(\{F_y\}\),
\begin{equation}
    F_y\geq0, \qquad \sum_yF_y=\mathbb I_{SA}, \qquad p(y\vert\Upsilon)
    = \operatorname{Tr}\!\left[F_y\,\omega_{SA}(\Upsilon)\right],
    \label{eq:tester-terminal-povm}
\end{equation}
where \(\omega_{SA}(\Upsilon)\) is the final state produced after contracting the memory-bearing network with the process \(\Upsilon\).
Absorbing this sequential realisation and its terminal POVM into Choi operators gives the process-POVM elements \cite{zimanProcessPositiveoperatorvaluedMeasure2008,TheoreticalFrameworkQuantum}
\begin{equation}
    T_y\geq0, \qquad p(y\vert\Upsilon)=T_y\star\Upsilon, \qquad \sum_yT_y=T_{\mathrm{det}},
    \label{eq:tester-generalised-born-rule}
\end{equation}
where \(T_{\mathrm{det}}\) is the causally normalised deterministic tester.
Its sequential realisation uses CPTP maps \(\mathcal C_k^{SA}\) and \(\mathcal V_k^A\); an individual outcome branch may instead be CP and trace non-increasing, provided that the complete set of branches sums to a CPTP deterministic strategy.

\code{ProcessTensors.jl} represents Eq.~\eqref{eq:tester-sequential-realisation} using two objects.
A \code{TesterMemory} stores the ancillary site and its initial state, whereas a \code{TesterSeq} stores the ancillary-only and joint actions applied at each timestep.
System-only controls remain in the ordinary \code{InstrumentSeq}; in the current API, the initial state is assembled as \(\rho_{SA}=\rho_S\otimes\rho_A\) from \code{InstrumentSeq} and \code{TesterMemory}.
\begin{juliacode}[
    caption={A single-qubit tester with reusable joint and local unitaries.},
    label={lst:tester-seq-example},
]
system_sites = siteinds("Qubit", 1)
tester_sites = siteinds("Qubit", 1)
rho_A0 = to_dm(MPS(tester_sites, ["1"]))
memory = tester_memory(tester_sites, rho_A0)

U_SA = op("SWAP", only(system_sites), only(tester_sites))
U_A = op("X", only(tester_sites))
joint_U_SA = joint_unitary(U_SA, system_sites, tester_sites)
local_U_A = tester_unitary(U_A, tester_sites)

tester_seq = TesterSeq(nsteps=pt_dense.nsteps)
tester_seq += joint_U_SA, 1
tester_seq += local_U_A, 2
tester_seq += joint_U_SA, 3
\end{juliacode}
The site ordering of \code{U_SA} is system then tester memory, matching \code{vcat(system_sites, tester_sites)}.
The joint unitary at steps 1 and 3 couples the system and ancilla, while the local unitary at step 2 acts only on the retained ancilla memory.
Unspecified timesteps use \code{tester_identity()}.
The current implementation supports one tester memory site and joint actions on one system site and one tester memory site.
Tester actions are kept in \code{TesterSeq} and cannot be added to an \code{InstrumentSeq}, preventing the two schedules from being mixed.

\markedsubsection{\tocjulia}{Evaluating and evolving a process tensor}
\label{subsec:evaluate-and-evolve}

\begin{figure}[ht]
    \centering
    \scalebox{0.85}{
\begin{tikzpicture}[PTPicture]
  \def\QACoreW{10.2mm}%
  \def\QACoreH{16.8mm}%
  \def\QAIORaise{3.5mm}%
  \def\QABondRaise{3.6mm}%
  \def\QAdx{3.10}%
  \def\QAoff{0.92}%
  \def\cPad{2.3mm}%
  \def\GNineLabX{-2.55}%
  \def\GNineLhsX{-1.15}%
  \colorlet{PTScalarFill}{PTScalar}
  \tikzset{
    g9lab/.style={
      font=\large\bfseries,
      text=PTLabel,
      inner sep=1.0pt,
      anchor=north west,
    },
    g9leg/.style={
      font=\footnotesize,
      text=PTLabel,
      inner sep=0.5pt,
    },
    g9eq/.style={
      font=\footnotesize,
      text=PTLabel,
      align=center,
      inner sep=0.4pt,
    },
    g9mem/.style={
      draw=PTBond,
      line width=\PTLinkLW,
      line cap=butt,
      line join=round,
      double=none,
      on background layer,
    },
    g9scalar/.style={
      circle,
      draw=black,
      fill=PTScalarFill,
      minimum size=6.0mm,
      inner sep=0pt,
      outer sep=0pt,
      line width=\PTCoreStroke,
    },
  }

  \newcommand{\QACore}[3]{%
    \PTTensor[
      fill=QAMPOcore,
      minimum width=\QACoreW,
      minimum height=\QACoreH,
      font=\normalsize,
    ]{#1}{#2}{#3}%
    \coordinate (#1-o) at ([yshift=\QAIORaise]#1.south west);
    \coordinate (#1-i) at ([yshift=\QAIORaise]#1.south east);
    \coordinate (#1-L) at ([yshift=\QABondRaise]#1.west);
    \coordinate (#1-R) at ([yshift=\QABondRaise]#1.east);
  }

  \newcommand{\GNinePT}[1]{%
    \QACore{#1-Q2}{(0.00,0)}{\(Q^{[3]}\)}
    \QACore{#1-Q1}{(\QAdx,0)}{\(Q^{[2]}\)}
    \QACore{#1-Q0}{(2*\QAdx,0)}{\(Q^{[1]}\)}
    \draw[g9mem] (#1-Q2-R) -- (#1-Q1-L) coordinate[midway] (#1-chi2);
    \draw[g9mem] (#1-Q1-R) -- (#1-Q0-L) coordinate[midway] (#1-chi1);
    \node[g9leg, above=2.8pt] at (#1-chi2) {\(\chi_2\)};
    \node[g9leg, above=2.8pt] at (#1-chi1) {\(\chi_1\)};
    \coordinate (#1-roof) at ([yshift=\cPad]#1-Q0.north);
    \coordinate (#1-TL) at ([xshift=-\cPad]#1-Q2.west |- #1-roof);
    \coordinate (#1-TR) at ([xshift=\cPad]#1-Q0.east |- #1-roof);
    \coordinate (#1-Q0SE) at ($ (#1-Q0.south east)+(\cPad,-\cPad) $);
    \coordinate (#1-Q0SW) at ($ (#1-Q0.south west)+(-\cPad,-\cPad) $);
    \coordinate (#1-Q1SE) at ($ (#1-Q1.south east)+(\cPad,-\cPad) $);
    \coordinate (#1-Q1SW) at ($ (#1-Q1.south west)+(-\cPad,-\cPad) $);
    \coordinate (#1-Q2SE) at ($ (#1-Q2.south east)+(\cPad,-\cPad) $);
    \coordinate (#1-Q2SW) at ($ (#1-Q2.south west)+(-\cPad,-\cPad) $);
    \coordinate (#1-slot) at ([yshift=1.6mm]#1-Q0.center);
    \coordinate (#1-g0R) at ([xshift=-\cPad]#1-Q0.west |- #1-slot);
    \coordinate (#1-g0L) at ([xshift=\cPad]#1-Q1.east |- #1-slot);
    \coordinate (#1-g1R) at ([xshift=-\cPad]#1-Q1.west |- #1-slot);
    \coordinate (#1-g1L) at ([xshift=\cPad]#1-Q2.east |- #1-slot);
    \begin{scope}[on background layer]
      \filldraw[
        draw=PTChannel!55!black,
        fill=PTChannel!42,
        fill opacity=1,
        draw opacity=1,
        dash pattern=on 1.7pt off 1.25pt,
        line width=0.85pt,
        rounded corners=5.2pt,
      ]
        (#1-TL) -- (#1-TR)
        -- (#1-Q0SE) -- (#1-Q0SW)
        -- (#1-g0R) -- (#1-g0L)
        -- (#1-Q1SE) -- (#1-Q1SW)
        -- (#1-g1R) -- (#1-g1L)
        -- (#1-Q2SE) -- (#1-Q2SW)
        -- cycle;
    \end{scope}
    \coordinate (#1-iolab) at ([yshift=-2.8mm]#1-Q2SW);
    \node[g9leg, anchor=north] at (#1-Q2-o |- #1-iolab) {\(o_3\)};
    \node[g9leg, anchor=north] at (#1-Q2-i |- #1-iolab) {\(i_3\)};
    \node[g9leg, anchor=north] at (#1-Q1-o |- #1-iolab) {\(o_2\)};
    \node[g9leg, anchor=north] at (#1-Q1-i |- #1-iolab) {\(i_2\)};
    \node[g9leg, anchor=north] at (#1-Q0-o |- #1-iolab) {\(o_1\)};
    \node[g9leg, anchor=north] at (#1-Q0-i |- #1-iolab) {\(i_1\)};
  }

  \newcommand{\GNineRho}[1]{%
    \PTInstrumentNode[kind=ket,fill=PTState]
      {#1-rho}{($ (#1-Q0-i)+(\QAoff,0) $)}{\(\rho_0\)}
    \draw[PTLiouvilleLeg primed] (#1-Q0-i) -- (#1-rho.west);
  }

  \newcommand{\GNineId}[1]{%
    \draw[PTLiouvilleLeg] (#1-Q0-o) -- (#1-Q1-i);
  }

  \newcommand{\GNineU}[1]{%
    \PTTensor[fill=PTUnitaryFill,minimum width=7.2mm,minimum height=7.2mm]
      {#1-U}{($ (#1-Q1-o)!0.5!(#1-Q2-i) $)}{\(U\)}
    \draw[PTLiouvilleLeg] (#1-Q1-o) -- (#1-U.east);
    \draw[PTLiouvilleLeg primed] (#1-U.west) -- (#1-Q2-i);
  }

  \begin{scope}[shift={(0.05, 7.00)}]
    \node[g9lab] at (\GNineLabX, 1.42) {(a)};
    \node[g9scalar] (a-lhs) at (\GNineLhsX, 0.08) {};
    \node[g9eq, anchor=north] at ([yshift=-2.8mm]a-lhs.south)
      {\(\langle O(t_3\vert U,\mathbb{I},\rho_0)\rangle\)};
    \begin{scope}[shift={(2.85, 0.12)}]
      \GNinePT{a}
      \GNineRho{a}
      \GNineId{a}
      \GNineU{a}
      \PTInstrumentNode[kind=bra,fill=PTInstOut]
        {a-O}{($ (a-Q2-o)+(-\QAoff,0) $)}{\(O\)}
      \draw[PTLiouvilleLeg] (a-Q2-o) -- (a-O.east);
    \end{scope}
    \node[font=\normalsize, text=PTLabel]
      at ($ (a-lhs) !0.5! (a-Q2.west |- a-lhs) $) {\(=\)};
  \end{scope}

  \begin{scope}[shift={(0.05, 3.50)}]
    \node[g9lab] at (\GNineLabX, 1.42) {(b)};
    \PTInstrumentNode[kind=ket,fill=PTState]{b-lhs}{(\GNineLhsX,0.08)}{}
    \draw[PTLiouvilleLeg] (b-lhs.west) -- ++(-0.52,0) coordinate (b-lhs-leg);
    \node[g9leg, anchor=east, xshift=-1.4pt] at (b-lhs-leg) {\(o_3\)};
    \node[g9eq, anchor=north] at ([yshift=-2.8mm]b-lhs.south)
      {\(\lvert\rho(t_3\vert U,\mathbb{I},\rho_0)\rangle\!\rangle\)};
    \begin{scope}[shift={(2.85, 0.12)}]
      \GNinePT{b}
      \GNineRho{b}
      \GNineId{b}
      \GNineU{b}
      \draw[PTLiouvilleLeg] (b-Q2-o) -- ++(-0.78,0);
    \end{scope}
    \node[font=\normalsize, text=PTLabel]
      at ($ (b-lhs) !0.5! (b-Q2.west |- b-lhs) $) {\(=\)};
  \end{scope}

  \begin{scope}[shift={(0.05, 0.15)}]
    \node[g9lab] at (\GNineLabX, 1.42) {(c)};
    \PTInstrumentNode[kind=ket,fill=PTState]{c-lhs}{(\GNineLhsX,0.08)}{}
    \draw[PTLiouvilleLeg] (c-lhs.west) -- ++(-0.52,0) coordinate (c-lhs-leg);
    \node[g9leg, anchor=east, xshift=-1.4pt] at (c-lhs-leg) {\(o_2\)};
    \node[g9eq, anchor=north] at ([yshift=-2.8mm]c-lhs.south)
      {\(\lvert\rho(t_2)\rangle\!\rangle\)};
    \begin{scope}[shift={(2.85, 0.12)}]
      \GNinePT{c}
      \GNineRho{c}
      \GNineId{c}
      \draw[PTLiouvilleLeg] (c-Q1-o) -- ++(-0.55,0);
      \PTTraceOut{c-tr}{($ (c-Q2-o)+(-0.52,0) $)}
      \draw[PTLiouvilleLeg] (c-Q2-o) -- (c-tr-east);
      \PTInstrumentNode[kind=ket,fill=PTState]
        {c-Id}{($ (c-Q2-i)+(\QAoff,0) $)}{\(\rho_{\mathrm{M}}\)}
      \draw[PTLiouvilleLeg primed] (c-Q2-i) -- (c-Id.west);
    \end{scope}
    \node[font=\normalsize, text=PTLabel]
      at ($ (c-lhs) !0.5! (c-Q2.west |- c-lhs) $) {\(=\)};
  \end{scope}
\end{tikzpicture}}
    \caption{
        Evaluation and evolution of the instrument sequence in Listing~\ref{lst:instrument-seq-example}.
        The dashed comb is the process tensor, while \(\lvert\rho_0\rangle\!\rangle\), \(\mathbb{I}\), \(U\), and \(\langle\!\langle O \rvert\) are the instruments that sit on the open system legs.
        (a)~\code{evaluate_process} with an expectation of an observable: every system leg is closed and the process returns the conditional scalar \(\langle O(t_3\vert U,\mathbb{I},\rho_0)\rangle\).
        (b)~The same history with \code{open_output()} at the last slot: \(o_3\) remains unresolved and the process returns the conditional Liouville state \(\lvert\rho(t_3\vert U,\mathbb{I},\rho_0)\rangle\!\rangle\).
        (c)~An \code{evolve} snapshot at \(t_2\): past controls are retained, the output \(o_2\) is left open, and the unused future core \(Q^{[3]}\) is closed by a trace-out on \(o_3\) and a preparation \(\lvert\rho_{\mathrm{M}}\rangle\!\rangle^{i_3}
        =\lvert\mathbb{I}/d\rangle\!\rangle^{i_3}\).
    }
    \label{fig:evaluate-evolve-schedules}
\end{figure}
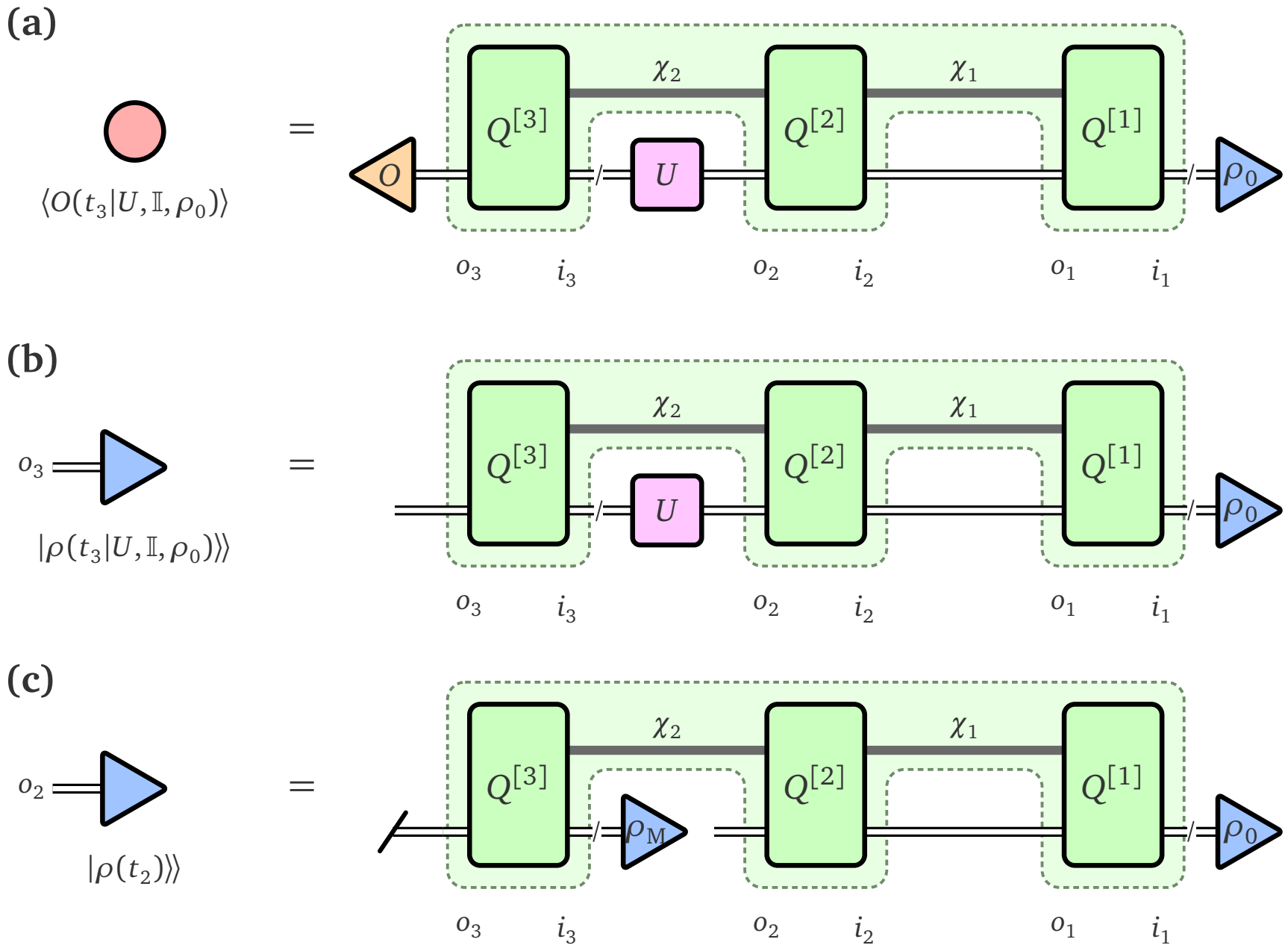

The objects introduced above are completed by \code{evaluate_process}.
Given a PT-MPO \(\Upsilon\) and a schedule \(\mathbf A\), the function validates the claimed temporal legs, materialises each lazy instrument on the corresponding PT sites, optionally compiles the tester memory wire, and contracts the resulting network chronologically.
Abstractly,
\begin{equation}
    R_{\mathbf A}
    = \operatorname{Contr} \!\left[ \Upsilon, \mathcal P_{\rho_0}, \mathcal A_1,\ldots,\mathcal A_{N-1}, \mathcal M_N \right],
    \label{eq:evaluate-process-contraction}
\end{equation}
where the nature of \(R_{\mathbf A}\) is determined by the system indices that the schedule leaves unresolved.
Figure~\ref{fig:evaluate-evolve-schedules} shows the three return cases and the related sequence of snapshot contractions used by \code{evolve}.
\begin{table}[h]
    \centering \small
    \begin{tabular}{@{}p{0.20\linewidth}p{0.29\linewidth}p{0.42\linewidth}@{}}
        \hline
        Open system legs & Julia return type & Interpretation \\ \hline
        0 & \code{ComplexF64} & Probability, trace, expectation value, or correlation scalar \\
        1 & \code{MPS{Liouville}} & Reduced state-like Liouville vector \\
        2 or more & \code{ITensor} & Dense partially contracted multi-time object \\ \hline
    \end{tabular}
    \caption{Return type of one \code{evaluate_process} call.
    A batch of fully contracted schedules returns one \code{Vector{ComplexF64}}.}
    \label{tab:evaluate-return-types}
\end{table}

A result with several open legs can be interpreted mathematically as a reduced or partially contracted process tensor, but its present Julia type is a dense \code{ITensor}, not a \code{ProcessTensor}.
This distinction matters because the returned object no longer carries the PT-MPO metadata or temporal compression of the original process.
A fully contracted result is a probability only when the terminal and intermediate insertions form a physical instrument; with a general observable or left--right action, the same scalar may instead be an expectation value or correlation function.

The function \code{open_leg_info} predicts which input and output times remain unresolved before a contraction is attempted.
In the following schedule, \code{open_inout()} at step 2 leaves \(o_2\) and \(i_3\) independent while the initial preparation and final trace close the remaining boundary legs:

\begin{julialistingpair}[
    caption={Inspecting the open legs before constructing a dense reduced process.}, label={lst:open-leg-info},
    ]
    \begin{juliacode}[paired]
seq_open = InstrumentSeq(
    default=identity_operation(),
    nsteps=pt_dense.nsteps,
)
add!(seq_open, state_preparation(rho0), 1)
add!(seq_open, open_inout(), 2)
add!(seq_open, trace_out(), pt_dense.nsteps)

info = open_leg_info(pt_dense, seq_open)
reduced = evaluate_process(pt_dense, seq_open; progress=false)

println("open input tsteps: ", info.open_in)
println("open output tsteps: ", info.open_out)
println("expected open legs: ", info.n_open_expected)
println("open dimensions: ", info.open_dims)
println("return type: ", typeof(reduced))
    \end{juliacode}
    \begin{juliaoutput}[paired]
open input tsteps: [3]
open output tsteps: [2]
expected open legs: 2
open dimensions: [4, 4]
return type: ITensor
    \end{juliaoutput}
\end{julialistingpair}

This diagnostic turns the \(d^{2m}\) open-leg scaling into an immediate memory estimate.
For example, the dimensions in Listing~\ref{lst:open-leg-info} predict a \(4\times4\) dense object before the PT contraction begins.
The helper also reports missing input or output coverage, allowing malformed schedules to be detected independently of the eventual return type.

The essential software advantage is now visible.
Once \code{pt_dense} or an ACE-compressed PT has been constructed, different sequences can be evaluated without rebuilding the environmental influence.
A terminal trace tests normalisation, a terminal observable gives an expectation value, a selected positive effect gives an outcome probability, an intermediate measurement--preparation pair gives a conditional trajectory, and selected open legs expose a reduced map.
The same mechanism also supports the multi-time left--right insertions used by correlation functions.

The tester of Sec.~\ref{subsec:process-testers} is contracted by the same function.
Recalling Listing~\ref{lst:tester-seq-example}, \code{memory} carries the ancillary initial state and \code{tester_seq} stores the joint and local unitaries; \code{seq} remains the system schedule of Listing~\ref{lst:instrument-seq-example}.
Passing both objects into \code{evaluate_process} compiles the persistent \(A\) wire of Fig.~\ref{fig:instrument-anatomy}(d) and traces it out after the final interval, so the return type is still fixed by the open \emph{system} legs:
\begin{juliacode}[
    caption={Evaluating the process tensor against the tester of Listing~\ref{lst:tester-seq-example}.},
    label={lst:evaluate-tester},
]
result = evaluate_process(
    pt_dense,
    seq;
    tester_memory=memory,
    tester_seq=tester_seq,
    progress=false,
)
\end{juliacode}

For the common special case in which the desired output is the reduced system state at every stored timestep, repeatedly assembling schedules by hand would be unnecessary.
The \code{evolve} interface performs these contractions and returns both Liouville- and Hilbert-space trajectories.
A custom \code{InstrumentSeq} may be supplied in place of \code{rho0} alone when the trajectory includes control operations:
\begin{juliacode}[
    caption={Reduced dynamics from the process tensor and the instrument sequence of Listing~\ref{lst:instrument-seq-example}.},
    label={lst:evolve-example},
]
trajectory = evolve(pt_dense, seq; progress=false)

times = trajectory.times
rho_liouville = trajectory.states_liouville
rho_hilbert = trajectory.states_hilbert
\end{juliacode}
The returned arrays contain the initial state together with one snapshot after every stored PT core, so an \(N\)-core process yields \(N+1\) states.
For the three-step example the array index \(j=1,2,3,4\) labels the physical times \(0,\Delta t,2\Delta t,3\Delta t\).
Later instruments in \code{seq} cannot affect an earlier reduced state since they are protected by the causality (no-signalling-from-the-future) property of the process tensor, Eq.~\eqref{eq:process-tensor-causality} in Sec.~\ref{subsec:from-channels}.
With a tester present, \code{states_liouville} and \code{states_hilbert} still contain the reduced system states; \code{memory_states_{liouville,hilbert}} are returned by default (and may be omitted with \code{return_memory=false}), and the joint fields \code{joint_states_{liouville,hilbert}} can be requested with \code{return_joint=true}.

Figure~\ref{fig:evaluate-evolve-schedules} depicts the schedule for one snapshot.
The past preparation and controls are retained, the required output is left open, and every later core is discarded through the disconnected CPTP closure
\begin{equation}
    \langle\!\langle\mathbb I\rvert_{o_j} \otimes \lvert\mathbb I/d\rangle\!\rangle^{i_{j+1}}.
    \label{eq:evolve-future-closure}
\end{equation}
The reference option \code{contraction=:evaluate} constructs precisely this full schedule and calls \code{evaluate_process} once per snapshot, giving an \(O(N^2)\) contraction in the number of PT cores.
The default \code{contraction=:closures} evaluates the same trajectory with one backward sweep of future closures followed by one forward prefix contraction, reducing the timestep scaling to \(O(N)\).
For a compressed PT, these backward closure tensors are essential: a temporal bond \(\chi_k\) is an effective memory basis and cannot in general be terminated by inserting a bare bath trace vector.


\section{Examples of process tensor workflows}
\label{sec:pt-workflows}

With the theory and programming interface of the previous sections in place, we now turn to physical examples. 
We demonstrate how the reduced system evolves, what the probability of a multi-round experimental record is, how operators at different times are correlated, and what changes when the intervention itself carries a persistent quantum memory. 
The following examples reproduce or adapt established open-system and quantum-information protocols; each is obtained by changing only the instruments contracted with a common \code{ProcessTensor}. 
We give a brief physical motivation and the core code that produces the figures; complete walkthroughs are in the \href{https://gauthameshwar.github.io/ProcessTensors.jl/stable/}{package documentation}.

\subsection{Reduced dynamics of a central spin}
\label{subsec:workflow-central-spin}

A first use of a process tensor is the familiar "recover the reduced dynamics of a system after its environment has been eliminated".  
We borrow, for this purpose, the fully polarised central-spin benchmark used by Cygorek \emph{et al.} to demonstrate ACE for a non-Gaussian spin environment~\cite{cygorekSimulationOpenQuantum2022}.  
A central spin-$1/2$, $\mathbf S$, interacts isotropically with $N$ noninteracting bath spins $\mathbf s_k$,
\begin{equation}
    H_S=H_E=0,
    \qquad
    H_{SE}
    =
    \sum_{k=1}^{N}
    \frac{J_k}{\hbar^2}\,
    \mathbf S\!\cdot\!\mathbf s_k,
    \qquad
    J_k=\frac{J}{N}.
    \label{eq:central-spin-hamiltonian}
\end{equation}
We use a timestep \(J\Delta t/\hbar=0.01\) and evolve to \(Jt_{\mathrm f}/\hbar=20\).
\begin{figure}[H]
    \centering
    \includegraphics[width=\linewidth]{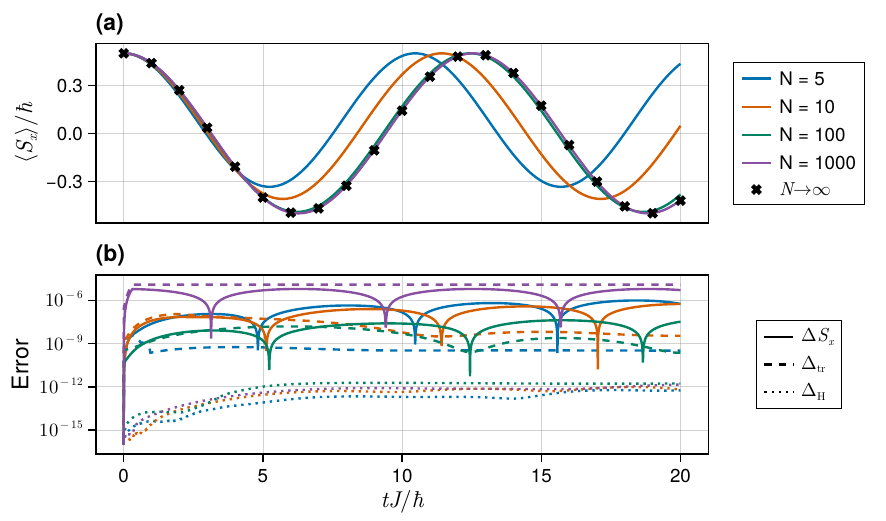}
    \caption{%
        \textbf{Upper panel: fully polarised central-spin dynamics.}
        Reduced dynamics of the system spin coupled to a finite number of bath spins.
        Finite baths of the model in Eq.~\eqref{eq:central-spin-hamiltonian} approach the analytical $N\rightarrow\infty$ precession in Eq.~\eqref{eq:central-spin-limit} as $N$ increases.
        \textbf{Lower panel: deviation from the exact finite-$N$ result.}
        The solid curves show the dimensionless spin error \(\Delta S_x=\lvert\langle S_x\rangle-\langle S_x\rangle_{\mathrm{exact}}\rvert/\hbar\).
        Dashed curves show $\Delta_{\mathrm{tr}}=\lvert\operatorname{Tr}\rho-1\rvert$, and dotted curves show $\Delta_{\mathrm H}=\lVert\rho-\rho^\dagger\rVert/\lVert\rho\rVert$.
    }
    \label{fig:workflow-central-spin}
\end{figure}
The system is initially polarised along $+x$, while every bath spin begins along $+z$. 
Keeping $\sum_kJ_k=J$ fixed prevents the interaction energy scale from growing with the number of modes. 
The system and bath spins have no free Hamiltonian that leads to a unitary evolution in their own subspace. 
Since neither subsystem has a free Hamiltonian, all non-trivial dynamics are generated by the system–bath interaction and depend on the initially polarised bath state. 
For finite \(N\), back-action from the central spin generates correlations among bath spins even though they do not interact directly. 
These mediated correlations produce finite-size deviations from the collective precession. 
However, in the limit $N\rightarrow\infty$, the bath experiences vanishing back-action and produces a static effective magnetic field, giving
\begin{equation}
    \frac{\langle S_x(t)\rangle}{\hbar}
    \longrightarrow
    \frac{1}{2}\cos\!\left(\frac{Jt}{2\hbar}\right).
    \label{eq:central-spin-limit}
\end{equation}
Each bath spin is supplied to \code{ACE()} as an independent \code{SpinMode}.
Once their joint influence has been compressed into a PT-MPO, the microscopic bath is no longer needed for the reduced calculation. 
\begin{juliacode}[
    caption={Independent bath spins assembled into an ACE process tensor.},
    label={lst:workflow-central-spin},
]
bath_sites = siteinds("S=1/2", N)
bath_sites_L = liouv_sites(bath_sites)

modes = SpinMode[]
for k in 1:N
    rho_k = to_dm(MPS([bath_sites[k]], ["Up"]))
    rho_k_L = to_liouville(rho_k; sites=[bath_sites_L[k]])
    coupling = OpSum()
    coupling += J / N, "Sx", 1, "Sx", 2
    coupling += J / N, "Sy", 1, "Sy", 2
    coupling += J / N, "Sz", 1, "Sz", 2
    push!(
        modes,
        spin_mode([bath_sites_L[k]], OpSum(), rho_k_L; coupling=coupling),
    )
end
bath = spin_bath(modes)

process_tensor = build_process_tensor(
    system; method=ACE(cutoff=1e-10),
    environment=bath, dt=0.01, nsteps=nsteps,
)

trajectory = evolve(process_tensor, rho_S0)
Sx_t = [real(tr(Sx * density_matrix(rho)))
        for rho in trajectory.states_hilbert]
\end{juliacode}
%

\subsection{Repeated Ramsey measurements with active reset}
\label{subsec:workflow-ramsey}

Reduced dynamics observes the system without intervening. 
A process tensor also predicts the joint statistics of an experiment in which measurements and controls are applied repeatedly. 
We illustrate this using Ramsey interferometry, introduced originally as a separated-oscillatory-field spectroscopy protocol~\cite{MolecularBeamResonance}, and now ubiquitous in qubit characterisation. 
This choice is also motivated by recent studies of temporally correlated circuit noise generated by multimode spin--boson environments~\cite{RandomizedBenchmarkingNonMarkovian,QuantumNonMarkovianNoise}. 
The qubit is coupled through $Z$ to a thermal bosonic environment described by the pure-dephasing spin--boson model,
\begin{equation}
    H_E=\sum_k\hbar\omega_k b_k^\dagger b_k,
    \qquad
    H_{SE}=\hbar Z\sum_k g_k(b_k+b_k^\dagger),
    \label{eq:ramsey-spin-boson}
\end{equation}
which is a standard model of structured dephasing noise~\cite{leggettDynamicsDissipativeTwostate1987}. 
We discretise the Ohmic spectral density into frequency bins of width \(\Delta\omega\), with
\begin{equation}
    J(\omega)=2\alpha\omega e^{-\omega/\omega_c},
    \qquad
    g_k=\sqrt{J(\omega_k)\Delta\omega}.
\end{equation}
For the Ramsey protocol, we use \(\alpha=0.20\) and \(\omega_{\max}/\omega_c=5\), with four bosonic modes and three Fock levels per mode.
We initialise the modes at \(k_{\mathrm B}T/(\hbar\omega_c)=0.625\) and construct the process tensor once with \code{ACE()} at \(\omega_c\Delta t=0.6\).

The experimental protocol performed on the qubit is as follows: the qubit is initially prepared in $\rho_{\mathrm r}=|+\rangle_x\langle+|$, evolves for a fixed Ramsey time, and is read out with the POVM
\begin{equation}
    E_x^{(\eta)}
    =\frac{1}{2}\bigl(\mathbb I+x\eta\sigma_x\bigr),
    \qquad
    x\in\{-1,+1\},
    \qquad
    0\leq\eta\leq1.
    \label{eq:ramsey-povm}
\end{equation}
Here, \(\eta\) is the effective measurement visibility (sharpness), quantifying how reliably the Ramsey readout distinguishes the two \(X\)-basis outcomes. 
A POVM element fixes the outcome probability but not the state supplied to the following round.  
We therefore combine the readout with an outcome-independent active reset and use the causal-break operation
\begin{equation}
    \mathcal A_x^{\mathrm{MR}}(\rho)
    =\operatorname{Tr}\!\left[E_x^{(\eta)}\rho\right]\rho_{\mathrm r},
    \qquad
    =|\rho_{\mathrm r}\rangle\!\rangle
    [\mathcal A_x^{\mathrm{MR}}]
      \langle\!\langle E_x^{(\eta)}|.
    \label{eq:ramsey-measure-reset}
\end{equation}
Each outcome map is CP and trace-non-increasing, while their sum is the CPTP replacement channel
\begin{equation}
    \sum_x\mathcal A_x^{\mathrm{MR}}(\rho)
    =\operatorname{Tr}(\rho)\rho_{\mathrm r}.
    \label{eq:ramsey-complete-instrument}
\end{equation}
Measure-and-reprepare causal breaks are central to the operational definition and experimental reconstruction of non-Markovian processes ~\cite{pollockNonMarkovianQuantumProcesses2018,whiteDemonstrationNonMarkovianProcess2020,NonMarkovianQuantumProcess}. 
A causal break introduced in the system will ensure that no information from the qubit's previous states before this break affects its future dynamics through the qubit itself. 
If any correlation is observed in the following dynamics, it should come from the process tensor of the environment. 

\code{ProcessTensors.jl} does not yet provide a dedicated POVM container in v0.3.0. 
Each outcome map in Eq.~\eqref{eq:ramsey-measure-reset} is instead assembled from two single-leg instruments: an output-leg \code{observable_measurement} of \(E_x^{(\eta)}\) and an input-leg \code{state_preparation} of \(\rho_{\mathrm r}\). 
The package overloads \code{*} for this purpose. 
Provided the two instruments have opposite prime levels---one with \(\operatorname{plev}=0\) and one with \(\operatorname{plev}=1\)---their product is a \code{ProductInstrument}, a two-leg object inserted at a single evolve slot of an \code{InstrumentSeq}. 
If we perform this POVM measurement and reset three times, we obtain the joint probability \(p(x_1,x_2,x_3)\) of the record \(\lvert x_1\rangle_x\), \(\lvert x_2\rangle_x\), \(\lvert x_3\rangle_x\).
\begin{juliacode}[
    caption={POVM-and-reset \texttt{ProductInstrument}s for three Ramsey readouts.},
    label={lst:workflow-ramsey},
]
eta = 0.90
rho_r = to_dm(MPS(system_sites, ["+"]))

effects = Dict(x => (OpSum() + (0.5, "Id", 1) + (0.5 * x * eta, "X", 1)) for x in (-1, 1))
instruments = Dict(
    x => observable_measurement(effects[x]) * state_preparation(rho_r)
    for x in (-1, 1)
)

for record in Iterators.product((-1, 1), (-1, 1), (-1, 1))
    seq = default_schedule(process_tensor)
    seq += state_preparation(rho_r), 1
    for (k, x) in zip(readout_steps, record)
        seq += instruments[x], k
    end
    seq += trace_out(), process_tensor.nsteps
    probabilities[record] = real(evaluate_process(process_tensor, seq))
end
\end{juliacode}

\begin{figure}[H]
    \centering
    \includegraphics[width=\linewidth]{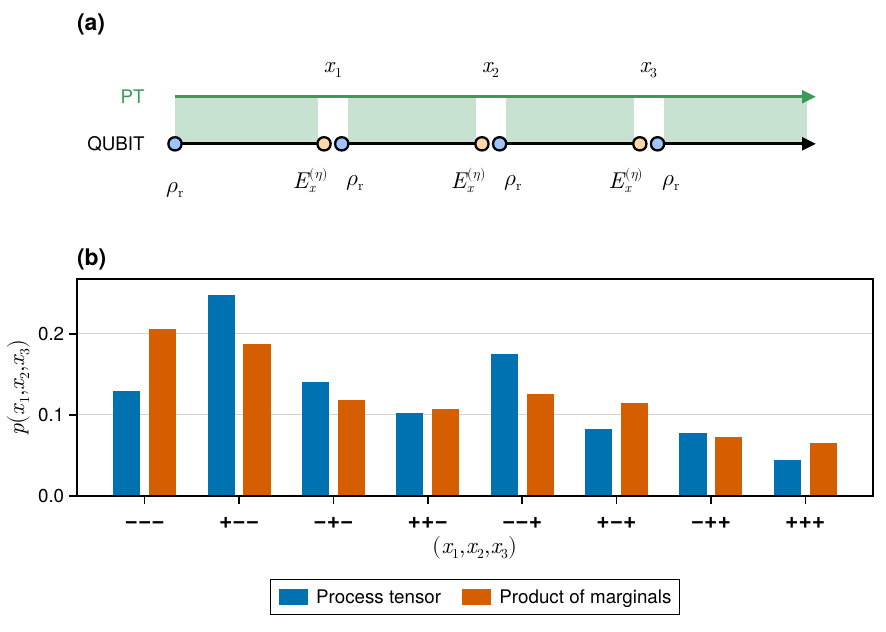}
    \caption{%
        \textbf{(a)~Timeline of the Ramsey readout protocol.}
        Three repeated readouts of the thermally dephasing qubit in Eq.~\eqref{eq:ramsey-spin-boson}, each followed by the same active reset, Eq.~\eqref{eq:ramsey-measure-reset}.
        The readouts at \(\omega_c t=2.4,4.8,7.2\) follow equal exposure intervals.
        The green fill between the PT and QUBIT lines depicts constant interaction between them.
        \textbf{(b)~Outcome-record probabilities $p(x_1,x_2,x_3)$.}
        For some three-shot records, the process tensor probabilities do not coincide with the products of the single-round marginals, indicating correlations between successive readouts.
    }
    \label{fig:workflow-ramsey}
\end{figure}

When the process tensor is evaluated for each of the above records, the returned scalar is the joint probability 
\begin{equation}
    p(x_1, x_2, x_3)
    =
    \operatorname{Tr}\!\left[
        \mathcal T
        \bigl[
        \mathcal A_{x_3}^{\mathrm{MR}},
        \mathcal A_{x_2}^{\mathrm{MR}},
        \mathcal A_{x_1}^{\mathrm{MR}},
        \mathcal P_{\rho_{\mathrm r}}
        \bigr]
    \right].
    \label{eq:ramsey-record-probability}
\end{equation}
The eight probabilities in Fig.~\ref{fig:workflow-ramsey} are non-negative and sum to unity, as required by Eq.~\eqref{eq:ramsey-complete-instrument}.
For a memoryless process, the active reset makes the three identically timed rounds independent, so that the joint distribution factorises as \(p(x_1,x_2,x_3)=\prod_jp(x_j)\).
Deviations from the product of the measured single-round marginals therefore reveal information retained by the environment across causal breaks.
Thus, this is an operational signature of non-Markovianity. 
%

\subsection{Multi-time correlations in a spin environment}
\label{subsec:workflow-correlations}

Correlation functions at multiple times govern response theory, noise spectroscopy, and multidimensional spectroscopy. 
In a non-Markovian problem, they cannot, in general, be reconstructed from the reduced trajectory alone because the first operator insertion changes the subsequent joint system--environment evolution. 
PT-MPO calculations of such correlations have been developed for strongly coupled spin chains and structured baths~\cite{TensorNetworkSimulation}, and have since been used in process tensor approaches to nonlinear spectroscopy ~\cite{dewitProcessTensorApproaches2025}. 
We take a minimal two-spin analogue so that every result can also easily be checked against direct joint evolution,
\begin{equation}
    H_S=\Omega S_x,
    \qquad
    H_E=\Omega s_x,
    \qquad
    H_{SE}=\frac{\Omega}{\hbar}S_z\otimes s_z,
    \label{eq:correlation-spin-model}
\end{equation}
where \(\Omega\) is the common precession frequency of the system spin \(\mathbf S\) and the bath spin \(\mathbf s\).
The system starts in $|\!\downarrow\rangle$ and the environment in $|\!\uparrow\rangle$.

For $t_2\geq t_1$, the ordered correlation is
\begin{equation}
    C_{AB}(t_2,t_1)
    =
    \operatorname{Tr}_{SE}\!\left[
        (A\otimes\mathbb I_E)U_{2:1}(B\otimes\mathbb I_E)
        U_{1:0}\rho_{SE}(0)U_{1:0}^{\dagger}U_{2:1}^{\dagger}
    \right].
    \label{eq:exact-two-time-correlation}
\end{equation}
\begin{figure}[H]
    \centering
    \includegraphics[width=\linewidth]{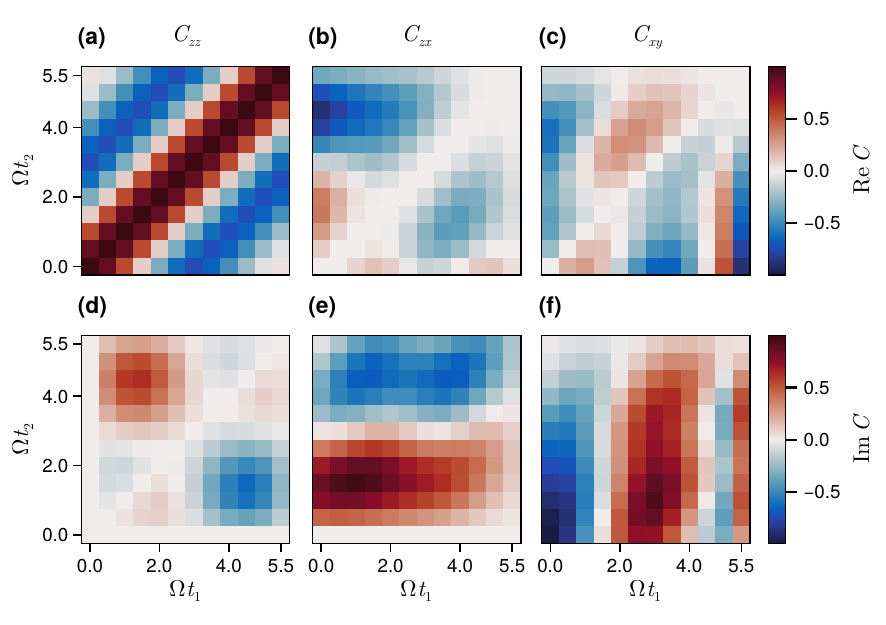}
    \caption{%
        \textbf{Two-time spin correlations from a reused process tensor.}
        The time grid has spacing \(\Omega\Delta t=0.5\) and ends at \(\Omega t_{\mathrm f}=5.5\).
        The upper panels show the real parts of $C_{zz}$, $C_{zx}$, and $C_{xy}$ for the two-spin model in Eq.~\eqref{eq:correlation-spin-model}; the lower panels show the corresponding imaginary parts.
        The autocorrelation has a unit real diagonal and the conjugate symmetry of Eq.~\eqref{eq:czz-structure}; the cross-correlation diagonals follow Eq.~\eqref{eq:cross-correlation-diagonal}.
        Every pixel is obtained by changing only the two operator-insertion times of the same stored process tensor.
    }
    \label{fig:workflow-correlations}
\end{figure}
Thus $B$ is inserted from the left at $t_1$, the resulting operator is propagated to $t_2$, and $A$ closes the final leg. 
The order is reversed when $t_1>t_2$, while coincident insertions are combined on the same temporal leg. 
These cases are encoded by \code{two_time_correlation_seq}, so a complete grid reuses one process tensor:
\begin{juliacode}[
    caption={Two-time correlation grid from one stored process tensor.},
    label={lst:workflow-correlations-grid},
]
Czz = [
    evaluate_process(
        process_tensor,
        two_time_correlation_seq(
            process_tensor, (sigma_z, n2), (sigma_z, n1);
            rho0=rho_S0,
        ),
    )
    for n1 in time_indices, n2 in time_indices
]
\end{juliacode}

For \(t_2>t_1\), the helper translates Eq.~\eqref{eq:exact-two-time-correlation} into instruments: \(\rho_S(0)\) is prepared at the first input, \(B\) is inserted as a left action at \(t_1\), \(A\) is inserted as a left action at \(t_2\), and a terminal \code{trace_out} realises the partial trace. 
The arguments of \code{two_time_correlation_seq} are snapshot indices in \code{1:(pt.nsteps+1)}.
Snapshot 1 is the initial state, so a correlator that includes \(t_0\) starts at index 1, and \(C_{zz}(t_3,t_1)\) uses snapshots 4 and 2.
On a five-step process with \((n_2,n_1)=(4,2)\), the resulting schedule is
\begin{julialistingpair}[
    caption={Instrument sequence for \(C_{zz}(t_3,t_1)\) on a five-step process.},
    label={lst:workflow-correlations-seq},
]
    \begin{juliacode}[paired]
seq = two_time_correlation_seq(
    process_tensor, (sigma_z, 4), (sigma_z, 2);
    rho0=rho_S0,
)
println(seq)
    \end{juliacode}
    \begin{juliaoutput}[paired]
InstrumentSeq(default=IdentityOperation, nsteps=5, 5 explicit entries)
  (1, :between) => LeftRightOperator{MPO{Hilbert, Nothing}, MPO{Hilbert, Nothing}}
  (1, :input) => StatePreparation{MPO{Hilbert, Nothing}}
  (3, :between) => LeftRightOperator{MPO{Hilbert, Nothing}, MPO{Hilbert, Nothing}}
  (4, :between) => IdentityOperation
  (5, :output) => TraceOut
    \end{juliaoutput}
\end{julialistingpair}
The entry \((1,\texttt{:input})\) prepares \(\rho_S(0)\).
The left action at \((1,\texttt{:between})\) is \(B=\sigma_z\) at \(t_1\), and the left action at \((3,\texttt{:between})\) is \(A=\sigma_z\) at \(t_3\).
The schedule also records an identity at \((4,\texttt{:between})\) before the terminal trace at \((5,\texttt{:output})\).
If \(t_1>t_2\), the early insertion becomes a right action; if \(t_1=t_2\), the two operators are multiplied on the same temporal leg.

Several expectations follow without solving the dynamics.  
Hermiticity and $\sigma_z^2=\mathbb I$ give
\begin{equation}
    C_{zz}(t,t)=1,
    \qquad
    C_{zz}(t_2,t_1)^*=C_{zz}(t_1,t_2),
    \label{eq:czz-structure}
\end{equation}
so the real and imaginary parts are respectively symmetric and antisymmetric under $t_1\leftrightarrow t_2$.  
The equal-time cross-correlations instead follow from
\begin{equation}
    \sigma_z\sigma_x=i\sigma_y,
    \qquad
    \sigma_x\sigma_y=i\sigma_z.
    \label{eq:cross-correlation-diagonal}
\end{equation}
Consequently, the real parts of the corresponding equal-time correlations vanish. 
The numerical grids in Fig.~\ref{fig:workflow-correlations} reproduce these correlation properties faithfully.

\subsection{Memory-assisted control with a quantum tester}
\label{subsec:workflow-tester}

The previous experiments repeatedly removed the system's local memory. 
We finally consider the opposite setting, in which the intervention deliberately retains a quantum memory. 
Quantum testers and combs were introduced to describe the most general probing strategies for channels used over several times, including protocols in which an ancilla persists between uses~\cite{chiribellaMemoryEffectsQuantum2008, TheoreticalFrameworkQuantum}. 
Such memory-assisted strategies are particularly natural for correlated circuit noise, whose implications for randomized benchmarking have been analysed in Refs.~\cite{RandomizedBenchmarkingNonMarkovian,QuantumNonMarkovianNoise}.

We return to the thermal spin--boson model of Eq.~\eqref{eq:ramsey-spin-boson} in Sec.~\ref{subsec:workflow-ramsey} and attach an isolated ancillary qubit \(A\) to the noisy processor qubit \(S\).
Here we use \(\alpha=0.008\) and 24 bosonic modes with three Fock levels per mode at \(k_{\mathrm B}T/(\hbar\omega_c)=0.625\).
We evolve the system with \(\omega_c\Delta t=0.8\) until \(\omega_c t_{\mathrm f}=20\).
At \(\omega_c t=4\), a SWAP stores the logical state in \(A\), where it is isolated from the bath.
We apply \(Z_A\) at \(\omega_c t=8\) and retrieve the state with a second SWAP at \(\omega_c t=12\).
The persistent ancillary wire turns this sequence into a temporally correlated tester. 
\begin{figure}[H]
    \centering
    \includegraphics[width=\linewidth]{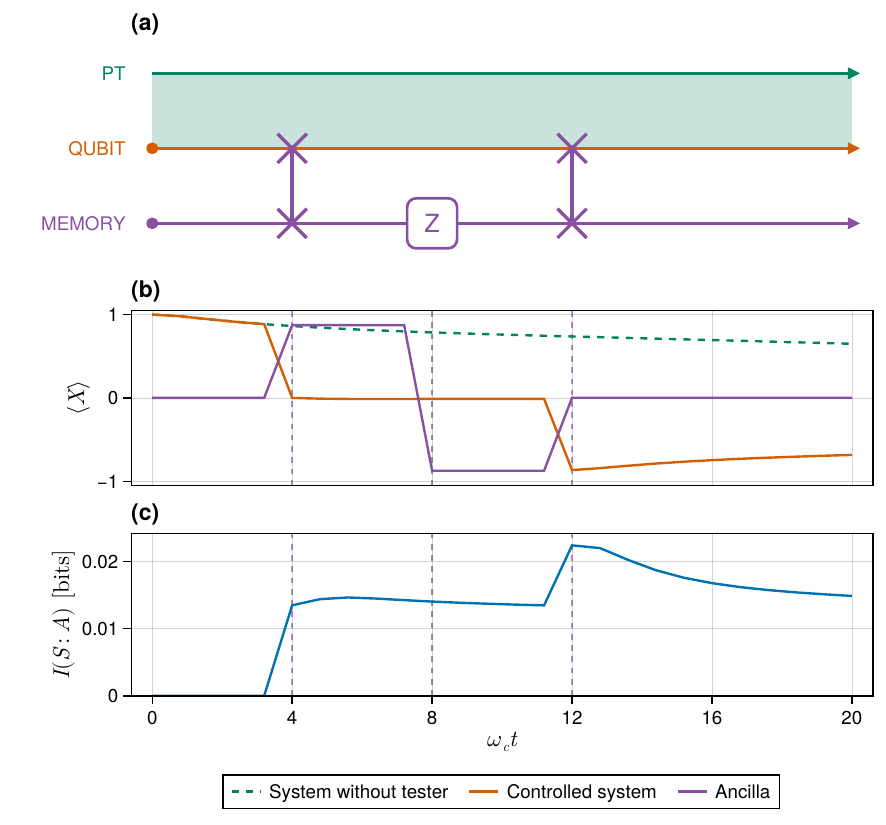}
    \caption{%
        \textbf{(a)~Schematic of the SWAP--phase--SWAP protocol.}
        The process tensor acts on the processor qubit, which exchanges states with the ancilla at \(\omega_c t=4\) and \(12\).
        A \(Z\) gate acts on the ancilla at \(\omega_c t=8\), and the evolution continues until \(\omega_c t_{\mathrm f}=20\).
        \textbf{(b)~Transverse magnetisation.}
        The first SWAP transfers $\langle X\rangle$ from the noisy processor $S$ to the isolated ancilla $A$; the $Z$ gate reverses its sign, and the second SWAP returns it; without a tester, $S$ continues to dephase.
        \textbf{(c)~System--ancilla mutual information.}
        The first SWAP parks the logical state in $A$ while the environment retains the processor history; later evolution and the retrieval SWAP convert part of that history into $I(S{:}A)\approx 0.02$ bits.
        The small magnitude reflects the weak-coupling parameters used here.
    }
    \label{fig:workflow-tester}
\end{figure}
\begin{juliacode}[
    caption={SWAP--phase--SWAP tester sequence for memory-assisted control.},
    label={lst:workflow-tester},
]
memory = tester_memory(ancilla_sites, rho_A0)

U_SA = op("SWAP", only(system_sites), only(ancilla_sites))
U_A = op("Z", only(ancilla_sites))
joint_U_SA = joint_unitary(U_SA, system_sites, ancilla_sites)
local_U_A = tester_unitary(U_A, ancilla_sites)

controls = TesterSeq(nsteps=process_tensor.nsteps)
controls += joint_U_SA, store_step
controls += local_U_A, phase_step
controls += joint_U_SA, retrieve_step

trajectory = evolve(
    process_tensor, rho_S0;
    tester_memory=memory, tester_seq=controls, return_joint=true,
)
\end{juliacode}

The output of evolving a PT-MPO with a tester contains the reduced states $\rho_S(t)$ and $\rho_A(t)$ by default. 
The joint trajectory $\rho_{SA}(t)$ is obtained by setting \code{return_joint=true}. 
We quantify the total correlations of that joint state by the quantum mutual information
\begin{equation}
    I(S{:}A)
    =S(\rho_S)+S(\rho_A)-S(\rho_{SA}),
    \qquad
    S(\rho)=-\operatorname{Tr}\!\left(\rho\log_2\rho\right).
    \label{eq:tester-mutual-information}
\end{equation}
The panels of Fig.~\ref{fig:workflow-tester} follow this protocol. 
With no tester, the processor dephases under the thermal bath. 
The first SWAP parks the logical state in the isolated ancilla, while the environment retains correlations with the history of the processor. 
Subsequent evolution and the final SWAP convert part of that environmental history into system--ancilla correlations, so the observed $I(S{:}A)$ is a signature of the process tensor rather than of the joint gates alone. 
Its peak value of about $0.02$ bits is small because the spin--boson coupling used here is weak. 
The two memories remain distinct: environmental memory is compressed into the PT-MPO, whereas the experimenter's controllable memory is carried by the tester ancilla.

Taken together, these workflows move from an unobserved reduced trajectory to outcome-resolved causal breaks, operator insertions at two times, and finally a coherent intervention with its own memory.  
Their common implementation is the central design choice of \code{ProcessTensors.jl}: the expensive environment is encoded once, while the experiment is changed by replacing the instruments attached to its temporal legs.


\section{Benchmarks of the ACE algorithm}
\label{sec:ace-benchmarks}

The preceding sections established the theory and representation of a process tensor, and showed how the same \code{ProcessTensor} can be interrogated with different instruments and testers.
We now map the practical performance of its ACE constructor: how time-discretisation errors scale, how the timestep and cutoff affect PT-MPO compressibility, and how the implementation performs against the original C++ ACE toolkit.

All data are generated by scripts in the \code{benchmark/} directory in the main repository.
Unless stated otherwise, both the system and mode-combination steps use second-order Trotterisation.
We use \code{Paanini}, an AMD Ryzen Threadripper 7980X workstation with 64 physical cores, 128 hardware threads, 256~GiB RAM, running Ubuntu 22.04.5 to execute all of our benchmarks in this section.

\subsection{Correctness and discretisation errors}
\label{subsec:ace-correctness}

Our validation model is a single spin coupled to four independent bath spins,
\begin{equation}
    H=\Omega S_x^{(S)}+\sum_{m=1}^{4}
    \left[\omega_m S_x^{(B_m)}
    +\frac{g_m}{\hbar}S_z^{(B_m)}S_z^{(S)}\right],
    \label{eq:ace-validation-hamiltonian}
\end{equation}
where \(\Omega\) is the system precession frequency and \(S_\alpha=\hbar\sigma_\alpha/2\).
We initialise all spins in \(\lvert\uparrow\rangle\) and set the bath frequencies and couplings to
\begin{equation*}
    \frac{\omega_m}{\Omega}=0.5+0.1m,
    \qquad
    \frac{g_m}{\Omega}=0.2+0.3m.
\end{equation*}
The joint Hilbert space has dimension \(2^5=32\), so we can obtain the reference trajectory by direct diagonalisation without discretising time.

\begin{figure*}[h]
    \centering
    \includegraphics[width=0.98\textwidth]{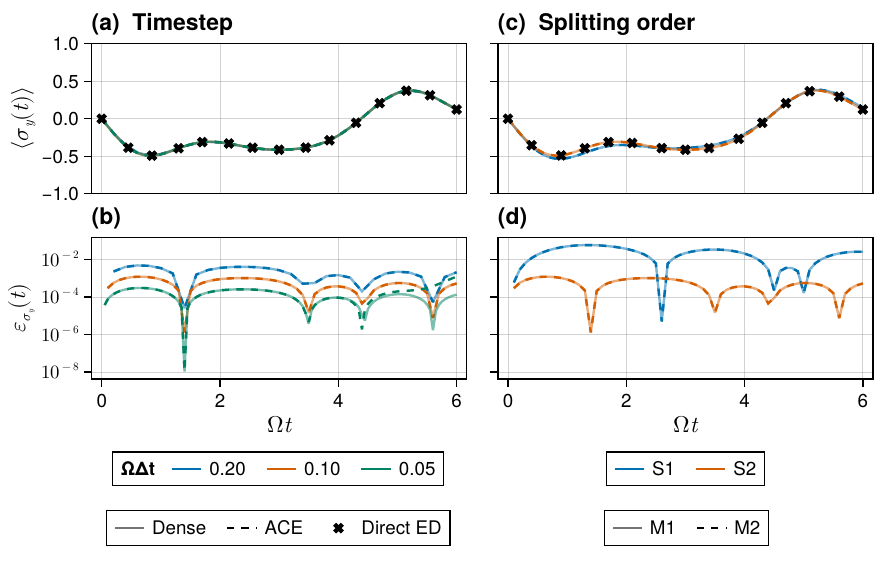}
    \caption{\textbf{Correctness and propagation errors for the four-mode spin bath.}
    Panel (a) shows the system-spin observable $\langle\sigma_y(t)\rangle$ from direct ED, uncompressed \code{Dense()}, and \code{ACE()} for \(\Omega\Delta t=0.20,0.10,0.05\); panel (b) shows their absolute errors relative to ED.
    Panels (c,d) compare first- and second-order system and mode-combination splittings at fixed \(\Omega\Delta t=0.10\).
    All trajectories end at \(\Omega t_{\mathrm f}=6\).}
    \label{fig:ace-correctness}
\end{figure*}

Figure~\ref{fig:ace-correctness} compares direct system--environment evolution with uncompressed \code{Dense()} and compressed \code{ACE()} process tensors for \(\Omega\Delta t=0.20,0.10,0.05\).
The plotted observable is the transverse system-spin polarisation $\langle\sigma_y(t)\rangle$, evaluated from the reduced state as $\operatorname{Tr}[\sigma_y\rho_S(t)]$.
The compressed tensors are constructed with \code{ACE(cutoff=1e-12, compression=:canonzip)}.
We define
\begin{equation}
    \varepsilon_{\sigma_y}(t)=
    \left|\langle\sigma_y(t)\rangle_{\rm method}
    -\langle\sigma_y(t)\rangle_{\rm ED}\right|.
    \label{eq:ace-observable-error}
\end{equation}
In panel (a), the \code{Dense()} and \code{ACE()} trajectories lie on top of one another and closely follow the discretisation-free ED result.
Panel (b) resolves the remaining timestep error: the error curves shift systematically downward as \(\Omega\Delta t\) is reduced from $0.20$ to $0.10$ and then to $0.05$.
The near coincidence of the \code{Dense()} and \code{ACE()} errors at each timestep shows that compression at the stated cutoff adds no visible error on this scale; the observed convergence towards ED is instead controlled by the time discretisation and propagation splitting.

At fixed \(\Omega\Delta t=0.10\), panels (c) and (d) separate the two Trotter choices made during an ACE construction.
The labels S1 and S2 refer to the system--environment splitting in Eq.~\eqref{eq:system-bath-splitting}: S1 applies the environmental and free-system maps in an asymmetric first-order sequence, whereas S2 places half of the free-system evolution on either side of the environmental map to give the symmetric second-order sequence.
The labels M1 and M2 make the analogous distinction when the independently propagated mode influences of Eq.~\eqref{eq:ace-independent-mode-decomposition} are combined: M1 joins them in a first-order ordered product, while M2 uses a symmetric second-order composition before the SVD compression in Eq.~\eqref{eq:ace-appendix-svd}.
For this particular four-spin bath, the mode generators commute, so changing M1 to M2 leaves the result unchanged; the visible improvement comes from replacing S1 by S2.

In general, the error in an observable will stem from four sources:
\begin{equation}
    \varepsilon_{\rm obs}\lesssim
    \varepsilon_{\Delta t}
    +\varepsilon_{\rm sys}
    +\varepsilon_{\rm mode}
    +\varepsilon_{\rm SVD}.
\end{equation}
Here \(\varepsilon_{\Delta t}\) denotes the finite-timestep propagation error and \(\varepsilon_{\rm SVD}\) the SVD truncation error.
The terms \(\varepsilon_{\rm sys}\) and \(\varepsilon_{\rm mode}\) arise from the system--environment and intermode Trotter splittings, respectively.
For the commuting mode generators used here, \(\varepsilon_{\rm mode}=0\); the observed deviation from ED is therefore set by the remaining contributions, dominated in this converged calculation by the timestep.

\subsection{Temporal bond dimensions and compressibility}
\label{subsec:ace-bond-dimensions}

For the temporal-bond study, we use the central-spin Hamiltonian of Eq.~\eqref{eq:central-spin-hamiltonian} in Sec.~\ref{subsec:workflow-central-spin}, but with an unpolarised bath.
The system starts along \(+x\), and we sample the pure bath-spin states independently and uniformly on the Bloch sphere.
A single archived \code{Random.Xoshiro(20260905)} realisation defines the bath orientations for every run.
The sweep uses \(N=50\), \(Jt_{\mathrm f}/\hbar=21\), \(J\Delta t/\hbar\in\{1.5,0.5,0.2,0.1,0.05\}\), and \(\epsilon_{\rm SVD}\in\{10^{-6},10^{-8},10^{-10},10^{-12}\}\).

Each internal bond \(\chi_k\) of a PT-MPO crosses the temporal cut at \(t_k=k\Delta t\).
Its dimension \(D_k=\dim(\chi_k)\) counts the effective memory states needed to transmit the influence of the history before that cut to interventions made afterwards.
Inspecting \(D_k\) along the time direction therefore shows where the environmental history is easiest or hardest to compress, rather than reducing the whole process to a single cost estimate.

\begin{figure}[h]
    \centering
    \includegraphics[width=0.98\columnwidth]{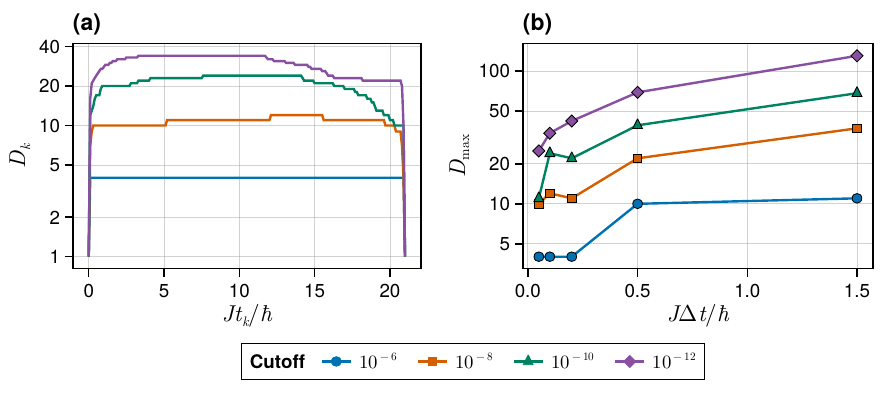}
    \caption{\textbf{Temporal compressibility of the unpolarised central-spin process tensor.}
    (a) Internal bond dimensions along the temporal MPO for several relative cutoffs at \(J\Delta t/\hbar=0.10\).
    (b) Maximum internal bond dimension versus timestep and cutoff.
    Open symbols indicate runs limited by \code{maxdim}; the bath realisation is fixed across all points.}
    \label{fig:ace-bonds}
\end{figure}

Figure~\ref{fig:ace-bonds} applies this diagnostic to the central-spin model of Eq.~\eqref{eq:central-spin-hamiltonian} with the unpolarised bath.
Panel (a) follows \(D_k\) across all internal time legs.
Tightening the relative SVD cutoff retains weaker singular directions at every cut, so the temporal memory spaces become larger and the bond profile rises.
This is the expected accuracy--cost trade-off: a tighter cutoff preserves more channels through which past system--bath correlations can affect the future.

Panel (b) condenses each profile to
\begin{equation}
    D_{\max}=\max_{1\leq k\leq n_{\rm steps}-1}D_k ,
    \label{eq:ace-dmax}
\end{equation}
excluding the trivial boundary bonds, and compares this maximum across timesteps and cutoffs.
At a fixed cutoff, the observed \(D_{\max}\) increases with \(\Delta t\).
Over a longer interval, the system and bath undergo more non-trivial joint dynamics before the next temporal leg is exposed; the resulting one-step influence can explore a larger bath operator subspace and therefore requires more effective memory states to represent.
For smaller \(\Delta t\), each individual step is closer to the identity and typically occupies a simpler subspace, although more PT-MPO cores are needed to reach the same final time.

\subsection{Compression schedules and accuracy--cost trade-offs}
\label{subsec:ace-compressors}

The stage at which we truncate the temporal bonds during an ACE construction can affect both its accuracy and computational cost.
The relative merits of canonicalising before truncation and truncating during the forward zip-up sweep were discussed in Referee Report~1 and the accompanying author response to the SciPost submission of the original ACE toolkit~\cite{SciPostReport9135}.
\code{ProcessTensors.jl} provides both compression schedules.
The first, \code{:zipup_cpp}, follows the C++ ACE join order, truncating during the forward join and sweeping the resulting chain backward.
The second, \code{:canonzip}, forms the complete mode join, canonicalises towards the final time, and performs a relative SVD truncation sweep from right to left.
For each comparison, we keep the cutoff and \code{maxdim} fixed and vary only the compression schedule.

\begin{figure*}[!htbp]
    \centering
    \includegraphics[width=0.98\textwidth]{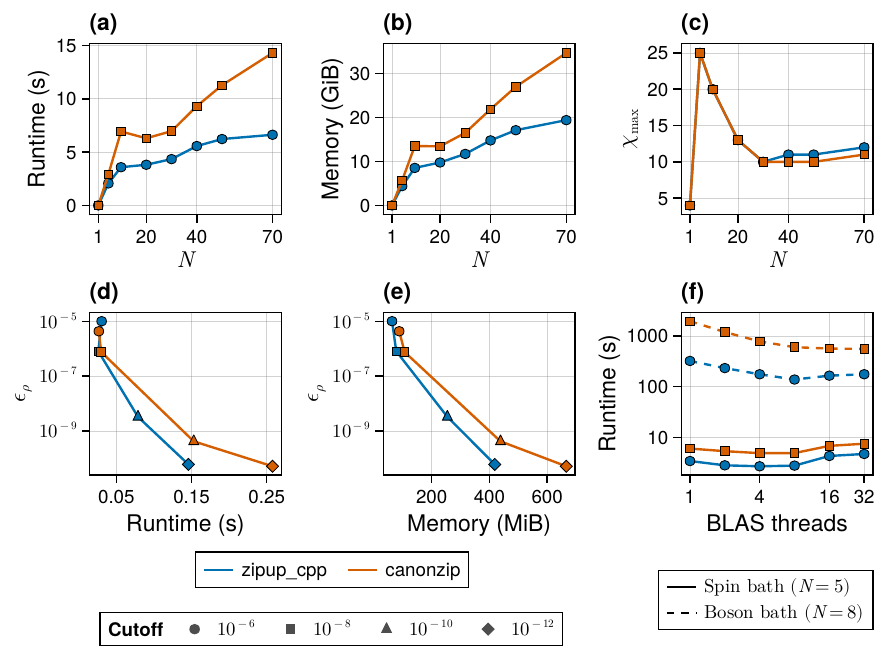}
    \caption[Comparison of the two ACE compression schedules.]{
    \textbf{Comparison of the two ACE compression schedules.}
    (a)--(c) Median construction time, allocated memory, and maximum temporal bond dimension as a function of the number of bath spins, benchmarked over seven samples.
    (d)--(e) Maximum trajectory error versus construction time and allocated memory for different SVD cutoffs.
    (f) Construction time as a function of the number of BLAS threads for a five-spin bath and an eight-mode bosonic bath.}
    \label{fig:ace-compressors}
\end{figure*}

For the scaling benchmark in Fig.~\ref{fig:ace-compressors}(a)--(c), we use the unpolarised central-spin model of Sec.~\ref{subsec:ace-bond-dimensions}, with $J\Delta t/\hbar=0.05$ and $Jt_{\mathrm f}/\hbar=4$.
As the bath grows, \code{:zipup_cpp} generally requires less time and memory than \code{:canonzip}, despite both producing PT-MPOs of comparable bond dimensions.
To assess the accuracy of the two schedules, we consider a bath of eight spins with different precession frequencies, coupling strengths, and coupling axes.\footnote{
The Hamiltonian is
$H=\Omega(0.45S_x+0.20S_z)
+\sum_{k=1}^{8}[\omega_k s_k^x+(g_k/\hbar)S_{\alpha_k}s_k^{\alpha_k}]$,
where $\alpha_k\in\{x,y,z\}$ and $\Omega$ sets the frequency scale.
The system is initially polarised along $+x$ and evolved over eight timesteps of $\Omega\Delta t=0.1$.
The individual bath parameters and initial states are specified in \code{ace_compression_common.jl}.}
We quantify the maximum deviation of the reduced-state trajectory from a reference obtained using \code{:canonzip} with a cutoff of $10^{-13}$,
\begin{equation}
    \varepsilon_\rho
    = \max_k \left\|
        \rho(t_k)-\rho_{\mathrm{ref}}(t_k)
      \right\|_{\mathrm F},
    \label{eq:ace-compression-error}
\end{equation}
where $\|\cdot\|_{\mathrm F}$ denotes the Frobenius norm.
Panels (d) and (e) show that, at each matched cutoff, \code{:canonzip} produces a smaller trajectory error at the expense of additional runtime and memory.

Panel (f) examines how the computational workload affects the benefits of multithreading the SVDs during compression.
We consider two instances of PT-MPO construction with substantially different SVD matrix sizes.
The first uses five fully polarised bath spins of Eq.~\eqref{eq:central-spin-hamiltonian}, with $J\Delta t/\hbar=0.1$, $200$ timesteps, cutoff $10^{-10}$, and $\chi_{\max}=28$.
The second uses eight modes of the Lorentzian bosonic bath of Eq.~\eqref{eq:ace-lorentzian}, each retaining five Fock levels, with $\Omega\Delta t=0.1$, $60$ timesteps, cutoff $10^{-8}$, and $\chi_{\max}\simeq50$.
ITensors uses LAPACK's divide-and-conquer \code{gesdd} routine for these decompositions.
The larger local Hilbert spaces and temporal bond dimensions in the second example lead to larger SVD matrices, for which increasing the number of BLAS threads substantially reduces the construction time.
In the first example, the smaller SVDs provide little computational work to offset the overhead of parallelisation.

For practical calculations, a tighter cutoff with \code{:zipup_cpp} can recover accuracy lost during the forward truncation.
The choice of compression schedule and cutoff therefore depends on the desired accuracy and the available computational resources.

\subsection{Benchmark against the original C++ ACE toolkit}
\label{subsec:ace-cpp-comparison}

We finally compare \code{ProcessTensors.jl} with the original C++ ACE toolkit of Cygorek and Gauger~\cite{cygorekACEGeneralpurposeNonMarkovian2024}, following the same sequential ACE algorithm and contraction procedure with \code{:zipup_cpp} matching its compression schedule.\footnote{\url{https://github.com/mcygorek/ACE}}
C++ ACE was compiled with \code{g++}~13.3.0 and \code{-O3}, using Eigen~3.4.0 with OpenBLAS~0.3.30 and LAPACKE support, so its \code{JacobiSVD} interface calls LAPACK's \code{gesvd}.
Julia~1.12.7 uses OpenBLAS~0.3.29 with ITensors' LAPACK divide-and-conquer SVD, \code{gesdd}.
Both implementations use one application thread and one BLAS/OpenMP thread, with independent cases pinned to separate CPUs.
Julia timings cover the warmed builder call; C++ timings cover the executable with propagation disabled, including setup and PT-file output.
Full software versions, compiler flags, and run parameters are recorded with the benchmark scripts in the \code{benchmark/} directory of the main repository.

The central-spin comparison covers fully polarised, partially polarised, and unpolarised baths.
All three cases use \(J=1\,\mathrm{meV}\), \(\Delta t=0.1\,\mathrm{ps}\), and \(t_{\mathrm f}=20\,\mathrm{ps}\).
In Julia, we divide the Hamiltonian coefficients in \(\mathrm{meV}\) by \(\hbar=0.658\,\mathrm{meV\,ps}\) to obtain the coefficients of \(H/\hbar\) in \(\mathrm{ps}^{-1}\).

For the spin--boson benchmark, we consider a two-level system
with $H_S=\hbar\Omega\sigma_x/2$ coupled to a bath of
harmonic oscillators,
\begin{equation}
    H_E=\sum_k\hbar\omega_k b_k^\dagger b_k,
    \qquad
    H_{SE}=\hbar P_\uparrow\sum_k
    \left[g_k(b_k+b_k^\dagger)
    +\frac{g_k^2}{\omega_k}\right],
    \label{eq:ace-spin-boson-hamiltonian}
\end{equation}
where $P_\uparrow=\lvert\uparrow\rangle\langle\uparrow\rvert$ and the last term compensates for the energy shift induced by the coupling.
The coupling frequencies $g_k=\sqrt{J(\omega_k)\Delta\omega}$ are obtained by discretising the Lorentzian spectral density.
\begin{equation}
    J(\omega)=\frac{C}{\pi}\frac{\gamma}{(\omega-\omega_c)^2+\gamma^2},
    \qquad \omega_c=\Omega,\quad\gamma=0.1\Omega .
    \label{eq:ace-lorentzian}
\end{equation}
We discretise the frequency interval $[0,7.5\Omega]$ into $N$ modes, retaining $M=5$ Fock levels per mode.
We use $C/\Omega^2=0.2$, $\Omega t_{\mathrm f}=8$, $\Omega\Delta t=0.1$, and temperatures $k_{\mathrm B}T/(\hbar\Omega)\in\{0,0.5,1,3\}$.
Both implementations use the same timestep, final time, bath discretisation, relative cutoff, second-order propagation choice, and bath realisation.
For the partially polarised and unpolarised central-spin cases, the bath-spin orientations generated by C++ are read back and supplied directly to our Julia constructors.
\begin{figure*}[!htbp]
    \centering
    \includegraphics[width=0.98\textwidth]{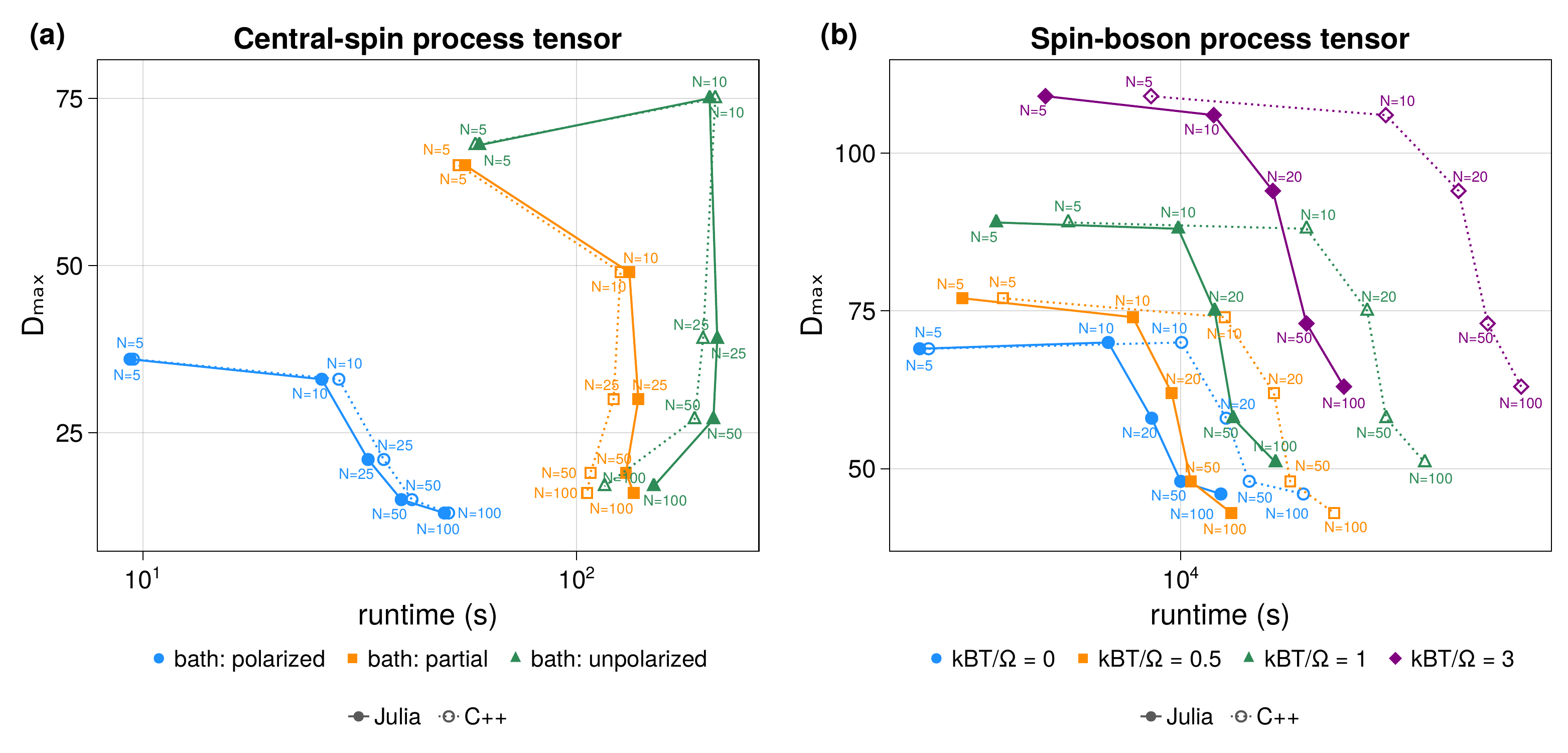}
    \caption{\textbf{Runtime and maximum PT-MPO bond dimension comparison between \code{ProcessTensors.jl} and the C++ ACE toolkit.} (a) central-spin baths at three polarisations and (b) Lorentzian spin--boson baths at four temperatures.
    Filled symbols denote Julia and open symbols denote C++; labels indicate the number \(N\) of bath modes.}
    \label{fig:ace-cpp}
\end{figure*}

Figure~\ref{fig:ace-cpp} compares construction time and \(D_{\max}\) as the number of bath modes is increased for three central-spin polarisations (Figure~\ref{fig:ace-cpp}(a)) and four spin--boson temperatures (Figure~\ref{fig:ace-cpp}(b)).
Across both model families, matched Julia and C++ points have the same \(D_{\max}\), showing that the two implementations retain the same maximum bond dimension under the matched cutoff and propagation settings.
The central-spin runtimes agree closely, with C++ slightly faster for the larger partially polarised and unpolarised baths.
For the spin--boson model, Julia is faster, particularly for cases involving larger intermediate tensors.
The much closer agreement after enabling LAPACKE in C++ suggests that the numerical SVD backend accounted for much of the earlier runtime difference.
The remaining difference is plausibly associated with the use of \code{gesvd} in C++ and \code{gesdd} in Julia; a comparison using the same driver would help isolate this contribution.
These results therefore reflect the performance of the two implementations with their respective OpenBLAS configurations, rather than an algorithmic speedup over sequential ACE.
Other numerical libraries, such as MKL on either AMD or Intel hardware, may change the relative timings.

Together, these benchmarks establish the hierarchy of controls that should be reported in practical ACE calculations: the timestep and Trotter order determine propagation error; the bath grid determines which environmental correlations are represented; the SVD cutoff and \code{maxdim} determine how much of that representation is retained; and the compression schedule determines the intermediate cost.


\section{Extensibility of \texttt{ProcessTensors.jl} and its roadmap}
\label{sec:roadmap}

So far, we have demonstrated a broad range of workflows already available in \code{ProcessTensors.jl}, from the construction and compression of process tensors to their interrogation with instruments and testers.
Nevertheless, the present implementation should be viewed as a foundation rather than a complete endpoint.
A central motivation for developing \code{ProcessTensors.jl} as an open-source package is to provide an interface that can continue to grow with new process tensor algorithms, new classes of environments, and new operational tools, while retaining a common ITensor-based language.
We have therefore designed the present API with room for extensions that may be contributed and refined by the wider community.
Below we outline several directions that we consider particularly natural continuations of the current architecture, both for broadening the physical problems that can be represented and for improving the numerical construction of PT--MPOs.

\subsection{Extending baths and measurement interfaces}
\label{subsec:roadmap-baths-instruments}

One of the most important missing environment classes in the current implementation is a fermionic bath. 
Fermionic reservoirs arise naturally in quantum-transport scenarios, where a small localized electronic system is coupled to extended electronic leads~\cite{meirLandauerFormulaCurrent1992,wojtowiczDualCurrentAnomalies2021,nusselerEfficientSimulationOpen2020,NumericalRenormalizationGroup,cirioPseudofermionMethodExact2023,landiNonequilibriumBoundaryDriven2022}.
A paradigmatic example is the resonant-level model, which has already been treated directly within ACE using the localized fermionic level as the system and the discretized lead modes as independent environmental degrees of freedom~\cite{cygorekSimulationOpenQuantum2022}.
The ITensor ecosystem already provides \code{Fermion} and \code{Electron} site types together with fermionic creation and annihilation operators, fermion-parity quantum numbers, and Jordan--Wigner string operators required to represent anticommutation relations in tensor-network calculations.
A natural extension of \code{ProcessTensors.jl} would therefore be to introduce corresponding fermionic Hilbert-space sites and to carry their parity structure consistently through the existing Hilbert-to-Liouville mapping.
In Liouville space, left and right multiplication by fermionic operators must preserve the appropriate parity signs on the ket and bra sectors; once these superoperators are defined, they can enter the same Liouvillian and propagator routines presently used by bosonic and spin degrees of freedom.
A \code{FermionicMode} and corresponding fermionic bath container could then expose this construction through the same bath-mode interface used elsewhere in the package, allowing the resulting microscopic propagators to be compressed into PT--MPOs without requiring a separate process tensor representation.

The instrumentation layer can likewise be made more operational.
The current instrument primitives are sufficient to compose state preparations, observable measurements, projections, and more general maps, and therefore already allow many POVM-based protocols to be represented.
However, POVMs are not yet exposed as a first-class user abstraction that groups a complete set of measurement outcomes into a single operational object.
A dedicated POVM utility could provide a collection of positive effects \(\{E_a\}\), verify the completeness condition \(\sum_a E_a=\mathbb{I}\) when appropriate, associate each outcome with its corresponding single-leg readout, and, when a post-measurement state update is required, connect the effects to a compatible quantum instrument.
Such an interface would make experimentally motivated measurement protocols considerably easier to express than assembling each outcome manually from lower-level preparation and measurement primitives, while remaining naturally compatible with the existing \code{AbstractInstrument} hierarchy and \code{InstrumentSeq} schedules.

A further extension concerns dissipative bath modes.
At present, the ACE path constructs each microscopic mode influence through a closed Hilbert-space unitary channel, even though the underlying builder infrastructure already contains a Liouville-space propagator path.
This makes mode-local Markovian dissipation a particularly direct addition.
Bath modes could be supplied with jump operators and rates, in the same spirit as the dissipative system objects already used elsewhere in the package.
A prospective user interface could add the existing \code{jump_ops} convention directly to a bath-mode constructor:
\begin{juliacode}[
    caption={Prospective interface to define a lossy bosonic bath mode.},
    label={lst:roadmap-dissipative-bath-mode},
]
loss = OpSum()
loss += kappa, "A", 1

mode = bosonic_mode(
    bath_sites_L,
    H_E,
    rho_E0_L;
    coupling=H_SE,
    jump_ops=[loss],
)
\end{juliacode}
The bath-mode propagator would then determine whether a mode is closed and unitary or whether its timestep map must instead be generated from a Liouvillian containing the Hamiltonian, system--mode coupling, and mode-local jump operators.
Importantly, this changes the microscopic mode propagator rather than the ACE compression itself: once the resulting single-mode influence is represented as a PT--MPO, the existing joining and compression routines can operate on it unchanged.
This separation provides a straightforward route to damped cavity modes, lossy auxiliary modes, or locally thermalised environmental degrees of freedom without introducing a second compression formalism.

\subsection{Scalable ACE contraction and custom bath modes}
\label{subsec:roadmap-ace}

The present ACE backend combines independent mode influences sequentially, following the construction used in the original ACE toolkit~\cite{cygorekACEGeneralpurposeNonMarkovian2024}.
A particularly promising extension is the treelike contraction scheme introduced for ACE in Ref.~\cite{TreelikeProcessTensor}, where partial PT--MPOs are combined hierarchically rather than adding every new mode to one continuously growing process tensor.
The published construction shows that this reordering can substantially reduce the cost of the intermediate contractions, while preselection and additional compression sweeps can control the large temporary bond spaces that appear when two already-compressed PT--MPOs are joined.
From the perspective of the present API, this is naturally a new contraction strategy rather than a new process tensor type:
\begin{juliacode}[
    caption={Prospective tree-like ACE construction through the existing builder interface.},
    label={lst:roadmap-tree-ace},
]
pt_tree = build_process_tensor(
    system;
    method=ACE(
        cutoff=1e-10,
        compression=:canonzip,
        contraction=:tree,
        parallel=true,
        # Other ACE kwargs
    ),
    environment=environment,
    dt=dt,
    nsteps=nsteps,
)
\end{juliacode}
The option \code{contraction=:sequential} would retain the current behaviour.
Additional keyword arguments could expose treelike-specific choices such as preselection and the number of compression sweeps, without prescribing a particular internal implementation to future contributors.
This keeps the public interface compact while allowing the ACE backend to incorporate improvements developed in the broader literature.

Treelike contraction also creates a natural opportunity for parallel execution.
Independent pairs of partial PT--MPOs within the same tree level can be constructed and compressed concurrently before the next level is assembled.
A future implementation could therefore parallelise independent branches of the contraction tree while retaining the same user-facing builder.
The precise scheduling strategy should remain an implementation choice---in particular, it must balance task-level parallelism against threaded linear-algebra kernels and the memory cost of holding several intermediate PT--MPOs simultaneously---but the treelike organization provides the required independence without any change to the mathematical object returned to the user.

ACE can also be extended from static to explicitly time-dependent bath modes.
The current single-mode construction reuses a timestep propagator when the bath Hamiltonian is time-independent.
Allowing the Hamiltonian of a bath mode, or its coupling to the system, to depend on time would instead let the builder generate a mode propagator appropriate to each interval \([t_k,t_{k+1}]\).
At the API level, this could be expressed directly through the bath-mode Hamiltonian or coupling object, for example by permitting callable or otherwise time-dependent operator coefficients.
A driven spin mode and its process tensor could then be constructed through a prospective interface such as in Listing~\ref{lst:roadmap-driven-bath-mode}:
\begin{juliacode}[
    caption={Prospective ACE construction for a bath mode with a time-dependent Hamiltonian.},
    label={lst:roadmap-driven-bath-mode},
]
function H_E(t)
    H = OpSum()
    H += omega_E / 2, "Sz", 1
    H += drive * cos(nu * t), "Sx", 1
    return H
end

driven_mode = spin_mode(bath_sites_L, H_E, rho_E0_L; coupling=H_SE)
\end{juliacode}
\noindent
The ACE builder would then read the mode at the requested time and construct the corresponding microscopic timestep map before carrying out the usual PT--MPO combination and compression.
In this way, driven auxiliary modes, modulated couplings, and other non-stationary environments could be introduced without changing the representation of the final process tensor.

More generally, the ACE backend provides a natural route toward user-defined baths and bath modes.
The essential requirement of ACE is not that every environmental degree of freedom belongs to one of a small number of predefined physical classes, but that the influence of each independent microscopic component can be supplied as a compatible system--mode timestep map.
Consequently, a lightweight interface for custom subtypes of \code{AbstractBathMode} could allow advanced users to define their own local Hilbert space, initial state, generator, and system--mode coupling while reusing the same ACE machinery for PT--MPO assembly.
The existing \code{BosonicMode} and \code{SpinMode} types would then remain convenient high-level constructors, while fermionic, multilevel, anharmonic, driven, or application-specific modes could enter through the same backend.
Such an extension would preserve the pedagogical simplicity of the standard API while making \code{ProcessTensors.jl} a substantially more general platform for constructing process tensors from microscopic models.

\subsection{Support for Gaussian baths using Feynman--Vernon approaches}
\label{subsec:roadmap-pttempo}

The ACE construction used in the present implementation is deliberately microscopic: a bath is resolved into individual modes, the influence of each mode is constructed explicitly, and the resulting process tensors are combined and compressed.
This flexibility is valuable for structured, non-Gaussian, or otherwise mode-resolved environments, but a continuum bath must first be represented by a finite collection of modes, introducing an additional bath-discretisation parameter whose convergence must be checked~\cite{cygorekSimulationOpenQuantum2022}.
Fortunately, for stationary Gaussian environments there is a complementary route.
If the bath consists of non-interacting modes and is initially in a stationary thermal Gaussian state, its influence can be integrated out analytically at the level of the Feynman--Vernon influence functional~\cite{feynmanTheoryGeneralQuantum1963,makriTensorPropagatorIterative1995}.
The bath may then be specified directly by a spectral density $J(\omega)$ and temperature rather than by an explicit list of microscopic modes.
This removes the additional error associated with discretising a continuum spectrum into finitely many bath particles, while retaining the non-Markovian temporal correlations of the bath.
The remaining numerical approximations are instead controlled by the time step, numerical quadrature, any imposed memory cutoff, and tensor-network truncation.
For Gaussian baths whose temporal correlations remain compressible, this can provide a particularly compact and accurate representation of the environment.

For a thermal Gaussian bath linearly coupled to the system,
\begin{equation}
    H_{SB}=S\otimes B,
\end{equation}
the spectral density and temperature determine the bath correlation
function \(C(\tau)=\langle B(\tau)B(0)\rangle\).
This function describes how fluctuations of the bath at one time are
correlated with those at another time, and contains the information
needed to construct its influence on the system.

To describe this influence on a discrete time grid, we integrate
\(C(t-t')\) over pairs of time intervals.
For two distinct intervals, \(j<k\), this gives
\begin{equation}
    \eta_{k-j}
    =
    \int_{t_k}^{t_{k+1}}\!\mathrm{d}t
    \int_{t_j}^{t_{j+1}}\!\mathrm{d}t'\,
    C(t-t').
    \label{eq:roadmap-feynman-vernon-influence}
\end{equation}
For the same interval, \(j=k\), the inner integral instead ends at
\(t\), retaining the time ordering \(t'\leq t\).
On a uniform grid, stationarity makes these coefficients depend
only on the separation \(k-j\).
Each coefficient determines an influence tensor connecting the system's ket and bra histories in the corresponding intervals.
Together, these tensors form the discretised Feynman--Vernon influence functional: a tensor network describing how the bath connects the system's evolution at different times.
PT-TEMPO contracts and compresses this network into a PT--MPO, keeping the system legs available for subsequent insertion of propagators and quantum instruments.
The explicit influence tensors and their contraction are described in the original TEMPO and PT-TEMPO references.
TEMPO rewrites this non-local temporal object as a tensor network and repeatedly applies singular-value decompositions to retain only the relevant temporal correlations~\cite{strathearnEfficientNonMarkovianQuantum2018}.
PT-TEMPO takes the same construction one step further: rather than contracting the network for one chosen reduced-state trajectory, the system input and output legs are retained, so that the compressed influence functional becomes a reusable finite process tensor MPO~\cite{jorgensenExploitingCausalTensor2019}.
Once constructed, this object can be interrogated with different controls, instruments, and multitime protocols without rebuilding the bath influence, as demonstrated in existing PT-TEMPO software such as OQuPy~\cite{fuxOQuPyPythonPackage2024}.
\begin{figure}[t]
    \centering
    \begin{tikzpicture}[
        box/.style={
            draw,
            rounded corners,
            align=center,
            text width=3.2cm,
            minimum height=1.25cm,
            inner xsep=7pt,
            inner ysep=6pt,
            font=\small
        }
    ]
        \node[box] (bath) at (0,0)
            {$\texttt{GaussianBath}$\\$J(\omega),\,T,\,H_{SB}$};
        \node[box] (corr) at (5.2,0)
            {$C(\tau)$\\bath correlations};
        \node[box] (influence) at (10.4,0)
            {$\eta_{k-j}$\\influence tensors};
        \node[box] (tempo) at (10.4,-2.7)
            {TEMPO contraction\\+ SVD compression};
        \node[box] (pt) at (5.2,-2.7)
            {finite environmental\\PT--MPO};
        \node[box] (final) at (0,-2.7)
            {$\texttt{ProcessTensor}$};

        \draw[->, thick] (bath.east) -- (corr.west);
        \draw[->, thick] (corr.east) -- (influence.west);
        \draw[->, thick] (influence.south) -- (tempo.north);
        \draw[->, thick] (tempo.west) -- (pt.east);
        \draw[->, thick] (pt.west) -- (final.east);
    \end{tikzpicture}
    \caption{Proposed PT-TEMPO construction in the present package.
    A stationary Gaussian bath is specified directly through its spectral density, temperature, and system--bath coupling.
    The corresponding two-time correlations generate the discretised Feynman--Vernon influence tensors, which are contracted and compressed into a finite environmental PT--MPO.
    Free-system propagation is then embedded using the same convention as the existing process tensor builders, producing the standard \code{ProcessTensor} object used by the rest of the package.}
    \label{fig:roadmap-pttempo}
\end{figure}
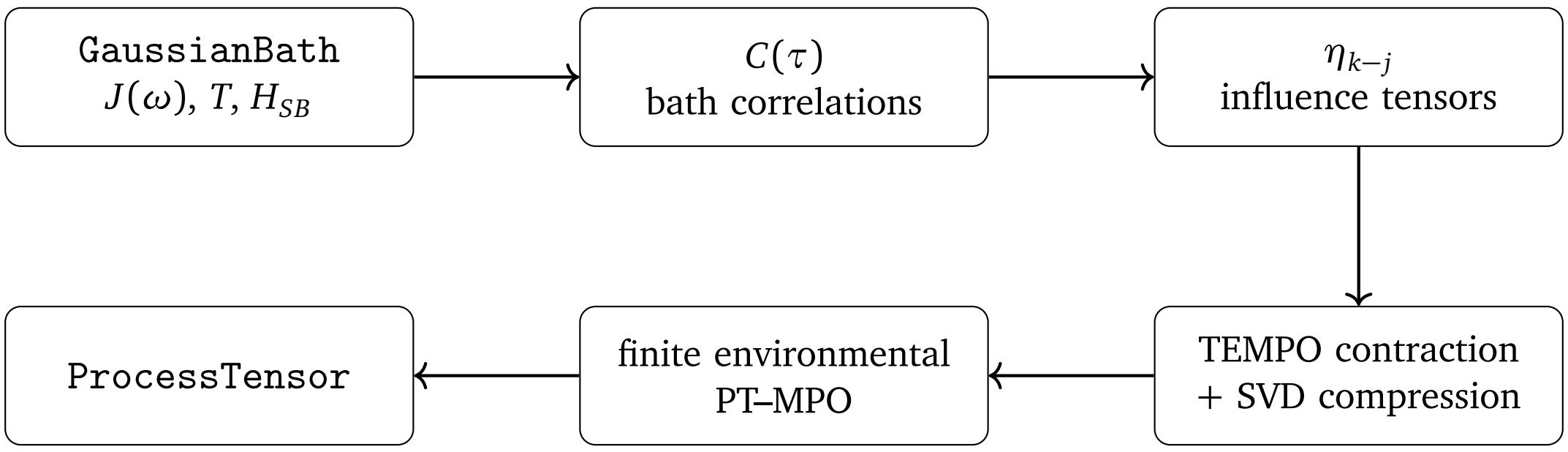

The present source layout already provides most of the interfaces required for such a builder.
We envisage a \code{GaussianBath <: AbstractBath} in the existing environment module, storing three physical ingredients:
\begin{itemize}
    \item \textbf{Temperature $T$}: the thermal scale of the stationary Gaussian state.
    \item \textbf{Spectral density $J(\omega)$}: an Ohmic or Lorentzian form, or a user-supplied $J(\omega)$.
    \item \textbf{Linear coupling $H_{SB}$}: an operator sum validated against the Gaussian influence-functional construction.
\end{itemize}
Unlike the existing spin and bosonic bath containers, this object would not contain a finite collection of individual bath modes: the continuum has already been encoded in $J(\omega)$.
The coupling would then be separated internally into its system and bath components.
A PT-TEMPO method would sit beside the existing dense and ACE constructors as an \code{AbstractPTBuilder}, so that a prospective interface could assemble the bath and the process tensor together, as in Listing~\ref{lst:roadmap-pttempo-builder}:
\begin{juliacode}[
    caption={Prospective Gaussian-bath constructor and PT-TEMPO process tensor builder.},
    label={lst:roadmap-pttempo-builder},
]
bath = gaussian_bath(J, T; coupling=H_SB)

process_tensor = build_process_tensor(
    system;
    environment=bath,
    method=PTTEMPO(
        #kwargs...
    ),
    dt=dt,
    nsteps=nsteps,
)
\end{juliacode}
The implementation itself would reside in a new builder file beside the dense and ACE backends.
Internal helpers in this file would evaluate the bath correlations from $J(\omega)$ and $T$, construct the discretised influence tensors, and perform the TEMPO contractions and SVD compression.
A corresponding dispatch would return the same finite process tensor representation used throughout the package.
The existing ITensor infrastructure supplies the MPO representation and bond compression; the only additional numerical dependency expected at this level is an adaptive quadrature library, such as \code{QuadGK.jl}, for the spectral and influence-functional integrals.
Free-system propagation can then be embedded after the environmental PT--MPO has been constructed, and may be chosen trivial when only the bath influence is required.

The same Gaussian-bath abstraction could later accept fermionic hybridisation functions in place of bosonic correlation functions.
An ITensor-native route would order fermionic events along the temporal contour and encode their exchange signs through Jordan--Wigner parity strings, or equivalent parity sectors, producing an ordinary complex-valued but parity-aware influence MPO.
Fermionic influence-functional MPS calculations using closely related super-fermion and Slater-determinant machinery have already been implemented for quench dynamics of the Anderson impurity model~\cite{TensorNetworkInfluence}.
Grassmann TEMPO provides an alternative formulation~\cite{GrassmannTimeevolvingMatrix,chenSolvingEquilibriumQuantum2024}, but incorporating its Grassmann tensor algebra would require substantial changes to the present backend.

Our immediate goal would be the standard finite-time PT-TEMPO setting: stationary thermal bosonic Gaussian baths with non-interacting modes, linear system--bath coupling, user-defined or built-in spectral densities, and controlled temporal SVD compression.
More advanced influence-functional contractions can be incorporated only after this reference implementation is established.
In particular, divide-and-conquer constructions can reduce the number of SVDs by exploiting self-similarity of Gaussian influence networks~\cite{cygorekSublinearScalingNonMarkovian2024}, while time-translationally invariant finite-time constructions can build bosonic and fermionic matrix-product representations of the influence functional with substantially fewer tensor-network multiplications~\cite{guoEfficientConstructionFeynmanVernon2024,sunImprovedTimetranslationallyInvariant2026}.
The latter tensors still grow with the requested time window, and exponential kernel fitting introduces additional convergence parameters, so fewer multiplications do not imply time-independent total cost.
These algorithms provide natural future optimisation routes, but are not prerequisites for adding a self-contained PT-TEMPO backend to this package.

\subsection{Chain-mapped environments and temporal tensor-network contractions}
\label{subsec:roadmap-chainmapping}

A complementary long-term direction is to construct process tensors from an explicit tensor-network simulation of the joint system--environment dynamics.
Orthogonal-polynomial transformations map a system linearly coupled to a continuum of bosonic or fermionic modes onto a semi-infinite nearest-neighbour chain whose parameters are determined by the bath spectral density~\cite{chinExactMappingSystemreservoir2010,priorEfficientSimulationStrong2010}.
Combined with a thermofield transformation, this mapping allows finite-temperature bosonic baths to be represented by two chains initially in their vacuum states~\cite{devegaThermofieldbasedChainmappingApproach2015,chenSteadystateQuantumTransport2020,chenThermodynamicPerformancePeriodically2021}.
Alternatively, T-TEDOPA incorporates the temperature dependence into the spectral density, allowing pure-state propagation on a single chain~\cite{EfficientSimulationFiniteTemperature}.
Rigorous error bounds are available for truncating the chain length and the local bosonic Hilbert spaces in numerical simulations~\cite{SimulatingBosonicBaths}.
Compared with ACE, this route does not require the bath to remain a collection of mutually independent modes during the simulation; compared with PT-TEMPO, it does not rely on evaluating the Gaussian Feynman--Vernon influence functional analytically.
More interestingly, this formalism can accept an initially correlated bath as an initial condition (although the bath modes still do not talk to each other).
It therefore offers a potentially broader route to strongly coupled and structured environments, at the price of explicitly propagating a many-body bath.

The corresponding process tensor can be understood by viewing the discretised joint propagation as a two-dimensional space--time tensor network~\cite{keelingProcessTensorApproaches2025}.
Standard TEDOPA contracts this network in the time direction and compresses the evolving system--environment state spatially.
An alternative is to contract bath sites successively in the spatial direction, leaving the system legs open at every timestep.
The resulting object is a temporal MPS/MPO encoding the influence of the eliminated environment, and can therefore be interpreted directly as an influence functional or finite process tensor.
Iterative constructions of this kind have already been demonstrated for general quantum environments by Ye and Chan~\cite{yeConstructingTensorNetwork2021}, while the relation between transverse tensor-network contraction, influence functionals, and process tensors has been reviewed recently in Ref.~\cite{cerezo-roquebrunSpatiotemporalTensornetworkApproaches2025}.
In favourable regimes, singular-value compression along the temporal bonds can make this representation substantially more compact than retaining the full propagated environment state.

For \code{ProcessTensors.jl}, a future implementation could therefore follow the schematic pipeline
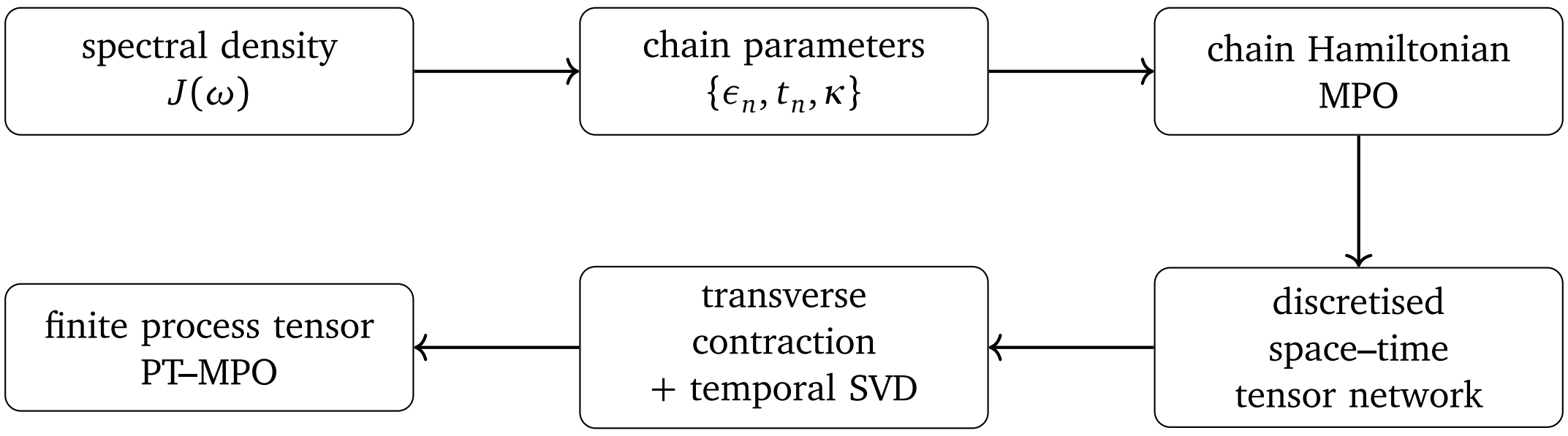
\begin{figure}[H]
    \centering
    \begin{tikzpicture}[
        pipeline box/.style={
            draw,
            rounded corners,
            align=center,
            text width=3.2cm,
            minimum height=1.15cm,
            inner xsep=7pt,
            inner ysep=5pt,
            font=\small
        }
    ]
        \node[pipeline box] (spectrum) at (0,0)
            {spectral density\\\(J(\omega)\)};
        \node[pipeline box] (parameters) at (5.2,0)
            {chain parameters\\\(\{\epsilon_n,t_n,\kappa\}\)};
        \node[pipeline box] (chain) at (10.4,0)
            {chain Hamiltonian\\MPO};
        \node[pipeline box] (network) at (10.4,-2.5)
            {discretised space--time\\tensor network};
        \node[pipeline box] (contraction) at (5.2,-2.5)
            {transverse contraction\\+ temporal SVD};
        \node[pipeline box] (process) at (0,-2.5)
            {finite process tensor\\PT--MPO};

        \draw[->, thick] (spectrum.east) -- (parameters.west);
        \draw[->, thick] (parameters.east) -- (chain.west);
        \draw[->, thick] (chain.south) -- (network.north);
        \draw[->, thick] (network.west) -- (contraction.east);
        \draw[->, thick] (contraction.west) -- (process.east);
    \end{tikzpicture}
    \caption{Prospective chain-mapping route from a continuum spectral density to a finite temporal PT--MPO.}
    \label{fig:roadmap-chainmapping-pipeline}
\end{figure}
The existing Julia package \code{MPSDynamics.jl} already provides mature T-TEDOPA chain mappings and MPS dynamics for bosonic and fermionic environments~\cite{lacroixMPSDynamicsjlTensorNetwork2024}, and therefore provides a useful reference implementation and benchmark.
We would nevertheless favour a lightweight chain-mapping layer compatible with the current ITensors backend rather than make a second tensor-network framework a required dependency.

This direction is more ambitious than the ACE and PT-TEMPO extensions discussed above.
Its efficiency is controlled by the temporal entanglement generated during transverse contraction: the final influence functional may be compact even when intermediate tensors become substantially more entangled, and generic ergodic environments can require rapidly growing temporal bond dimensions~\cite{yeConstructingTensorNetwork2021,cerezo-roquebrunSpatiotemporalTensornetworkApproaches2025}.
Nevertheless, if this compression remains favourable, chain mapping would provide a powerful third route to finite PT--MPOs: ACE compresses explicitly separated bath modes, PT-TEMPO compresses analytically obtained Gaussian influence functions, while transverse chain contraction would construct the bath influence directly from an explicit many-body environment evolution.

\subsection{Quantum memory witness using semidefinite programs}
\label{subsec:roadmap-quantum-memory}

Non-Markovianity tells us that the environment retains information about the system's history, but not whether this information requires a \emph{quantum} memory.
Much like an entanglement witness distinguishes entangled states from separable ones, a quantum-memory witness seeks to rule out a specified class of processes explainable by classical memory.
Giarmatzi and Costa showed how separability criteria on an appropriate process representation can reveal quantum memory~\cite{giarmatziWitnessingQuantumMemory2021}.
More recently, Sander \emph{et al.} developed witness searches based on history--future responses to interventions across a causal break~\cite{sanderQuantumNonMarkovianResponse2026}.
These results motivate extending \code{ProcessTensors.jl} from constructing and interrogating non-Markovian processes to certifying the quantum character of their memory.
Following the witness construction of Sander \emph{et al.}, let $\Lambda$ be a linear map such that $\Lambda(\sigma)\succeq0$ for every process operator $\sigma$ in the specified classical-memory ansatz.
For a suitably defined history--future Choi operator $\Upsilon_{HF}$, a witness search can then take the semidefinite-program form
\begin{equation}
    \label{eq:memory-witness-sdp}
    \begin{aligned}
        \min_{Q}\quad&
        \operatorname{Tr}\!\left[W\Upsilon_{HF}\right],
        \\[-2pt]
        W&=\Lambda^\dagger(Q),\qquad Q\succeq0,
        \\
        &\operatorname{Tr}(Q)=1,
    \end{aligned}
\end{equation}
where $\Lambda^\dagger$ is the adjoint map.
By construction, $\operatorname{Tr}(W\sigma)\geq0$ for every $\sigma$ in the chosen classical-memory set, so a negative optimum certifies quantum memory relative to that ansatz.
Partial transposition, $\Lambda=T_F$, is a familiar special case: it yields the decomposable form $W=Q^{T_F}$ used in entanglement-witness searches~\cite{giarmatziWitnessingQuantumMemory2021}.
Julia's \code{JuMP.jl} modelling interface and semidefinite solvers such as \code{Clarabel.jl} offer a direct numerical route~\cite{dunningJuMPModelingLanguage2017,goulartClarabelInteriorpointSolver2026}.

A first implementation could use the existing \code{evaluate_process} interface to contract unwanted temporal legs with specified instruments or deterministic closures, while retaining only the history and future legs of interest.
The resulting partially contracted dense \code{ITensor} can be reshuffled into a reduced Choi operator for the SDP in Eq.~\eqref{eq:memory-witness-sdp}.
Restricting the search to a small temporal window is important: although the full process is stored as a compressed PT--MPO, the dimension of its dense Choi representation grows exponentially with the number of retained intervention times.
The selected closures must preserve the intended operational interpretation of the history--future division; a witness on this reduced object certifies the corresponding reduced process, while an inconclusive result does not rule out quantum memory in the full process.

A more ambitious extension would optimise witnesses directly against the Choi PT--MPO, avoiding its dense reconstruction.
Inspired by locally purified matrix-product representations and matrix-product quantum channels~\cite{verstraeteMatrixProductDensity2004,StructureClassificationMatrix,yaukStructureMatrixProduct2026}, one could parameterise the positive parts of a witness associated with the chosen map $\Lambda$ using an auxiliary MPO $X$,
\begin{equation}
    \label{eq:memory-witness-mpo}
    W=\Lambda^\dagger\!\bigl(X^\dagger X\bigr),
    \qquad
    \operatorname{Tr}(X^\dagger X)=1.
\end{equation}
Provided $\Lambda$ satisfies the classical-memory positivity condition above, this construction preserves the corresponding witness constraint throughout a variational search, while $\operatorname{Tr}(W\Upsilon_{HF})$ can be evaluated by tensor-network contractions.
The main challenges are choosing sufficiently expressive auxiliary bond dimensions and optimising a non-convex MPO ansatz; moreover, the chosen map and finite-bond ansatz need not detect every form of quantum memory.
The feasibility of this approach additionally depends on whether the chosen positive map $\Lambda$ admits an efficient tensor-network representation. 
Local maps such as partial transposition can be represented efficiently, but a generic nonlocal map may require increasing the temporal bond dimensions.
Nevertheless, a reliably negative expectation value would still provide a valid certificate, making this a promising tensor-network-native counterpart to the small-window dense SDP.


\section{Conclusion}
\label{sec:conclusion}

We have introduced \code{ProcessTensors.jl}, an ITensor-native Julia framework for constructing, compressing, and interrogating finite-time process tensors.
A central emphasis of this work has been to make the underlying theory accessible to readers who may be unfamiliar with the process tensor formalism.
To this end, we have developed the theoretical concepts progressively, using tensor diagrams to provide pictorial interpretations of the mathematical expressions involved in Liouville-space dynamics, quantum operations, and process tensor construction.
Particular care has been taken to maintain a close correspondence between these equations, their graphical representations, and the accompanying ITensor implementations, including the index conventions used to assemble and contract the resulting tensor-network objects.
We hope that this approach lowers the barrier to understanding process tensors and allows new users to develop the necessary intuition while learning to use the package.

The present implementation provides dense and sequential ACE algorithms for constructing process tensors from microscopic environments, together with an instrument and tester framework for studying their operational properties.
Through several examples, we have demonstrated how a single constructed PT-MPO can be reused to investigate reduced dynamics, multi-time correlations, measurement protocols, and memory-assisted control.
We have also examined the numerical accuracy, temporal compressibility, and computational costs of the ACE implementation, including a benchmark against the original C++ ACE toolkit under documented numerical settings.
These results establish the capabilities and practical limitations of the current implementation, while demonstrating how the Julia and ITensor ecosystems can be used to construct and manipulate non-Markovian quantum processes.

The theory and computational methods surrounding process tensors continue to develop rapidly, and we do not intend \code{ProcessTensors.jl} to be an exhaustive implementation of every available approach.
Rather, we envision it as an evolving framework whose continued relevance will depend on contributions from the wider research community.
With this in mind, particular attention has been given to a modular architecture in which new environment models, construction algorithms, and operational tools can be incorporated while retaining a common process tensor representation and its existing interfaces.
We have outlined several promising directions, from improved ACE compression and alternative bath constructions to semidefinite and tensor-network approaches for witnessing quantum memory.
Through its open-source implementation, examples, and documentation, we hope that \code{ProcessTensors.jl} will serve both as an accessible introduction to process-tensor methods and as a collaborative platform for their continued development and application in non-Markovian quantum dynamics.


\section*{Acknowledgements}
The authors thank Moritz Cygorek, Erik Gauger, Brendon Lovett, and Jonathan Keeling for their constructive feedback and valuable suggestions on benchmarking our implementation against the original ACE toolkit, which helped ensure a fair comparison between the two software packages.
G.S. thanks Abhirup Chatterjee and Sujay Mondal for the fruitful discussions on the theory of Feynman-Vernon Influence Functionals and Hierarchical Equations of Motion, respectively, during the  Winter School on Non-local Correlations in Quantum Technology at the Tata Institute of Fundamental Research (TIFR), Mumbai. 

\paragraph{Disclosure of generative AI use}
The authors disclose that large language models accessed through coding assistants were used to draft \code{TikZ} figures, to generate example code listings that were subsequently verified by hand, and to assist in the construction of \code{ProcessTensors.jl}.
All AI-generated source, including figure code, listing code, and package code, was examined thoroughly by the authors and tested against the intended mathematical and numerical behaviour.
The authors take full responsibility for the contents of the manuscript and of the software.

\paragraph{Funding information}
G.S., D.P., and K.M. acknowledges the support from Advanced Quantum Algorithms and Solutions (AQAS) Grant No. S25Q9DA001/02 and the Centre for Quantum Technologies grant \code{CQT_SUTD_2025_01}. 
K.M. is supported by the Singapore Ministry of Education grant MOE Kick-Starter grant \code{SKI_2021_07_02}. 
This research is supported by A*STAR under RIE2025 Japan–Singapore Joint Call for Proposals on Quantum 2025: Grant No./Project ID R25J4IR108.

\paragraph{Code and data availability}
The development repository is available at \url{https://github.com/Gauthameshwar/ProcessTensors.jl} and the documentation at \url{https://gauthameshwar.github.io/ProcessTensors.jl/stable/}.

\bibliography{main}

\begin{appendix}
\numberwithin{equation}{section}


\markedsection{\tocjulia}{How to read the Julia listings}
\label{app:code-listings}

Code examples throughout this paper are displayed in framed Julia listings.
A blue \textbf{Julia} badge in the top-right corner identifies the language.
Printed program output is shown in a matching gray box with a \textbf{Terminal} badge; that text is not syntax-highlighted.
Line numbers on the left are the ones referred to in the text (for example, Listing~\ref{lst:listing-legend}, lines~4--6).
Syntax highlighting is chosen to make the origin of each identifier visible at a glance, rather than to reproduce a particular editor theme.

The colour roles are as follows.
\begin{itemize}
    \item \textbf{Blue, bold:} Julia keywords such as \jlinline{using}.
    \item \textbf{Violet, bold:} names exported by \code{ProcessTensors.jl}.
    This includes package-specific constructors and converters (\jlinline{to_dm}, \jlinline{liouv_sites}, \jlinline{liouvillian_mpo}, \jlinline{tester_memory}, \ldots), tensor-network types such as \jlinline{MPS}, \jlinline{MPO}, and \jlinline{OpSum}, and re-exported ITensorMPS inspection routines such as \jlinline{siteinds}, \jlinline{linkinds}, and \jlinline{inner}.
    \item \textbf{Teal, bold:} functions that belong to \code{ITensors.jl} and are \emph{not} part of the \code{ProcessTensors.jl} export list (\jlinline{Index}, \jlinline{ITensor}, \jlinline{dag}, \jlinline{prime}, \jlinline{delta}, \jlinline{op}, \jlinline{apply}, \ldots).
    \item \textbf{Orange, bold:} package types and backends such as \jlinline{Hilbert}, \jlinline{Liouville}, \jlinline{Dense}, \jlinline{ACE}, \jlinline{InstrumentSeq}, \jlinline{TesterMemory}, and \jlinline{TesterSeq}.
    \item \textbf{Near-black:} ordinary variables.
    \item \textbf{Green, bold:} numeric literals.
    \item \textbf{Crimson:} string literals.
    \item \textbf{Grey italic:} comments.
\end{itemize}

Listing~\ref{lst:listing-legend} collects these conventions in one place.
Violet names are the objects a user of \code{ProcessTensors.jl} is expected to call; teal names are the underlying ITensor primitives on which those objects are built.

\begin{juliacode}[
  caption={Colour legend for the listings in this paper.},
  label={lst:listing-legend},
]
using ITensors, ProcessTensors

s = Index(2, "s")                       # ITensor index
psi = ITensor([1.0, 0.0], s)
sites = siteinds("S=1/2", 1)

rho = to_dm(MPS(sites, ["Up"]))         # ProcessTensors converter + MPS
H = OpSum()
H += 0.7, "Sx", 1
L = liouvillian_mpo(H, liouv_sites(sites))
\end{juliacode}
%


\markedsection{\tocboth}{Time dynamics in Liouville space}
\label{app:time-dynamics}

The Liouville-space MPS and MPO objects introduced in Sec.~\ref{subsec:liouville-mpos} provide a direct representation of time-dependent open-system states and generators.
If \(\lvert\rho(0)\rangle\!\rangle\) is an initial Liouville MPS and \(\mathcal L\) is its Liouvillian, the state at time \(t\) is
\begin{equation}
    \lvert\rho(t)\rangle\!\rangle
    = \exp(t\mathcal L)\lvert\rho(0)\rangle\!\rangle.
    \label{eq:appendix-liouville-time-evolution}
\end{equation}
\code{ProcessTensors.jl} extends the time-evolution algorithms provided by \code{ITensorMPS.jl} to its typed Hilbert- and Liouville-space objects.\footnote{The gate-based MPS time-evolution interface is documented at \url{https://docs.itensor.org/ITensorMPS/stable/tutorials/MPSTimeEvolution.html}.}
These routines are useful for time-local master equations and provide reference trajectories against which process tensor calculations can be validated.

For a small two-spin example, Liouville-space TEBD approximates the propagator over successive time steps by constructing local gates for \(\exp(\Delta t\,\mathcal L)\) from a Hilbert-space Hamiltonian and local dissipators~\cite{vidalEfficientSimulationOneDimensional2004,MixedStateDynamicsOneDimensional,daleyTimedependentDensitymatrixRenormalizationgroup2004,RealTimeEvolutionUsing}:
\begin{juliacode}[
  caption={Time evolution of a dissipative Liouville-space state with TEBD.},
  label={lst:appendix-liouville-tebd},
]
using ITensors, ProcessTensors
using ITensors.Ops: Trotter

sites = siteinds("S=1/2", 2)
sites_L = liouv_sites(sites)
psi0 = MPS(sites, ["Up", "Dn"])
rho_L0 = to_liouville(to_dm(psi0); sites=sites_L)

H = OpSum()
H += 1.0, "Sz", 1, "Sz", 2
H += 0.4, "Sx", 1
H += 0.4, "Sx", 2
jumps = [(0.15, "S-", 1), (0.15, "S-", 2)]

dt, T = 0.025, 0.1
rho_L_tebd = tebd(
    rho_L0, H, dt, T;
    jump_ops=jumps,
    alg=Trotter{2}(),
    maxdim=32,
    cutoff=1e-12,
)
\end{juliacode}

TDVP provides a complementary time-evolution route by acting with the Liouvillian MPO itself.
The evolution time supplied to TDVP is real because the Hamiltonian contribution \(-i[H,\rho]\) and all dissipative terms are already contained in \(\mathcal L\):
\begin{juliacode}[
  caption={Time evolution of the same Liouville-space state with TDVP.},
  label={lst:appendix-liouville-tdvp},
]
L = liouvillian_mpo(H, sites_L; jump_ops=jumps)
rho_L_tdvp = tdvp(
    L, T, rho_L0;
    time_step=dt,
    nsite=2,
    maxdim=32,
    cutoff=1e-12,
    outputlevel=0,
)
\end{juliacode}

The two methods expose the same physical time dynamics through different tensor-network approximations: TEBD applies compressed local gates from the second-order Strang splitting~\cite{strangConstructionComparisonDifference1968,suzukiGeneralizedTrottersFormula1976}, whereas two-site TDVP projects the Liouvillian evolution onto the MPS tangent space and integrates it~\cite{haegemanTimeDependentVariationalPrinciple2011,haegemanUnifyingTimeEvolution2016,lubichTimeIntegrationTensor2015}.
In either case, convergence should be checked with respect to the time step, truncation cutoff, and maximum bond dimension.
The resulting trajectory should also be validated by monitoring trace, Hermiticity, and positivity.

Complete discussions of Trotter order, TDVP parameters, dense validation, and time-resolved observables are available in the \href{https://gauthameshwar.github.io/ProcessTensors.jl/stable/tutorials/unitary_dynamics/}{unitary-dynamics} and \href{https://gauthameshwar.github.io/ProcessTensors.jl/stable/tutorials/dissipative_dynamics/}{dissipative-dynamics} tutorials.
Larger time-dependent examples, including dissipative spin chains, boundary-driven transport, and driven bosonic systems, are linked from the stable package documentation.
For a more detailed overview of time evolution using MPS and MPO, refer to the review by Paeckel et al. \cite{paeckelTimeevolutionMethodsMatrixproduct2019}.

\markedsection{\toctheory}{Sequential ACE construction}
\label{app:sequential-ace}

The ACE builder introduced in Sec.~\ref{subsec:pt-builders} constructs the environmental influence by adding one microscopic mode at a time and compressing the resulting temporal bonds.
Here we describe this update in more detail, following the original ACE construction~\cite{cygorekSimulationOpenQuantum2022} and its implementation in the ACE toolkit~\cite{cygorekACEGeneralpurposeNonMarkovian2024}, 
The system operations remain open during construction, so the resulting PT-MPO can subsequently be used with different instrument sequences. 

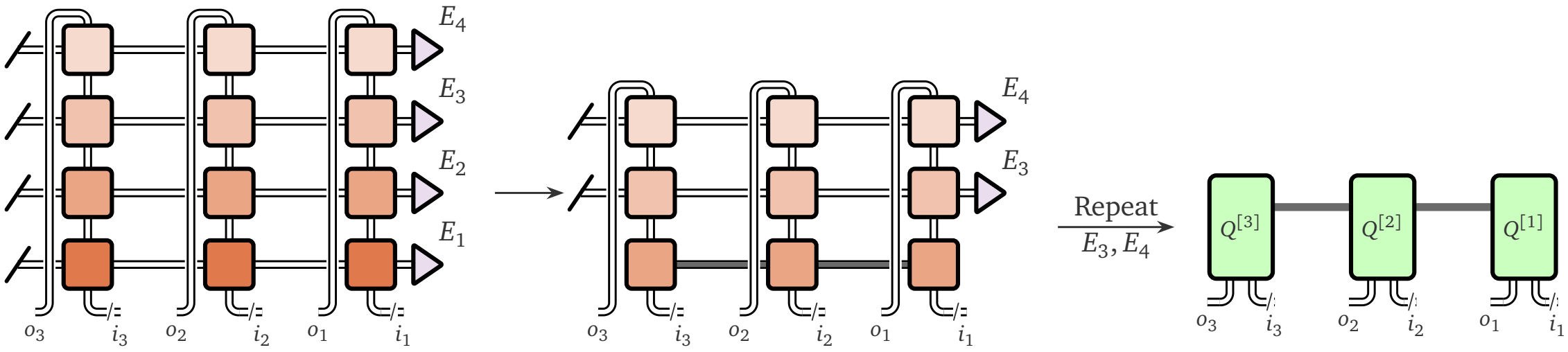
\begin{figure}[tbp]
    \centering
    \resizebox{\linewidth}{!}{
\begin{tikzpicture}[PTPicture]
  \def\ACEBoxW{5.8mm}%
  \def\ACEBoxH{5.8mm}%
  \def\ACEdx{1.70}%
  \def\ACEdy{0.86}%
  \definecolor{ACERed}{HTML}{E07A4C}
  \colorlet{ACEMode3}{ACERed!28}
  \colorlet{ACEMode2}{ACERed!46}
  \colorlet{ACEMode1}{ACERed!68}
  \colorlet{ACEMode0}{ACERed}
  \tikzset{
    aceidx/.style={
      font=\scriptsize,
      text=PTLabel,
      inner sep=0.4pt,
      anchor=north,
      yshift=-1.35mm,
    },
    aceenv/.style={
      font=\small,
      text=PTLabel,
      inner sep=0pt,
      anchor=south west,
      xshift=-0.55mm,
      yshift=-0.35mm,
    },
    acearrow/.style={
      draw=PTLabel,
      line width=0.7pt,
      -{Stealth[length=2.1mm, width=1.5mm]},
    },
    acebond/.style={
      draw=PTBond,
      line width=1.7pt,
      line cap=butt,
      on background layer,
    },
    acemem/.style={
      draw=PTBond,
      line width=\PTLinkLW,
      line cap=butt,
      line join=round,
      on background layer,
    },
  }

  \newcommand{\ACERow}[3]{%
    \foreach \k [evaluate=\k as \xx using (2-\k)*\ACEdx] in {0,1,2} {%
      \PTTensor[
        fill=#3,
        minimum width=\ACEBoxW,
        minimum height=\ACEBoxH,
        font=\scriptsize,
      ]{#1-\k}{(\xx,#2)}{}%
    }%
    \draw[PTLiouvilleLeg] (#1-2.east) -- (#1-1.west);
    \draw[PTLiouvilleLeg] (#1-1.east) -- (#1-0.west);
  }
  \newcommand{\ACEBathEnds}[2]{%
    \PTTraceOut{#1-tr}{($ (#1-2.west)+(-2.7mm,0) $)}%
    \draw[PTLiouvilleLeg] (#1-2.west) -- (#1-tr-east);
    \node[
      name=#1-init,
      inner sep=0pt,
      outer sep=0pt,
      minimum width=3.5mm,
      minimum height=4.8mm,
      anchor=west,
    ] at ($ (#1-0.east)+(2.2mm,0) $) {};
    \draw[PTLiouvilleLeg] (#1-0.east) -- (#1-init.west);
    \begin{scope}[on PTforeground layer]
      \PTSetTriangleRound{3.5mm}{4.8mm}%
      \filldraw[
        draw=black,
        fill=PTLiouville!16,
        line width=\PTCoreStroke,
        line join=round,
        rounded corners=\PTRelRound,
      ] (#1-init.west |- #1-init.south) -- (#1-init.east)
        -- (#1-init.west |- #1-init.north) -- cycle;
      \node[aceenv] at (#1-init.north east) {\(E_{#2}\)};
    \end{scope}
  }
  \newcommand{\ACEVert}[2]{%
    \foreach \k in {0,1,2} {%
      \draw[PTLiouvilleLeg] (#1-\k.south) -- (#2-\k.north);
    }%
  }
  \newcommand{\ACEStackLegs}[4]{%
    \coordinate (#1-rail) at ([yshift=-2.8mm]#2.south);
    \coordinate (#1-idrop) at (#2.south);
    \coordinate (#1-ibend) at (#1-idrop |- #1-rail);
    \coordinate (#1-istub) at ($(#1-ibend)+(1.2mm,0)$);
    \coordinate (#1-iend) at ($(#1-istub)+(2.75mm,0)$);
    \draw[PTLiouvilleLeg, rounded corners=1.1mm]
      (#1-idrop) -- (#1-ibend) -- (#1-istub);
    \draw[PTLiouvilleLeg primed] (#1-istub) -- (#1-iend);
    \coordinate (#1-rise) at ($(#3.north)+(0,1.5mm)$);
    \coordinate (#1-side) at ($(#3.north west)+(-1.7mm,1.5mm)$);
    \coordinate (#1-low) at (#1-side |- #1-rail);
    \coordinate (#1-oend) at ($(#1-low)+(-1.7mm,0)$);
    \draw[
      PTLiouvilleLeg,
      rounded corners=1.1mm,
      preaction={draw=white, line width=\PTBridgeHalo, double=none},
    ] (#3.north) -- (#1-rise) -- (#1-side) -- (#1-low) -- (#1-oend);
    \node[aceidx] at (#1-oend) {\(o_{#4}\)};
    \node[aceidx] at (#1-iend) {\(i_{#4}\)};
  }
  \newcommand{\ACEOpenLegs}[2]{%
    \coordinate (#1-rail) at ([yshift=-2.8mm]#1.south);
    \coordinate (#1-odrop) at ([xshift=-1.35mm]#1.south);
    \coordinate (#1-idrop) at ([xshift=1.35mm]#1.south);
    \coordinate (#1-obend) at (#1-odrop |- #1-rail);
    \coordinate (#1-ibend) at (#1-idrop |- #1-rail);
    \coordinate (#1-ostub) at ($(#1-obend)+(-1.2mm,0)$);
    \coordinate (#1-istub) at ($(#1-ibend)+(1.2mm,0)$);
    \coordinate (#1-oend) at ($(#1-ostub)+(-1.5mm,0)$);
    \coordinate (#1-iend) at ($(#1-istub)+(1.5mm,0)$);
    \draw[PTLiouvilleLeg, rounded corners=1.1mm]
      (#1-odrop) -- (#1-obend) -- (#1-ostub);
    \draw[PTLiouvilleLeg] (#1-ostub) -- (#1-oend);
    \draw[PTLiouvilleLeg, rounded corners=1.1mm]
      (#1-idrop) -- (#1-ibend) -- (#1-istub);
    \draw[PTLiouvilleLeg primed] (#1-istub) -- (#1-iend);
    \node[aceidx] at (#1-oend) {\(o_{#2}\)};
    \node[aceidx] at (#1-iend) {\(i_{#2}\)};
  }

  \begin{scope}[shift={(0.15,0.55)}]
    \ACERow{a3}{3*\ACEdy}{ACEMode3}
    \ACERow{a2}{2*\ACEdy}{ACEMode2}
    \ACERow{a1}{\ACEdy}{ACEMode1}
    \ACERow{a0}{0}{ACEMode0}
    \ACEBathEnds{a3}{4}
    \ACEBathEnds{a2}{3}
    \ACEBathEnds{a1}{2}
    \ACEBathEnds{a0}{1}
    \ACEVert{a3}{a2}
    \ACEVert{a2}{a1}
    \ACEVert{a1}{a0}
    \foreach \k [evaluate=\k as \lab using int(\k+1)] in {0,1,2} {%
      \ACEStackLegs{a-\k}{a0-\k}{a3-\k}{\lab}%
    }
  \end{scope}

  \begin{scope}[shift={(6.91,0.55)}]
    \ACERow{b2}{2*\ACEdy}{ACEMode3}
    \ACERow{b1}{\ACEdy}{ACEMode2}
    \ACEBathEnds{b2}{4}
    \ACEBathEnds{b1}{3}
    \ACERow{bj}{0}{ACEMode1}
    \ACEVert{b2}{b1}
    \ACEVert{b1}{bj}
    \draw[acebond] (bj-2.east) -- (bj-1.west);
    \draw[acebond] (bj-1.east) -- (bj-0.west);
    \foreach \k [evaluate=\k as \lab using int(\k+1)] in {0,1,2} {%
      \ACEStackLegs{b-\k}{bj-\k}{b2-\k}{\lab}%
    }
  \end{scope}

  \begin{scope}[shift={(14.00,0.78)}]
    \foreach \k [evaluate=\k as \xx using (2-\k)*\ACEdx, evaluate=\k as \lab using int(\k+1)] in {0,1,2} {%
      \PTTensor[
        fill=QAMPOcore,
        minimum width=7.6mm,
        minimum height=12.4mm,
        font=\scriptsize,
      ]{c-\k}{(\xx,0.22)}{\(Q^{[\lab]}\)}%
    }%
    \draw[acemem] ([yshift=2.4mm]c-2.east) -- ([yshift=2.4mm]c-1.west);
    \draw[acemem] ([yshift=2.4mm]c-1.east) -- ([yshift=2.4mm]c-0.west);
    \foreach \k [evaluate=\k as \lab using int(\k+1)] in {0,1,2} {%
      \ACEOpenLegs{c-\k}{\lab}%
    }
  \end{scope}

  \draw[acearrow] (5.04,1.41) -- (5.87,1.41);
  \draw[acearrow] (11.80,1.00) -- (13.20,1.00);
  \node[font=\small, text=PTLabel, inner sep=0.5pt, anchor=south]
    at (12.50,1.04) {Repeat};
  \node[font=\small, text=PTLabel, inner sep=0.5pt, anchor=north]
    at (12.50,0.96) {\(E_3,E_4\)};
\end{tikzpicture}}
    \caption{Sequential construction of the PT-MPO, illustrated for four bath modes and three propagation intervals, with time running from right to left. 
    Each bath mode $E_m$ contains an initial state and its propagator across time. 
    The vertical legs of each bath mode contain the influence of that bath mode on the system. 
    By merging this leg sequentially for each bath mode with SVD truncation, we can retain only the relevant influence on the system at each timestep. 
    Repeating this over all bath modes gives the final PT-MPO. 
    Figure adapted from Lacroix \textit{et al.}~\cite{lacroixTensorNetworkMethods2026}.}
    \label{fig:sequential-ace}
\end{figure}

Figure~\ref{fig:sequential-ace} shows the join for four modes and three propagation intervals, with time running from right to left. 
Each row is one mode, shaded from dark (first bath mode) to light (last bath mode). 
We assume an initially factorised state $\rho_S(0)\otimes\bigotimes_m\rho_{E_m}(0)$ and the generator decomposition given in Sec.~\ref{subsec:pt-builders}: each $\mathcal L_m\equiv\mathcal L_{E_m+SE_m}$ acts on the system and mode $m$, with no direct interactions between modes. 
Joining successive bath indices, contracting the first with $|\rho_{E_m}(0)\rangle\rangle$, and closing the last with $\langle\langle I_{E_m}|$ gives a single-mode influence chain. 
The first step absorbs \(E_1\) and \(E_2\) into a single chain; the same join is then repeated for \(E_3\) and \(E_4\). 
Its internal bath index has dimensions $d_m^2$, where $d_m$ is the mode Hilbert-space dimension. 
As we compress the modes, we lose the "double-wire" space and replace it with a compressed influence, with memory bond links taking its place. 
After every mode has been absorbed and the temporal bonds compressed, the network is the PT-MPO with cores \(Q^{[k]}\). 

Let $\mathcal L_{<m}=\sum_{j<m}\mathcal L_j$ denote the contribution of the modes already included. 
The asymmetric addition of mode $m$ uses
\begin{equation}
    e^{\Delta t(\mathcal L_{<m}+\mathcal L_m)}
    = e^{\Delta t\mathcal L_m}
      e^{\Delta t\mathcal L_{<m}}
      +\mathcal O(\Delta t^2).
    \label{eq:ace-asymmetric-split}
\end{equation}
The symmetric addition of mode $m$ uses
\begin{equation}
    e^{\Delta t(\mathcal L_{<m}+\mathcal L_m)}
    = e^{\frac{\Delta t}{2}\mathcal L_m}
      e^{\Delta t\mathcal L_{<m}}
      e^{\frac{\Delta t}{2}\mathcal L_m}
      +\mathcal O(\Delta t^3).
    \label{eq:ace-symmetric-split}
\end{equation}
This decomposition does not matter if we have commuting interaction terms of each bath mode with the system. 
However, if the bath modes are non-commutative in nature, the latter would lead to a more accurate compression. 
Compression reduces the enlarged temporal bonds while we merge the two MPO chains. 
At a sweep step, the appropriate core and any factor carried from its neighbour are reshaped into a matrix and decomposed as
\begin{equation}
    M=U\Sigma V^\dagger
    \;\longrightarrow\;
    U_r\Sigma_rV_r^\dagger,
    \qquad
    \sigma_j>\epsilon\sigma_1,\qquad r\leq\chi_{\max}.
    \label{eq:ace-appendix-svd}
\end{equation}
One factor becomes the updated core, while the remaining factor is absorbed into the next core in the sweep direction. 
Sweeping through the chain carries information from the initial state and final trace into the intermediate tensors~\cite{cygorekSimulationOpenQuantum2022}. 
Its dimension is determined by how well that influence can be compressed over the chosen time interval. 

The two schedules compared in Sec.~\ref{subsec:ace-compressors} differ in when this truncation is performed. The \code{:canonzip} schedule completes the mode join without truncation, canonicalises towards the final time, and then performs a reverse relative-SVD sweep. 
The \code{:zipup_cpp} schedule truncates during the forward join and subsequently sweeps backward, reducing intermediate storage but choosing truncation bases before the complete joined chain has been canonicalised. 
The same numerical cutoff therefore need not give the same accuracy in both schedules. 
We refer to Sec.~\ref{subsec:ace-compressors} for their measured accuracy and computational cost. 

Driven or dissipative modes modify the first ingredient, while tree-like ACE joins partial influences hierarchically and introduces preselection and further compression sweeps~\cite{TreelikeProcessTensor}.
These are the extension points described in Sec.~\ref{sec:roadmap} and can retain the same final \code{ProcessTensor} representation.
Initially correlated modes or direct intermode interactions instead require revisiting the independent-mode decomposition used above.

\end{appendix}

\end{document}